\pdfoutput=1
\IfFileExists{kling.cls}{\documentclass{kling}}{\documentclass{kling/kling}}
\microtypesetup{expansion=false}

\usepackage{amsmath,amssymb}
\usepackage{algorithm}
\usepackage{algpseudocode}
\usepackage{booktabs}
\usepackage{graphicx}
\usepackage{makecell}
\usepackage{multirow}
\usepackage{tabularx}
\usepackage{xcolor}

\newcommand{\sys}{Dynamic-USP}

\newcommand{\calibv}{the calibrated model}
\newcommand{\fp}{the uncalibrated analytical model}

\title{\vspace{-4mm}Dynamic-USP: Breaking the EP-Aware Compute--Memory--Communication Impossibility in Variable-Length Multimodal DiT Training}
\headertext{Dynamic-USP: Breaking the EP-Aware Compute--Memory--Communication Impossibility}

\newcommand{\AuthorCard}[3]{%
  \begin{minipage}[t]{0.24\textwidth}\centering
    {\normalsize\sffamily\bfseries #1}\\[0.5pt]
    {\small\normalfont #2}\\[0.5pt]
    {\footnotesize\normalfont\email{#3}}%
  \end{minipage}}
\newcommand{\AuthorGrid}{%
  \par\noindent
  \AuthorCard{Zhuoru Ma$^{*}$}{KlingAI Research}{mazhuoru@kling.ai}\hfill
  \AuthorCard{Jiahao Zhang$^{*,\ddagger}$}{KlingAI Research}{zhangjiahao09@kling.ai}\hfill
  \AuthorCard{Chuijing Zeng$^{\ddagger}$}{KlingAI Research}{zengchuijing@kling.ai}\hfill
  \AuthorCard{Jinyuan Li$^{\ddagger}$}{KlingAI Research}{lijinyuan03@kling.ai}\\[4.5pt]
  \AuthorCard{Xiaoling Zhou$^{\ddagger}$}{KlingAI Research}{zhouxiaoling03@kling.ai}\hspace{1.8em}%
  \AuthorCard{Yiqiao Liao$^{\dagger}$}{KlingAI Research}{liaoyiqiao@kling.ai}\hspace{1.8em}%
  \AuthorCard{Chengru Song$^{\dagger}$}{KlingAI Research}{songchengru@kling.ai}%
  \vspace{-2.5mm}%
}
\author[]{\protect\AuthorGrid}
\contribution[*]{Equal contribution}
\contribution[\dagger]{Corresponding authors}
\contribution[\ddagger]{This work was conducted during the authors' internship at KlingAI.}

\metadata[Keywords]{Unified Sequence Parallelism, Dynamic Parallelism Scheduling,
Multimodal Diffusion Transformer, Mixture of Experts, Expert Parallelism,
Non-Additive Cost Modeling, Memory-Constrained Optimization, Distributed Training}
\metadata[Correspondence]{\email{liaoyiqiao@kling.ai}, \email{songchengru@kling.ai}}

\hypersetup{
  pdftitle={Dynamic-USP: Breaking the EP-Aware Compute--Memory--Communication Impossibility in Variable-Length Multimodal DiT Training},
    pdfauthor={Zhuoru Ma, Jiahao Zhang, Chuijing Zeng, Jinyuan Li, Xiaoling Zhou, Yiqiao Liao, Chengru Song}
}

\begin{document}

\tcbset{breakable}
\abstract{\small\vspace{-2mm}\setlength{\parskip}{0.18cm}
Variable-length multimodal Diffusion Transformer (DiT) training has no single
notion of ``sample size.'' Joint sequence lengths in one step span more than
an order of magnitude across resolutions, frame counts, and modality mixes.
FlashAttention grows quadratically with joint
length, routed Mixture-of-Experts (MoE) work follows only a subset of the tokens, activation memory follows
per-tier piecewise envelopes, and communication changes mechanism once Unified
Sequence Parallelism (USP) crosses from node-local Ulysses to inter-node Ring.
Equal rank execution time, bounded memory, and lean communication form a
three-way trade-off that cannot be attained simultaneously, and Expert
Parallelism (EP) tightens it by coupling the buckets that share an EP group at
every MoE barrier. Planners that balance
additive length or FLOP proxies, as dynamic context parallelism does, cannot
see this trade-off.

This study proposes \sys{}, which schedules every step for memory-constrained
end-to-end step time and treats cross-replica skew ($\max/\mathrm{avg}$) and
in-group synchronization waste ($\max-\min$) as separate targets. Its white-box
cost engine is calibrated during training to predict the step time and memory
footprint of a complete layout. Specifically, it models quadratic attention,
chunked SonicMoE throughput saturation, exposed Ulysses and Ring communication
under GPU clock skew, EP group synchronization, and piecewise-linear active
memory. Operator
efficiency, arrival skew, and Ring hiding thresholds all depend on bucket
width, so \sys{} solves in three deterministic stages that every rank runs
inside dataloader prefetch, with no decision broadcasts and no
kernel changes. \textbf{Stage~1 (Topology Crystallizer)} fixes aligned 2D USP
bucket widths and a verified fallback layout. \textbf{Stage~2 (Multi-Route
Portfolio)} explores sample compositions within that topology along
compute-first, memory-first, and regret-driven routes under Ring-overlap and
memory guards, adopting a layout only when the judge predicts a faster step. \textbf{Stage~3 (EP Group Co-Solver)} handles buckets that share
an EP group: it models step time per group, where cross-replica and in-group
imbalance add up, exchanges samples to shorten the slowest group, and then
swaps whole buckets to cut in-group EP wait while holding that gain.

A load balancer is judged on three criteria: model accuracy, solver optimality,
and action-space reach. Calibrated in training, \sys{}'s cost model closes
homogeneous, heterogeneous, and dynamic traces within $\pm 2.6\%$ without
refitting (peak active memory $r \ge 0.9975$). Stage~1 matches the offline
CP-SAT bucket-width multiset on $96.0\%$ of evaluated steps, while Stage~2
performs intra-topology packing and memory swap-repair ($89.9\%$ violation
recovery vs.\ $0\%$ for cross-node merging). At the dataloader boundary with
zero added communication, one untuned \sys{} configuration matches or
outperforms the tested static USP baselines across Load~1$\times$--8$\times$---leading
the best static degree by up to $2.64\%$ while avoiding $+8.9\%$--$+59.2\%$
slowdowns ($-37\%$ step time vs.\ static SP8 at Load~1$\times$) and
Load~8$\times$ thrashing ($+37.4\%$) or OOM---and marks where layer-level
repacking and wide context parallelism take over. Under EP, Stage~3 cuts inter-group skew by
$43\%$ ($-1.58\%$ pooled step time, up to $-1.84\%$) and in-group wait by $28\%$ in replay.\par\vspace{-4mm}
}

\enlargethispage{2mm}\maketitle

%% Page-1 teaser: set in place (not floated) so that it follows the abstract
%% box and precedes the Introduction.
\begin{center}
  \includegraphics[width=\textwidth]{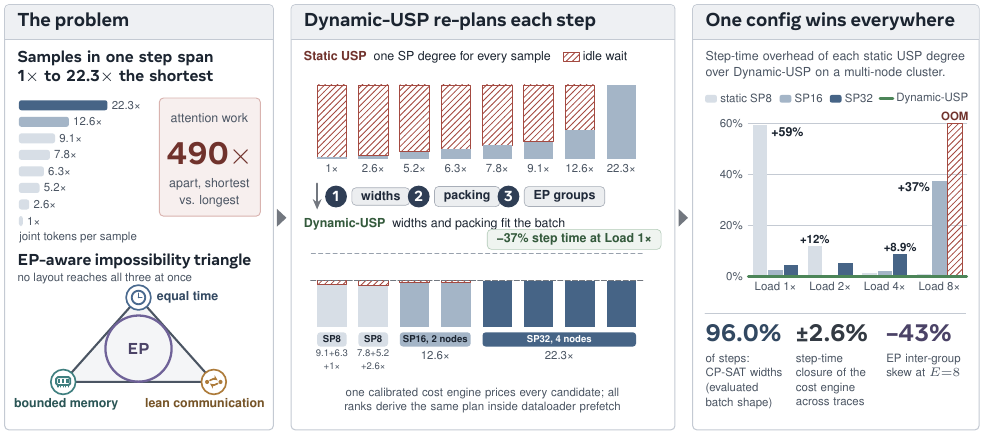}
  \captionof{figure}{\sys{} at a glance. \textbf{Left:} joint sequence lengths span
  $1\times$--$22.3\times$ the shortest sample, a $490\times$ spread in quadratic
  attention work (\S\ref{sec:workload}), and once Expert Parallelism couples
  them no layout attains equal execution time, bounded memory, and lean
  communication together (\S\ref{sec:triangle}). \textbf{Middle:} under one
  static SP degree every node idles behind the longest sample, whereas \sys{}
  re-plans bucket widths, sample packing, and EP group alignment before each
  step (schematic for an illustrative eight-sample micro-batch on a multi-node cluster; the
  $-37\%$ step time is the measured Load~1$\times$ gap to static SP8 in
  Table~\ref{tab:main}). \textbf{Right:} paired step-time overhead of each
  static USP degree over a single untuned \sys{} configuration
  (Table~\ref{tab:main}), with headline results from \S\ref{sec:freeze},
  \S\ref{sec:model-acc}, and \S\ref{sec:eval-ep}.}
  \label{fig:teaser}
\end{center}

%% ============================================================================
\section{Introduction}
\label{sec:intro}

Foundation models for multimodal video generation jointly process visual frames
at varying spatial resolutions and durations alongside text and audio streams,
while increasingly adopting Mixture-of-Experts (MoE) backbones and hybrid full/sparse
attention architectures~\citep{moviegen,opensora,wan}. Within a single training
micro-batch, joint sequence lengths routinely span from $1\times$ to over
$20\times$ the length of the shortest sample---creating more than two orders of magnitude of variance in quadratic attention computation
alongside disparate modality shares across samples. Sequence packing
eliminates wasted padding tokens~\citep{bestfit}, yet packing alone cannot
equalize real execution time: two buckets with identical total token counts can
incur vastly different attention-to-MoE ratios, peak activation footprints,
collective arrival skews, and cross-node communication exposures.
Figure~\ref{fig:teaser} previews the problem, what \sys{} does to one
micro-batch, and the end-to-end outcome.

\subsection{The Multimodal Load-Balancing Design Space}
\label{sec:intro-taxonomy}

From a systems perspective, load imbalance in large-scale multimodal generation
training is not a single phenomenon, but five distinct sources of heterogeneity
manifesting at different granularities of the execution stack:
\begin{enumerate}
\item \textbf{Inter-sample variable-length imbalance}: diverse resolutions,
      durations, and modality mixes across samples within a global batch;
\item \textbf{Intra-layer cross-operator imbalance}: divergence between
      quadratic/linear sequence-parallel (SP) attention work and expert-parallel
      (EP) MoE routing/computation within the same transformer block;
\item \textbf{Inter-layer structural imbalance}: shifting cost ratios across
      model depth, such as alternating fast sparse-attention blocks and heavy
      full-attention blocks, or evolving expert activation distributions from
      shallow to deep layers;
\item \textbf{Inter-module pipeline imbalance}: mismatched scaling laws and
      parallelism preferences across cascaded stages such as perception/text
      encoders, VAEs, and the DiT backbone~\citep{arachne};
\item \textbf{Hardware straggler imbalance}: persistent node-level speed
      differences and transient thermal
      or power-cap clock throttling under dense GEMM/attention bursts.
\end{enumerate}

Every load-balancing mechanism in distributed training ultimately answers one
fundamental question---how to redistribute workload across devices---and is
governed by three orthogonal capability axes: (i)~\emph{Cost-model fidelity}
(whether the objective accurately prices true end-to-end wall-clock time under
hardware constraints), (ii)~\emph{Solver optimality} (whether the search reaches
the Pareto frontier of its action space within online latency budgets), and
(iii)~\emph{Action-space capacity} (whether the permitted redistribution point
has enough combinatorial slack to absorb the skew, or whether small local batch
sizes and layerwise cost inversions exhaust the zero-communication frontier).
Crossing \emph{where} workload redistribution occurs with \emph{whether} extra
communication is introduced yields a closed design-space taxonomy that
encompasses the entire family of multimodal balancing strategies
(Table~\ref{tab:taxonomy}).

\begin{table*}[t]
  \centering
  \caption{Closed design-space taxonomy of workload-redistribution mechanisms in
  multimodal generative training, organized by redistribution locus and
  communication overhead. \sys{} establishes the foundational zero-redistribution
  step-level quadrant, complementing layer-level~\citep{layerwise-repacking} and
  kernel-level~\citep{megaup} mechanisms in our sequence-parallel stack.}
  \label{tab:taxonomy}
  \footnotesize
  \setlength{\tabcolsep}{4.8pt}
  \begin{tabularx}{\textwidth}{@{}l >{\raggedright\arraybackslash}X >{\raggedright\arraybackslash}X >{\raggedright\arraybackslash}X@{}}
    \toprule
    Redistribution locus &
    Zero runtime redistribution comm. &
    Piggybacked on existing collectives &
    Dedicated extra redistribution comm. \\
    \midrule
    \textbf{Dataloader / step boundary} &
      \textbf{\sys{} (this report)}: 2D USP bucket crystallization, multi-route
      sample repacking, and EP group co-solving &
      -- (samples not yet materialized on GPU) &
      Host/device batch migration or parameter hot-switching~\citep{hotspa} \\
    \addlinespace[2pt]
    \textbf{Inter-layer boundary} &
      Static hybrid topology per block type (suffers stragglers on mismatched layers) &
      \emph{Layerwise Repacking}~\citep{layerwise-repacking}: folds parent$\leftrightarrow$child
      layout transitions into mandatory Ulysses exchanges &
      Explicit inter-layer token or key--value (KV) redistribution pass across DP/SP ranks \\
    \addlinespace[2pt]
    \textbf{Intra-layer (Attn $\leftrightarrow$ MoE / kernel)} &
      Operator-local chunking and static shard ownership &
      \emph{MegaUP}~\citep{megaup}: tile-fused projection GEMM + Ulysses exchange
      with runtime shard routing; EP-group piggybacked exchange &
      Helper-rank attention offloading~\citep{dcp,fcp} or cross-node MoE token
      spill \\
    \addlinespace[2pt]
    \textbf{Inter-module boundary (Encoder / VAE $\leftrightarrow$ DiT)} &
      Co-located static data-parallel execution &
       Boundary shard alignment on shared DP communicators &
      Model-level repacking and decoupled cascade staging~\citep{arachne} \\
    \bottomrule
  \end{tabularx}
\end{table*}

Within this unified architecture, \sys{} occupies and solves the foundational
quadrant: \emph{dataloader-level scheduling with zero runtime redistribution
communication}. Before paying for extra runtime data movement or modifying
attention kernels, a large-scale training system must extract the full
performance potential of step-level 2D USP group formation, sample-to-bucket
composition, and EP group alignment---and must rigorously characterize where
this zero-communication Pareto frontier suffices and where layerwise repacking
must take over (\S\ref{sec:discussion-frontier}).

\subsection{Why Dynamic Context Parallelism (DCP) Is Not Enough}
\label{sec:intro-why-not-dcp}

A natural question from prior LLM systems~\citep{hotspa,nvidia-dcp-blog,flexsp,dcp}
is: \emph{why not simply apply Dynamic Context Parallelism (DCP), scale DCP to
wider context-parallel degrees (``wide CP''), or plug a better solver into a
standard DCP planner?} Our in-training analysis reveals that standard DCP
formulations break down on three fundamental fronts in multimodal MoE DiT
training:

\begin{enumerate}
\item \textbf{Substrate breakdown (Wide Pure-CP vs.\ Wide 2D USP).} Scaling pure
      Ring-based CP across $p{=}16$ or $32$ GPUs slices a sequence into $p$
      fragments rotating over a $p$-hop ring. Per-hop attention compute shrinks
      as $1/p^2$ while per-hop key--value (KV) transfer shrinks only as $1/p$; consequently,
      the minimum segment length required to hide forward KV communication grows
      linearly with ring degree (\S\ref{sec:obs-cp-vs-usp}). At degree 32, pure
      Ring-CP inflates the hiding threshold by up to $8\times$ relative to 2D USP
      (intra-node Ulysses degree $U{=}8$ times inter-node Ring degree $R{=}4$), forcing massive unhidden inter-node communication
      while simultaneously pushing short segments below GPU saturation. 2D USP
      is therefore mandatory---yet crossing from intra-node Ulysses ($\mathrm{SP}{=}8$)
      to inter-node Ulysses$\times$Ring ($\mathrm{SP}{=}16,32$) induces a discrete
      phase transition in communication exposure and memory footprint.
\item \textbf{Objective breakdown (1D Additive Surrogates vs.\ Non-Additive
      Constrained Makespan).} Existing dynamic planners~\citep{nvidia-dcp-blog,knapformer,flexsp}
      score buckets by summing per-sample sequence lengths or nominal FLOPs.
      In real multimodal MoE+USP execution, sample costs violate additivity
      ($\mathrm{cost}(A\cup B) \neq \mathrm{cost}(A) + \mathrm{cost}(B)$):
      sub-chunk MoE under-saturation and collective launch floors create
      \emph{sub-additive} gains when co-packing small samples, varlen segment
      setup creates an explicit \emph{sample-count ($n_b$)} penalty at equal
      token volume, and co-packing short samples with a long sample in a Ring
      bucket dilutes the FLOP-weighted mean segment length $\bar s_b = Q_b/J_b$
      (ratio of summed squared lengths $Q_b$ to total tokens $J_b$ in bucket $b$),
      triggering a \emph{super-additive} communication-exposure cliff
      (\S\ref{sec:obs-nonadditive}). Optimizing a scalar FLOP proxy optimizes
      the wrong physical quantity.
\item \textbf{Coupling breakdown (The EP-Aware Compute--Memory--Communication
      Impossibility Triangle).} Ideal distributed training seeks three physical
      properties simultaneously: equal execution time across all ranks with zero
      synchronization bubbles, uniform peak memory below the high-bandwidth
      memory (HBM) ceiling (e.g., active memory below an operating budget $M_0$), and zero redundant
      or exposed communication.
      Under indivisible multimodal samples and per-layer MoE Expert Parallelism,
      these three physical vertices lock into a strict \emph{EP-Aware
      Impossibility Triangle} (\S\ref{sec:triangle}): reducing compute imbalance
      by slicing samples more finely introduces redundant intra-node Ulysses
      all-to-all or crosses the node boundary into exposed Ring traffic and
      $\sim 20\%$ Ring-buffer memory surcharges; conversely, saving SP
      communication via narrow buckets (bucket width $p_b$ narrower than EP group size $E$, $p_b < E$) couples distinct buckets at
      per-layer EP \texttt{dispatch} and \texttt{combine} barriers, amplifying
      both outer inter-group stragglers ($\max_g T_g - \bar T_g$, where $T_g$ is EP group $g$'s completion time and $\bar T_g$ its mean) and inner
      in-group barrier waits ($\max - \min$). Meanwhile, step-time makespan,
      attention cost, MoE cost, and memory footprint follow fundamentally
      distinct mathematical objectives.
\end{enumerate}

\subsection{The \sys{} Approach and Contributions}
\label{sec:intro-contrib}

\begin{figure*}[!t]
  \centering
  \includegraphics[width=\textwidth]{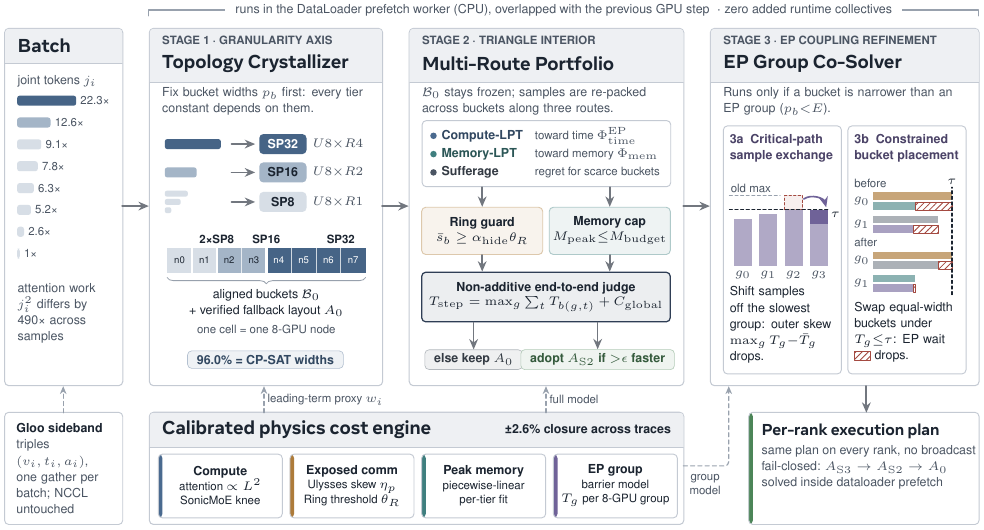}
  \caption{Overview of the three-stage \sys{} architecture, traced on one
  illustrative micro-batch. \textbf{Stage~1 (Topology Crystallizer)} resolves
  the circular dependency of tier-dependent physics by crystallizing a legal,
  rank-aligned 2D USP bucket topology $\mathcal{B}_0$ and verified base layout
  $A_0$ (matching the best-found offline CP-SAT reference multiset on 96.0\% of
  evaluated steps). \textbf{Stage~2 (Multi-Route Intra-Topology Portfolio)}
  explores complementary sample arrangements via longest-processing-time-first
  (Compute-LPT, Memory-LPT) and
  dynamic-regret Sufferage under shared monotone Ring-validity and
  piecewise-linear memory guards, adopting a layout only if the calibrated
  non-additive judge predicts strict end-to-end improvement. \textbf{Stage~3
  (EP Group Co-Solver)} activates when narrow buckets ($p_b < E$) share an EP
  group, shortening the critical path $\max_g T_g$ via sample exchange
  (Stage~3a) and then cutting in-group EP barrier wait via constrained bucket
  placement (Stage~3b). All three
  stages are priced by the calibrated cost engine (\S\ref{sec:model}) and run
  identically on every rank in the dataloader prefetch worker.}
  \label{fig:overview}
\end{figure*}

\sys{} resolves these challenges without placing a slow, non-deterministic MILP
or CP-SAT solver on the synchronous training path. A key insight motivating our
architecture is a \emph{physical circular dependency}: operator throughput
corrections ($\gamma^{(p)}$), GPU-downclocking collective arrival inflation
($\eta_p$), Ring hiding thresholds ($\theta_R$), and per-tier memory slopes all
depend nonlinearly on a bucket's SP size $p_b$. Before bucket widths are
determined, a sample has no well-defined end-to-end marginal cost. \sys{} breaks
this circularity through a three-stage hierarchical solver
(Figure~\ref{fig:overview}) backed by a unified multi-target physics engine:
\begin{enumerate}
\item \textbf{Stage~1 (Topology Crystallizer)} identifies heavy samples using
      distribution-aware thresholds, selects legal power-of-two 2D USP tiers
      from a pruned catalog, and forms contiguous rank-aligned buckets
      $\mathcal{B}_0$ with a guaranteed-executable base assignment $A_0$.
\item \textbf{Stage~2 (Multi-Route Intra-Topology Portfolio)} holds
      $\mathcal{B}_0$ fixed and constructs bounded candidate layouts along
      three complementary pressure directions---longest-processing-time-first
      routes (Compute-LPT and Memory-LPT) plus regret-driven Sufferage---filtered
      by monotone Ring-overlap and
      piecewise-linear peak-memory guards, and adjudicated by the complete
      non-additive end-to-end cost model.
\item \textbf{Stage~3 (EP-Coupled Group Co-Solver)} activates whenever the SP
      catalog includes tiers narrower than the EP group ($p_b < E$). Stage~2
      prices buckets independently; once several buckets share an EP group, step
      time is set by group completion times $T_g$, in which imbalance across
      data-parallel replicas and wait inside each EP group add up. Stage~3 first
      exchanges samples to shorten the slowest group (critical path), then swaps
      whole buckets to cut in-group EP wait without lengthening that path.
\end{enumerate}

Every rank executes the exact same deterministic solve on lightweight modality
token-count triples $(v_i,t_i,a_i)$ (routed tokens $v_i$ and non-routed tokens $t_i,a_i$; Eq.~\eqref{eq:sample-triple}) gathered over a sideband Gloo group in dataloader
prefetch workers---requiring zero NCCL decision broadcasts and zero modifications
to the USP or MoE kernels.

This report makes five principal contributions:
\begin{itemize}
\item \textbf{First-principles problem formulation and the EP-Aware Impossibility
      Triangle (\S\ref{sec:background}--\S\ref{sec:design}).} We characterize
      imbalance propagation across nested SP, EP, and FSDP synchronization
      domains, formalize memory-constrained two-sided skew minimization
      ($\max/\mathrm{avg}$ and $\max-\min$), and establish how EP coupling turns
      the compute--memory--communication trade-off into a strict trilemma that
      defeats scalar DCP proxies and pure wide-CP topologies. Under EP, we model
      step time at the group level, where cross-replica and in-group imbalance
      combine, instead of optimizing either imbalance alone.
\item \textbf{A multi-target, in-training calibrated physics cost engine
      (\S\ref{sec:model}).} We decompose step makespan into validated sub-models
      for FlashAttention segment additivity, chunked SonicMoE saturation,
      downclocking-inflated Ulysses all-to-all, four-class Ring exposure, EP
      group synchronization, and a piecewise-linear active-memory
      model, closing multiple diverse training traces within $\pm 2.6\%$ without
      refitting.
\item \textbf{Empirical audit of coarse topology sufficiency
      (\S\ref{sec:freeze}).} Combining offline CP-SAT reference auditing with
      within-run block-alternating in-training layout injection, we show that
      Stage~1 matches the best-found CP-SAT SP-size multiset on 96.0\% of
            evaluated steps (with joint layout injection saving only $0.39\%$
      measured wall-clock step time on the evaluated workload) and state
      explicit reopening conditions.
\item \textbf{A deterministic three-stage hierarchical co-solver
      (\S\ref{sec:solver}).} We unify topology crystallization, multi-route
      guarded bucket composition, memory-violation swap repair, and two-phase EP
      group co-optimization behind a fail-closed, noise-gated adoption contract;
      the pruned Stage~3a exchange solve grows only $2.5\times$ when the rank
      count grows by nearly two orders of magnitude and stays inside dataloader
      prefetch.
\item \textbf{Comprehensive in-training evaluation (\S\ref{sec:eval}).} On
      a multi-node test cluster across Load 1$\times$--8$\times$, memory-budget sweeps ($0.80$--$1.125\,M_0$), route
      and guard ablations, and $E{=}8$ MoE training, we quantify end-to-end
      speedups, memory safety, online prediction closure, and exact regime
      boundaries.
\end{itemize}

EP coupling arises only when the allowed SP-degree catalog $\mathcal{P}$ contains tiers narrower than the EP
group. The evaluated high-resolution configuration ($\mathcal{P}=\{8,16,32\}$,
$E{=}8$) is decoupled by construction and Stage~3 stays inactive there, so we
evaluate Stage~3 on a smaller MoE DiT of the same family with
$\mathcal{P}=\{1,2,4,8\}$ (\S\ref{sec:eval-ep}).

%% ============================================================================
\section{Why Scalar Dynamic-CP Falls Short: Empirical Observations}
\label{sec:background}

We ground our design in quantitative observations drawn from a larger and a
smaller multimodal MoE Diffusion Transformer trained on 8-GPU NVLink nodes
interconnected by rail-optimized cross-node remote direct memory access (RDMA)
networks.

\subsection{Multimodal Workload Heterogeneity and Four-Statistic Ambiguity}
\label{sec:workload}

In multimodal video-generation training, each sample $i$ carries a modality
token triple
\begin{equation}
  \mathbf{m}_i=(v_i,t_i,a_i),\qquad j_i=v_i+t_i+a_i,
  \label{eq:sample-triple}
\end{equation}
where $v_i$ counts the tokens that traverse the routed MoE experts, $t_i$ and $a_i$
count the remaining tokens that bypass expert routing, and
$j_i$ is the joint sequence length participating in self-attention. For any
logical sequence-parallel bucket $b$ holding sample subset $S_b$ across $p_b$
ranks, four distinct sufficient statistics govern hardware resource consumption:
\begin{equation}
  Q_b=\sum_{i\in S_b}j_i^2,\qquad
  V_b=\sum_{i\in S_b}v_i,\qquad
  J_b=\sum_{i\in S_b}j_i,\qquad
  n_b=|S_b|.
  \label{eq:bucket-stats}
\end{equation}

\begin{table}[t]
  \centering
  \caption{Four-statistic ambiguity: what each bucket statistic governs and why
  any single scalar proxy fails when used alone.}
  \label{tab:stat-ambiguity}
  \small
  \begin{tabularx}{\columnwidth}{@{}l l X@{}}
    \toprule
    Statistic & Primary physical mechanism & Blind spot when used as a standalone proxy \\
    \midrule
    $Q_b = \sum j_i^2$ & Quadratic FlashAttention FLOPs & Blind to the MoE routing share (only part of the tokens), activation memory, and Ring wire bytes \\
    $V_b = \sum v_i$ & Routed SonicMoE expert compute & Blind to non-routed-token compute and quadratic attention skew \\
    $J_b = \sum j_i$ & Activation volume \& collective bytes & Blind to $L^2$ attention concentration and cross-node Ring hiding window $Q_b/J_b$ \\
    $n_b = |S_b|$ & Varlen descriptor \& small-shape overhead & Blind to total token and compute volume \\
    \bottomrule
  \end{tabularx}
\end{table}

\begin{figure}[t]
  \centering
  \includegraphics[width=0.62\linewidth]{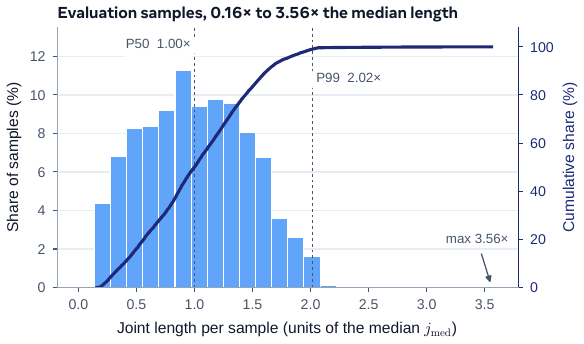}
    \caption{Joint sequence length $j_i$, normalized to the median
  $j_{\mathrm{med}}$, across a large sample set from the anonymized
  high-resolution multimodal workload evaluated in \S\ref{sec:eval} (Load 1$\times$, 2$\times$, and 4$\times$
  consume prefixes of the same stream; no total-length truncation is applied).
  Single-sample quadratic attention FLOPs span over two orders of magnitude.}
  \label{fig:workload}
\end{figure}

Table~\ref{tab:stat-ambiguity} illustrates why no one-dimensional scalar weight
$w_i = f(j_i)$ can faithfully represent a bucket. In our target multimodal MoE DiT
architecture, only a subset of the tokens ($v_i$) traverses the routed MoE experts (selecting
top-$k$ out of hundreds of experts), whereas the remaining tokens bypass
expert routing and join them only in joint
attention. Consequently, two samples with identical $j_i$ can differ
substantially in MoE load $V_b$; conversely, packing many short clips produces a
smaller $Q_b$ than a single ultra-long video clip while generating larger $J_b$
activation pressure, heavier Ulysses all-to-all traffic, and higher segment
count $n_b$. Figure~\ref{fig:workload} shows the empirical joint-length
distribution of a large sample set from our anonymized high-resolution evaluation workload:
lengths span from $0.16\times$ to $3.56\times$ the median length $j_{\mathrm{med}}$
(P99 at $2.02\times$), meaning single-sample quadratic attention work $j_i^2$
varies by over $490\times$ within the same training stream.

\subsection{Observation 1: Wide Pure-CP vs.\ Wide 2D USP and Tier Catalog Pruning}
\label{sec:obs-cp-vs-usp}

When a sample's activation footprint or compute load exceeds a single GPU's
fair share, dynamic schedulers must partition it across $p_b$ devices. A pivotal
architectural question is whether to scale parallelism via one-dimensional
Ring Context Parallelism (``wide CP,'' $U_b{=}1, R_b{=}p_b$)---as in standard
Megatron-Core DCP---or via two-dimensional Unified Sequence Parallelism
(``wide USP,'' $p_b = U_b R_b$ with intra-node Ulysses $U_b$ and inter-node Ring
$R_b$)~\citep{usp}.

\textbf{Why wide pure-CP collapses on multimodal DiTs.} Under Ring degree $R$,
a bucket of joint length $S = J_b$ and squared-length sum $Q_b = \sum_{i\in S_b} s_i^2$
is partitioned into $R$ sequence chunks. In each forward Ring hop, a rank
transmits $c_{kv} S / R$ bytes of KV state over the network (where $c_{kv}$ is the KV bytes transferred per token) while concurrently
computing local blockwise FlashAttention of $4 H_q d Q_b / R^2$ FLOPs, where
$H_q = H / U$ is the per-rank query head count, $H$ is the total query head count, and $d$ is the head dimension. As derived rigorously in
\S\ref{sec:model-comm} (Eq.~\eqref{eq:threshold}), hiding forward KV transfer
behind attention compute requires the FLOP-weighted mean segment length
$\bar s_b = Q_b / J_b$ to satisfy
\begin{equation}
  \bar s_b \;\ge\; \theta_{\mathrm{hide}}(U, R)
  \;=\; R \cdot \frac{c_{kv}}{4 (H/U) d} \cdot \frac{P_{\mathrm{eff}}}{BW_{\mathrm{eff}}},
  \label{eq:cp-vs-usp-hide}
\end{equation}
where $P_{\mathrm{eff}}$ is the effective in-training FlashAttention compute throughput and $BW_{\mathrm{eff}}$ is the effective inter-node Ring bandwidth.
Consider scaling to $p_b = 32$ GPUs across four 8-GPU nodes:
\begin{itemize}
\item \textbf{2D USP ($U{=}8, R{=}4$)}: Ulysses shards attention heads $8\times$
      over high-bandwidth intra-node NVLink, keeping $R{=}4$ across nodes. At
      the evaluated shapes ($c_{kv}/(4 H_q d) = 1$), the conservative hiding
      threshold $\theta_{\mathrm{hide}}(8,4) = \theta_4$ lies right inside
      the natural median-to-P99 length range of high-resolution video
      samples.
\item \textbf{Pure Wide-CP ($U{=}1, R{=}32$)}: How keeping all $H$ query heads on
      every rank changes the prefactor $c_{kv}/(4 H_q d)$ depends on the
      grouped-query attention (GQA) head ratio ($H / H_{kv}$, with $H_{kv}$ KV heads): when
      $H_{kv} \ge U$, Ulysses shards both query and KV heads by $U$, leaving
      $c_{kv}/(4 H_q d) = H_{kv}/H$ unchanged and inflating
      $\theta_{\mathrm{hide}}(1,32)$ by the full $8\times$ jump in $R$ ($32$
      vs.\ $4$); even under extreme GQA ($H_{kv} < U$, where Ulysses replicates
      KV heads), replacing intra-node NVSwitch head sharding with a $32$-rank
      inter-node ring routes KV traffic over slower NICs, slices each sequence
      into $32$ tiny fragments ($s_i / 32 \approx 0.03\,j_{\mathrm{med}}$ at median
      length, below the packed FlashAttention saturation knee $s_{\mathrm{sat}}$ in
      \S\ref{sec:model-compute}), multiplies ring hop latency $t_0 \cdot (R-1)$
      by $10\times$ ($31$ hops vs.\ $3$ hops), and exposes backward dKV tails
      across $32$ stages.
\end{itemize}

\begin{table}[t]
  \centering
    \caption{Evaluated 2D USP tier catalog for high-resolution training ($U{=}8$)
  and the physical regime transition at node boundaries.}
  \label{tab:sp-tiers}
  \small
  \begin{tabularx}{\columnwidth}{@{}c c c l X@{}}
    \toprule
    Tier $p_b$ & $U_b$ & $R_b$ & Physical domain & Dominant scheduling bottleneck \\
    \midrule
    8  & 8 & 1 & 1 node (NVLink) & Quadratic/linear compute balance \& Ulysses clock-skew wait \\
    16 & 8 & 2 & 2-node Ring & $+13\%$ active-memory slope, dKV tail exposure, overlap margin \\
    32 & 8 & 4 & 4-node Ring & $+28\%$ active-memory slope, $\theta_4$ fwd-KV hiding cliff, $3.01\times$ a2a skew \\
    \bottomrule
  \end{tabularx}
\end{table}

\textbf{Phase transition at the node boundary and catalog pruning.} Even with 2D
USP, widening a bucket from SP8 to SP16 or SP32 is \emph{not} a smooth division
of work by $2\times$ or $4\times$: it crosses the node boundary and activates an
entirely new physical regime (Table~\ref{tab:sp-tiers}). Empirical profiling
also explains how the SP catalogs must be pruned at both ends:
\begin{itemize}
\item \emph{Why prune $\mathrm{SP}\in\{1,2,4\}$ in high-resolution regimes?}
      At median-to-maximum sequence lengths ($1.0$--$3.56\,j_{\mathrm{med}}$), $\mathrm{SP}<8$
      exceeds per-GPU activation memory or forces micro-batching so fine that a
      single sample overflows a sub-node slot; starting directly at $\mathrm{SP}{=}8$
      aligns every base bucket with a full 8-GPU NVLink domain and decouples
      intra-node $E{=}8$ expert parallelism (\S\ref{sec:obs-sync}).
\item \emph{Why retain $\mathrm{SP}\in\{1,2,4,8\}$ and forbid uniform $\mathrm{SP}{=}8$
      in shorter-sequence EP regimes?} Conversely, when
      sequences are shorter (roughly $0.07$--$0.56\times$ the high-resolution median), forcing every bucket to
      $\mathrm{SP}{=}8$ just to align with $E{=}8$ forces all 8 GPUs to prepare
      every sample and pay an 8-way Ulysses all-to-all on every layer---lengthening
      measured step time by $49\%$ to $115\%$ (\S\ref{sec:eval-ep}). Intermediate
      tiers $\{1,2,4\}$ are indispensable for communication efficiency, making
      sub-EP coupling unavoidable.
\end{itemize}

\subsection{Observation 2: Three Physical Laws of Sample Non-Additivity}
\label{sec:obs-nonadditive}

Standard DCP and knapsack balancers~\citep{knapformer,nvidia-dcp-blog} assume
that the execution cost of a packed bucket is an additive sum of per-sample
scores, $\mathrm{cost}(A \cup B) = \mathrm{cost}(A) + \mathrm{cost}(B)$. Our
operator-level and in-training measurements contradict this assumption, uncovering
three distinct physical mechanisms that make bucket cost strongly non-additive
(Figure~\ref{fig:nonadditivity}):

\begin{figure*}[t]
  \centering
  \includegraphics[width=\textwidth]{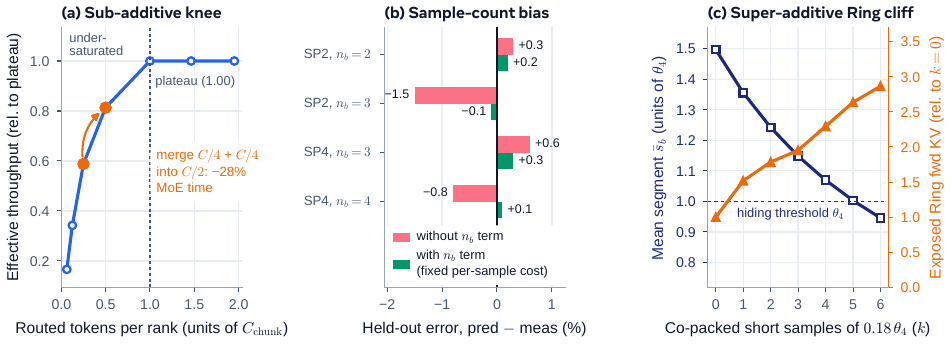}
  \caption{Three empirical mechanisms violating sample cost additivity
  ($\mathrm{cost}(A\cup B) \neq \mathrm{cost}(A) + \mathrm{cost}(B)$).
    \textbf{(a)~Sub-additive saturation knee}: below the
  SonicMoE chunk size $C_{\mathrm{chunk}}$, GPU under-utilization depresses effective throughput;
  co-packing two $C_{\mathrm{chunk}}/4$-routed-token samples into $C_{\mathrm{chunk}}/2$ raises rate
  from $0.59$ to $0.81$ of the plateau and cuts combined MoE time by $28\%$.
  \textbf{(b)~Sample-count ($n_b$) bias}: at matched token volume on held-out
  validation steps, omitting the per-sample overhead shifts bucket prediction
    error from $+0.3\%$ to $-1.5\%$ as SP2 sample count grows from 2 to 3
  (a fixed per-sample cost), flipping cross-tier rankings.
    \textbf{(c)~Super-additive Ring cliff}: co-packing $k$ short $0.18\,\theta_4$
  samples alongside a $1.50\,\theta_4$ anchor in an SP32 bucket dilutes
  $\bar s_b = Q_b/J_b$ from $1.50\,\theta_4$ ($k{=}0$) to $1.003\,\theta_4$ ($k{=}5$)
  and $0.946\,\theta_4$ ($k{=}6$) across the hiding threshold $\theta_4$,
  nearly tripling exposed forward-KV wait ($1.0 \to 2.9$ in units of the $k{=}0$ level).}
  \label{fig:nonadditivity}
\end{figure*}

\begin{enumerate}
\item \textbf{Sub-additivity from Roofline saturation knees and collective
      floors ($\mathrm{cost}(A\cup B) < \mathrm{cost}(A) + \mathrm{cost}(B) + c$).}
            In SonicMoE, routed tokens are processed in chunks of $C_{\mathrm{chunk}}$ tokens
      via grouped GEMMs. Above $C_{\mathrm{chunk}}$ routed tokens/rank, throughput
      plateaus (normalized to $1.00$); below $C_{\mathrm{chunk}}$, insufficient row parallelism
      under-feeds the SMs, dropping throughput to $0.59$ at $C_{\mathrm{chunk}}/4$ and
      $0.17$ at $C_{\mathrm{chunk}}/16$ (Figure~\ref{fig:nonadditivity}a). Co-packing
      two $C_{\mathrm{chunk}}/4$ samples into one bucket pushes routed volume to $C_{\mathrm{chunk}}/2$
      ($0.81$ of the plateau), taking $28\%$ less MoE time than executing them separately,
      while simultaneously amortizing the fixed Ulysses launch floor
      and fixed per-bucket backward overhead.
\item \textbf{Explicit sample-count ($n_b$) non-linearity at equal token sum.}
      Packing $n_b$ variable-length segments into one bucket incurs per-segment
      varlen FlashAttention descriptor setup, non-full tail-tile waste, and
      per-sample dispatch metadata overhead. Across large-scale calibration runs,
      models that depend only on $(Q_b, V_b, J_b)$ suffer systematic drift when
      $n_b$ changes: as an SP2 bucket grows from $2$ to $3$ samples at similar
      total tokens, a count-blind model shifts from $+0.3\%$ to $-1.5\%$ error,
      whereas incorporating the fitted per-sample penalty (a fixed cost per sample at
      SP2) holds error within $\pm 0.3\%$ across all counts
      (Figure~\ref{fig:nonadditivity}b).
\item \textbf{Super-additive Ring exposure cliffs ($\mathrm{cost}(A\cup B) \gg
      \mathrm{cost}(A) + \mathrm{cost}(B)$).} Suppose an SP32 bucket ($R{=}4$)
            holds one long video sample of length $1.50\,\theta_4$ ($\bar s_b = 1.50\,\theta_4 >
      \theta_4$ threshold), keeping most forward Ring KV transfers hidden
      behind attention (a small residual ramp exposure per micro-batch, taken as $1.0$). If a
      greedy balancer ``fills idle compute'' in this wide bucket with short
      samples of length $0.18\,\theta_4$, four fillers raise $J_b$ to $2.22\,\theta_4$ while
      diluting $\bar s_b = (1.50^2 + 4\times 0.18^2)/2.22\,\theta_4 \approx 1.07\,\theta_4$, five
      fillers land right on the $1.003\,\theta_4$ boundary ($2.6\times$ the residual), and a
      sixth pushes $\bar s_b$ to $0.946\,\theta_4$ below the hiding
      threshold---nearly tripling single-micro-batch forward-KV exposure
      ($2.9\times$) and compounding by another order of magnitude per step across larger buckets
      or gradient-accumulation steps (Figure~\ref{fig:nonadditivity}c).
\end{enumerate}

\subsection{Observation 3: Three Nested Synchronization Domains and Skew Propagation}
\label{sec:obs-sync}

\begin{figure*}[t]
  \centering
  \includegraphics[width=\textwidth]{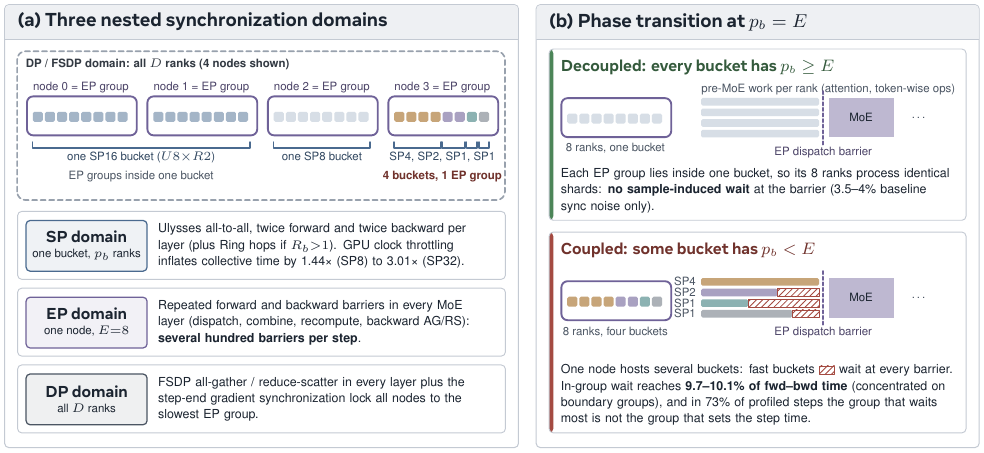}
  \caption{Nested synchronization domains and the phase transition of
    imbalance propagation in the larger multimodal MoE DiT. \textbf{(a)}~The
  three domains on the cluster: an SP bucket spans $p_b$ ranks and
  synchronizes at Ulysses all-to-all (plus Ring hops when $R_b > 1$); every
    8-GPU node is one EP group with repeated forward and backward barriers per MoE
  layer (several hundred per step in the larger model with full activation
  checkpointing); FSDP collectives lock all $D$ ranks. Wide buckets
  contain whole EP groups (nodes~0--2), whereas narrow buckets share one EP
  group (node~3). \textbf{(b)}~When $\forall b,\, p_b \ge E$, EP groups lie
  strictly inside single buckets (Decoupled Phase); when $\exists b,\, p_b < E$,
  narrow buckets share an EP node (Coupled Phase), creating distinct inner
  barrier waits and outer group stragglers.}
  \label{fig:sync-domains}
\end{figure*}

A transformer step in multimodal MoE+USP training is governed by three nested
collective domains that synchronize at every single layer
(Figure~\ref{fig:sync-domains}a):
\begin{itemize}
\item \textbf{SP domain ($p_b$ contiguous ranks)}: synchronizes twice in forward
      and twice in backward/recompute via Ulysses head-to-sequence all-to-all
      (plus Ring P2P hops when $R_b > 1$). Even though each rank in bucket $b$
      executes identical nominal FLOPs, dense compute induces uneven thermal/power
      GPU clock throttling ($\sim 6\%$
      persistent speed spread across cards), causing fast ranks to wait at every
      all-to-all and inflating per-step collective time by $\eta_{p_b} = 1.44\times$
      (SP8) to $3.01\times$ (SP32) (\S\ref{sec:model-dev}).
\item \textbf{EP domain ($E{=}8$ intra-node ranks)}: our SonicMoE EP
      backend shards the routed experts across the 8 GPUs of each node using
      NVSwitch multicast AllGather (\texttt{dispatch}) and in-switch ReduceScatter
      (\texttt{combine}). Under full activation checkpointing (with the attention-recompute cache skipping
      attention recomputation), \emph{every MoE layer enforces repeated forward
      and backward EP barriers} (forward dispatch and combine, recompute dispatch, recompute
      combine, backward AG, and backward RS passes). With offloaded
      recompute, as in our smaller-model EP runs, the recompute \texttt{combine}
      disappears and each MoE layer has one fewer EP barrier.
\item \textbf{DP/Replica domain ($D$ ranks across nodes)}: host-driven FSDP2/TIDE
      all-gather and reduce-scatter collectives, together with the loss
      all-reduce and step-end gradient synchronization, lock progress across all
      EP groups.
\end{itemize}

Tracing arrival-time differences from one barrier to the next establishes two
fundamental propagation laws and one consequence for the scheduling
objective:
\begin{enumerate}
\item \textbf{Non-cancellable intra-layer maxima.} Between layer $l{-}1$'s EP
      \texttt{combine} and layer $l$'s EP \texttt{dispatch}, each rank executes its local
      projections, normalization, FlashAttention, and other token-wise
      operations. At \texttt{dispatch}, all 8 ranks in
      EP group $g$ are pulled to the slowest member $\max_{b\subseteq g}(s^2\text{ work}
      + s\text{ work})$. Immediately afterward, \texttt{combine} pulls all 8 ranks to
      the heaviest expert-routed rank $\max_{r\in g}(\mathrm{router}_r)$, whose
      scale grows with total group routed tokens $V_g = \sum_{b\subseteq g} V_b$.
      Because a hard barrier separates the two intervals, \emph{an advantage in
      attention never cancels a disadvantage in expert routing}.
\item \textbf{Binary coupling phase transition at $p_b = E$
      (Figure~\ref{fig:sync-domains}b).} When every bucket
      satisfies $p_b \ge E$ (e.g., $\mathrm{SP}\in\{8,16,32\}$ at $E{=}8$), rank
      alignment guarantees that every 8-GPU EP group resides entirely inside a
      single bucket; all 8 ranks process identical $(Q_b, J_b)$ shards, leaving
      zero sample-induced wait at EP \texttt{dispatch} ($3.5\%$--$4\%$ baseline sync
      noise only). Conversely, whenever $\exists b,\, p_b < E$ (e.g.,
      $\mathrm{SP}\in\{1,2,4,8\}$), one EP node hosts multiple distinct buckets:
      measured in-group EP wait rises to $9.7\%$--$10.1\%$ of forward--backward
            time on our smaller-model EP traces (concentrated on boundary groups
      mixing SP1 and wider buckets).
\item \textbf{Two imbalances, one step time.} Once buckets share EP groups, two
      different imbalances shape the step. Inside a group, fast buckets wait for
      the slowest one at every EP barrier (in-group EP imbalance). Across groups,
      the slowest group holds every data-parallel replica at the loss all-reduce
      and the step-end gradient synchronization (cross-replica imbalance). The
      two do not coincide: in $73\%$ of Nsight-profiled steps, the group with
      the largest internal wait ($\max - \min$) is \emph{not} the slowest
      group ($\max_g T_g$). Balancing in-group wait alone therefore does not
      shorten the step: whole-bucket placement cuts measured in-group wait by
            $5\%$--$8\%$ yet leaves the measured critical path unchanged ($-0.02\,\sigma_0$
      per step, 95\% CI $\pm 0.34\,\sigma_0$, where $\sigma_0$ is the baseline
      cross-replica skew used as the time unit in \S\ref{sec:eval-ep}). Neither per-rank
      cost nor either imbalance alone predicts step time; it has to be modeled
      per group, where both add up.
\end{enumerate}

%% ============================================================================
\section{Problem Formulation and the EP-Aware Impossibility Triangle}
\label{sec:design}

Building on the empirical laws of \S\ref{sec:background}, we formulate dynamic
sequence-parallel scheduling from first principles, establish how Expert
Parallelism reshapes the fundamental compute--memory--communication trade-off
into a strict impossibility triangle, and show why a multi-stage hierarchical
decomposition is physically required.

\subsection{Memory-Constrained Two-Sided Makespan Optimization}
\label{sec:problem}

Consider a global micro-batch of $N$ multimodal samples $\mathcal{S}=\{1,\dots,N\}$
scheduled onto $D$ data-parallel ranks partitioned into $G = D/E$ contiguous
intra-node EP groups $\mathcal{G}=\{0,\dots,G{-}1\}$ of width $E$ (with $E{=}1$
recovering pure non-EP training). Let $\mathcal{P}\subset 2^{\mathbb{N}}$ denote
the configuration's legal 2D USP tier catalog, where each tier $p = U_p R_p \in \mathcal{P}$
composes intra-node Ulysses degree $U_p$ with inter-node Ring degree $R_p$.
A \emph{parallel topology} $\mathcal{B} = \{b=(r_b, p_b)\}$ is a contiguous,
rank-aligned partition of $[0, D)$: each bucket $b$ spans ranks $[r_b, r_b+p_b)$
with $p_b \mid r_b$ and $\sum_{b\in\mathcal{B}} p_b = D$. An \emph{assignment}
$x: \mathcal{S} \to \mathcal{B}$ maps every sample to exactly one bucket,
inducing sample subsets $S_b(x) = \{i \in \mathcal{S} : x(i) = b\}$ that are
non-empty ($|S_b(x)| \ge 1$).

\textbf{Constrained end-to-end objective.} Unlike proxy-driven DCP planners that
minimize length variance or nominal FLOP sums, true training throughput is
governed by the wall-clock time of the slowest rank at the step-end gradient
barrier, subject to hard HBM capacity limits and cross-node overlap validity:
\begin{align}
  (\mathcal{B}^*, x^*) = \arg\min_{\substack{\mathcal{B}\in\mathcal{T}\\ x\in\mathcal{F}(\mathcal{B})}} \;
  & T_{\mathrm{step}}(\mathcal{B}, x)
    = \max_{r \in [0, D)} \Big(
      T_{\mathrm{comp}}(r)
      + T_{\mathrm{comm}}^{\mathrm{exp}}(r)
      + T_{\mathrm{wait}}(r)
    \Big) + C_{\mathrm{global}}
  \label{eq:joint} \\
  \text{s.t.} \quad
  & M_{\mathrm{peak}}\big(S_b(x), p_b\big) \le M_{\mathrm{budget}}
    \quad \forall b \in \mathcal{B},
  \label{eq:mem-constraint} \\
  & \bar s_b(x) = \frac{Q_b(x)}{J_b(x)} \ge \theta_{\mathrm{domain}}(R_b)
    \quad \forall b \in \mathcal{B},\; R_b > 1,
  \label{eq:ring-domain-constraint}
\end{align}
where $T_{\mathrm{comp}}(r)$ is pure kernel busy time on rank $r$,
$T_{\mathrm{comm}}^{\mathrm{exp}}(r)$ is unhidden Ulysses and Ring communication
time, $T_{\mathrm{wait}}(r)$ aggregates intra-bucket clock-skew wait and
intra-group EP barrier wait, $C_{\mathrm{global}}$ is layout-invariant step
overhead, and $M_{\mathrm{budget}}$ is the active-memory ceiling (e.g.,
an operating budget $M_0$ per GPU that leaves headroom for caching-allocator fragmentation).

\textbf{Two-sided skew decomposition ($\max/\mathrm{avg}$ vs.\ $\max-\min$).}
Evaluating $T_{\mathrm{wait}}(r)$ across the nested synchronization domains of
\S\ref{sec:obs-sync} exposes a two-sided skew structure over EP groups
$g \in \mathcal{G}$. Let $\mathcal{B}(g) = \{b \in \mathcal{B} : b \cap g \neq \emptyset\}$
be the buckets that overlap group $g$: when $p_b < E$ these are the narrow
buckets packed into $g$, and when $p_b \ge E$ it is the single bucket that
contains $g$ (SP buckets are aligned intervals). With group completion time
$T_g$ (forward pass up to the loss all-reduce plus backward pass up to the last
EP barrier),
\begin{equation}
  \mathcal{S}_{\mathrm{outer}}(\mathcal{B}, x)
  \;=\; \frac{\max_{g\in\mathcal{G}} T_g}{\frac{1}{G}\sum_{g\in\mathcal{G}} T_g},
  \qquad
  \mathcal{S}_{\mathrm{inner}}(\mathcal{B}, x)
  \;=\; \sum_{g\in\mathcal{G}} \Big( \max_{b\in\mathcal{B}(g)} A_b(x) - \min_{b\in\mathcal{B}(g)} A_b(x) \Big),
  \label{eq:two-sided-skew}
\end{equation}
where $A_b(x)$ denotes the step-accumulated pre-MoE execution time of bucket $b$
between consecutive EP synchronizations. In the evaluation we report the outer
skew as the difference $\max_g T_g - \overline{T}_g$, normalized to its Stage-1 baseline value $\sigma_0$.
$\mathcal{S}_{\mathrm{outer}}$ is the \emph{cross-replica} imbalance: the
slowest group holds every data-parallel replica at the loss all-reduce and the
step-end gradient synchronization, so $\max_g T_g$ is the critical path.
$\mathcal{S}_{\mathrm{inner}}$ is the \emph{in-group EP} imbalance: whenever
$p_b < E$, fast buckets inside group $g$ stall at every per-layer EP barrier
(repeated in the forward and backward pass of every MoE layer) waiting for the
group's heaviest bucket. It vanishes in the decoupled phase, where
$|\mathcal{B}(g)| = 1$. In-group wait wastes device cycles, but it lengthens
the step only through the group that is already slowest; $T_g$ captures both
effects, which is why \sys{} optimizes $\max_g T_g$ first and $\mathcal{S}_{\mathrm{inner}}$
only within the slack that remains. Ideal load balancing seeks equal rank
execution time ($\mathcal{S}_{\mathrm{outer}} = 1, \mathcal{S}_{\mathrm{inner}} = 0$),
uniform bounded memory ($M_{\mathrm{peak}} \le M_{\mathrm{budget}}$), and zero
excess or exposed communication simultaneously.

\subsection{EP-Aware Compute--Memory--Communication Impossibility Triangle}
\label{sec:triangle}
\label{sec:triangle-controls}

\begin{figure*}[t]
  \centering
  \includegraphics[width=\textwidth]{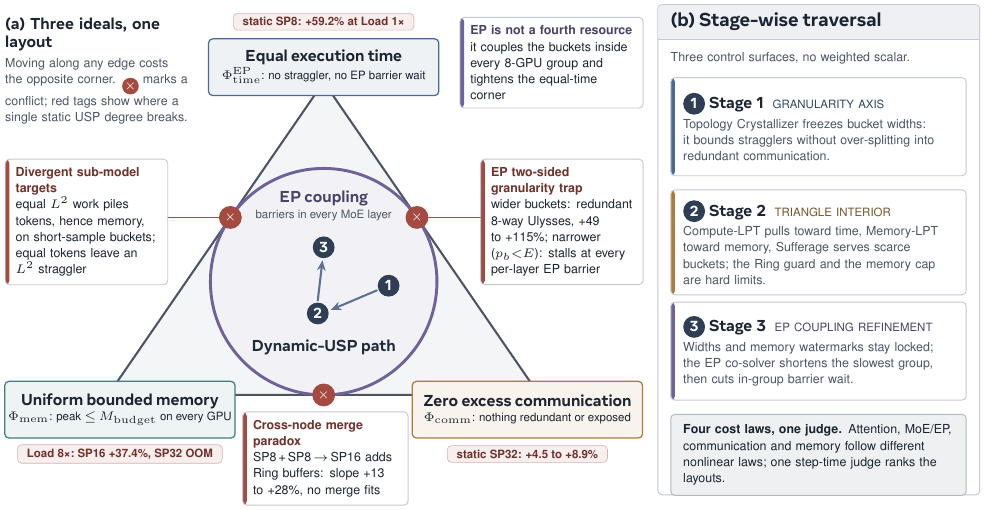}
  \caption{The EP-Aware Compute--Memory--Communication Impossibility Triangle
  and \sys{}'s multi-stage traversal. \textbf{(a)}~Hardware efficiency is
  governed by three physical vertices---equal rank execution time
  ($\Phi_{\mathrm{time}}^{\mathrm{EP}}$), uniform bounded peak memory
  ($\Phi_{\mathrm{mem}}$), and zero redundant/exposed communication
  ($\Phi_{\mathrm{comm}}$)---whose pairwise edges are locked in conflict by
  $L^2$-vs.-$L$ multimodal scaling (divergent sub-model targets), the EP
  two-sided granularity trap, and the cross-node Ring buffer merge paradox.
  Expert Parallelism is a coupling, not a fourth vertex: it tightens equal
  execution time and, through it, the edges that meet there (inscribed ring),
  and red tags mark where a single static USP degree breaks
  (Table~\ref{tab:main}). \textbf{(b)}~Because attention, MoE/EP,
  communication, and peak memory follow distinct nonlinear cost functions rather
  than a single scalar proxy, \sys{} evaluates them under one unified makespan
  judge and traverses the triangle across Stages~1--3.}
  \label{fig:triangle}
\end{figure*}

In distributed systems, hardware resources reduce to three physical pillars:
\emph{compute time}, \emph{device memory}, and \emph{interconnect bandwidth}.
Expert Parallelism is not a separate fourth hardware resource; rather, EP acts
as a structural coupling operator that transforms the classic compute--memory--communication
trade-off into a far stricter \emph{EP-Aware Impossibility Triangle}
(Figure~\ref{fig:triangle}a). EP tightens the equal-time vertex: without EP,
buckets only need to finish together at the step-end barrier; with narrow
buckets, ranks must also arrive together at every EP barrier inside each group.
EP \texttt{dispatch} and \texttt{combine} are existing collectives of the
model, so \sys{} adds no EP communication; it only changes which buckets meet
at each barrier. Under any candidate layout $(\mathcal{B}, x)$,
three vertex potentials measure deviation from the three physical ideals:
\begin{align}
  \Phi_{\mathrm{time}}^{\mathrm{EP}}(\mathcal{B},x)
    &= \max_{g\in\mathcal{G}} \Big(\max_{b\in\mathcal{B}(g)} A_b(x) + M\big(V_g(x)\big)\Big), \label{eq:tri-time}\\
  \Phi_{\mathrm{mem}}(\mathcal{B},x)
    &= \max_{b\in\mathcal{B}} M_{\mathrm{peak}}\big(S_b(x), p_b\big), \label{eq:tri-mem}\\
  \Phi_{\mathrm{comm}}(\mathcal{B},x)
    &= \max_{b\in\mathcal{B}} \Big(T_{\mathrm{a2a},b}^{\mathrm{red}}(x) + T_{\mathrm{ring},b}^{\mathrm{exp}}(x)\Big), \label{eq:tri-comm}
\end{align}
where $\Phi_{\mathrm{time}}^{\mathrm{EP}}$ is the EP-coupled critical path:
each group waits at \texttt{dispatch} for its slowest overlapping bucket
($\max_{b\in\mathcal{B}(g)} A_b$) and then runs MoE over the routed tokens $V_g$ it receives. In the decoupled phase ($\forall b,\, p_b \ge E$)
$\mathcal{B}(g)$ is a single bucket and $V_g = V_b E/p_b$, so the vertex
reduces to the bucket-level model $\max_b [A_b + M(V_b E/p_b)]$. In-group wait
$\mathcal{S}_{\mathrm{inner}}$ is not added to this vertex---it already sits
inside the inner maximum---and is treated as a secondary objective;
$\Phi_{\mathrm{mem}}$ captures piecewise-linear active memory, and
$\Phi_{\mathrm{comm}}$ captures redundant intra-node Ulysses exchanges alongside
exposed inter-node Ring transfers. These three quantities
$(\Phi_{\mathrm{time}}^{\mathrm{EP}}, \Phi_{\mathrm{mem}}, \Phi_{\mathrm{comm}})$
are diagnostic potentials quantifying pressure on distinct hardware axes rather
than additive components of step time. Crucially, \emph{step-time makespan
($T_{\mathrm{step}}$), quadratic attention cost, routed MoE cost, and
piecewise-linear memory cost are four mathematically distinct functions}
(Figure~\ref{fig:triangle}b). On indivisible multimodal samples, optimizing
along any edge of the triangle penalizes at least one opposing vertex:

\begin{enumerate}
\item \textbf{Execution balance ($\Phi_{\mathrm{time}}^{\mathrm{EP}}$) $\leftrightarrow$
      Zero excess communication ($\Phi_{\mathrm{comm}}$): The EP Two-Sided
      Granularity Trap.} Reducing execution imbalance naturally demands finer
      parallel slicing ($p_b \uparrow$), which immediately creates redundant
      communication---yet under EP, \emph{both} ends of the granularity axis are
      trapped. Slicing wider up to $p_b = E = 8$ on short/medium sequences
      eliminates sub-EP bucket coupling only by forcing every sample through
      redundant 8-way Ulysses all-to-all collectives ($+49\%$ to $+115\%$ step
      time, \S\ref{sec:eval-ep}), while slicing across nodes ($p_b \in \{16,32\}$)
      incurs $1.92\times$--$3.01\times$ downclocking arrival skew and Ring dKV
      tail exposure. Conversely, keeping buckets narrow ($p_b < E$) to save SP
      communication packs heterogeneous buckets into the same 8-GPU EP group,
      converting saved wire traffic into stalls at every per-layer EP barrier
            (repeated in every layer of our smaller-model runs; $\mathcal{S}_{\mathrm{inner}} > 0$). Even at fixed cross-node topology,
      co-packing $k > 0$ short filler samples ($s < \bar s_b$) to equalize
      compute dilutes the hiding window:
      \begin{equation}
        \frac{Q_b + k s^2}{J_b + k s} \;<\; \frac{Q_b}{J_b} \;=\; \bar s_b,
        \label{eq:sbar-dilution}
      \end{equation}
      raising Ring wire bytes while pushing $\bar s_b$ across
      Eq.~\eqref{eq:cp-vs-usp-hide}'s forward-KV exposure cliff.
\item \textbf{Execution balance ($\Phi_{\mathrm{time}}^{\mathrm{EP}}$) $\leftrightarrow$
      Uniform bounded memory ($\Phi_{\mathrm{mem}}$): Divergent Sub-Model Targets.}
      Suppose a narrow bucket of width $p_s$ packs $k$ short samples of length
      $s$, while a wide bucket of width $p_w$ holds one long sample of length
      $L > s$. Equalizing per-rank quadratic attention work requires
      \begin{equation}
        \frac{k s^2}{p_s} \;\approx\; \frac{L^2}{p_w}
        \qquad\Longrightarrow\qquad
        \frac{k s}{p_s} \;\approx\; \frac{L}{p_w}\cdot\frac{L}{s} \;>\; \frac{L}{p_w}.
        \label{eq:triangle-short-long}
      \end{equation}
      Aligning $L^2$ attention work concentrates linear token density $J_b/p_b$---and
      thus activation memory---onto the narrower bucket, risking HBM overflow;
      reversing the placement to equalize memory leaves the wide bucket as an
      $L^2$ straggler. Under EP, equalizing joint tokens $J_b$ also fails to
      equalize routed tokens $V_g = \sum_{b\subseteq g} V_b$ across
      nodes, leaving non-cancellable MoE \texttt{combine} skew.
\item \textbf{Uniform bounded memory ($\Phi_{\mathrm{mem}}$) $\leftrightarrow$
      Zero excess communication ($\Phi_{\mathrm{comm}}$): The Cross-Node Merge
      Paradox.} When an intra-node SP8 bucket approaches $M_{\mathrm{budget}}$,
      widening or merging buckets across nodes ($\mathrm{SP8}+\mathrm{SP8}\to\mathrm{SP16}$)
      activates inter-node Ring communication \emph{and} allocates persistent
      Ring KV/dKV staging buffers that steepen the active-memory slope by
      $13\%$--$28\%$ (\S\ref{sec:model-memory}), cutting per-GPU token capacity
            at the operating budget $M_0$ by $\sim 20\%$ and causing cross-node merges to fail memory
      admission (\S\ref{sec:eval-memory}).
\end{enumerate}

\begin{figure*}[t]
  \centering
  \includegraphics[width=\textwidth]{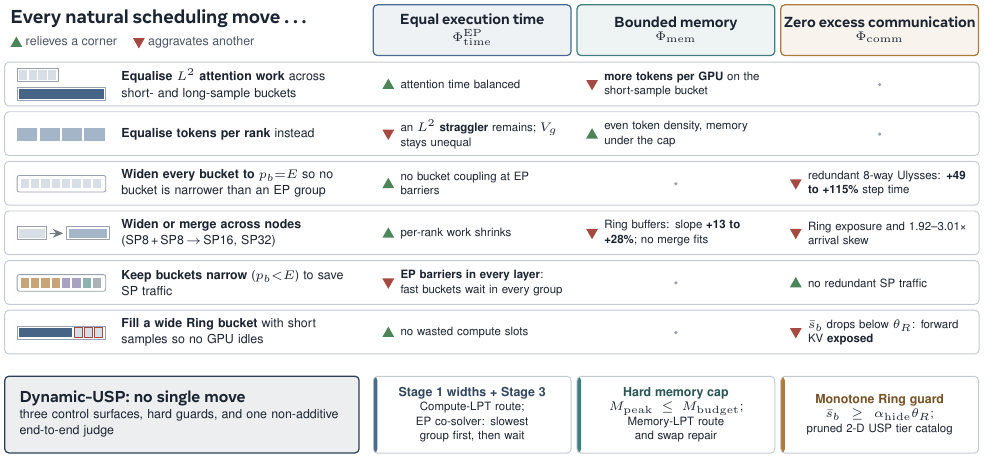}
  \caption{The EP-Aware Impossibility Triangle as a tension matrix. Each row is
  a natural scheduling move; a green up-triangle marks the vertex it relieves
  and a red down-triangle the vertex it aggravates (measurements from
  \S\ref{sec:model-memory}, \S\ref{sec:eval-memory}, and \S\ref{sec:eval-ep}).
  The last row names the \sys{} mechanism that owns each vertex.}
  \label{fig:tension-matrix}
\end{figure*}

Figure~\ref{fig:tension-matrix} restates these conflicts operationally: every
natural scheduling move relieves one vertex and aggravates another, so no
single greedy rule can traverse the triangle.

\textbf{Traversing the EP-Aware Triangle across three control surfaces.}
Rather than collapsing $(\Phi_{\mathrm{time}}^{\mathrm{EP}}, \Phi_{\mathrm{mem}},
\Phi_{\mathrm{comm}})$ into an ad-hoc weighted scalar, \sys{} traverses the
triangle systematically across Stages~1--3 (Figure~\ref{fig:triangle}b):
(i)~\emph{Stage~1 (Granularity axis)} crystallizes per-sample bucket widths
$\mathcal{B}_0$ to bound coarse stragglers without over-splitting into redundant
communication;
(ii)~\emph{Stage~2 (Triangle interior)} explores multi-objective candidate
directions (Compute-LPT toward bucket-level execution balance, Memory-LPT
toward $\Phi_{\mathrm{mem}}$, and Sufferage for scarce-bucket regret) bounded by
hard Ring-validity ($\Phi_{\mathrm{comm}}$) and active-memory swap-repair
($\Phi_{\mathrm{mem}}$) guards, letting the unified end-to-end step-time judge
pick the fastest valid point; and
(iii)~\emph{Stage~3 (EP coupling refinement)} corrects what the bucket-level
objective misses when buckets share an EP group. It keeps bucket widths, hence
communication domains, and the per-rank token high-water mark fixed, so it adds
no communication and raises no modeled per-rank token peak; Stage~3a lowers the critical path
$\Phi_{\mathrm{time}}^{\mathrm{EP}}$ (cross-replica imbalance), and Stage~3b
then lowers $\mathcal{S}_{\mathrm{inner}}$ (in-group EP imbalance) without
raising it.

\subsection{Why Direct One-Stage Solving Fails: Circular Dependency of Tier Physics}
\label{sec:why-hierarchical}

A critical architectural question is why \sys{} decomposes solving into stages
instead of running a single end-to-end solver directly from raw samples. Beyond
the exponential combinatorial size of the joint partition-and-packing space
$\mathcal{T}\times\mathcal{F}(\mathcal{B})$, our calibration uncovered a deeper
\emph{physical circular dependency}:
\begin{itemize}
\item \textbf{Tier-dependent efficiency and skew factors}: In-block operator
      residual multipliers $\gamma^{(p)}_{\mathrm{fwd}}, \gamma^{(p)}_{\mathrm{bwd}}$
      ($1.07\text{--}1.19$), GPU-downclocking Ulysses inflation factors
      $\eta_p$ ($1.44$ at SP8, $1.92$ at SP16, $3.01$ at SP32), per-tier EP
            synchronization intercepts $c_p$ (in ratio $1:7.9:17.8$ at SP1/2/4), and active
      memory slopes $b_{1,p}$ (in ratio $1:1.13:1.28$ at SP8/16/32) are all
      explicit functions of the bucket's SP degree $p_b$.
\item \textbf{Composition-dependent overlap thresholds}: Whether a sample incurs
      exposed cross-node Ring KV cost depends on the final bucket's aggregate
      ratio $\bar s_b = (\sum_{i\in S_b} j_i^2)/(\sum_{i\in S_b} j_i)$ relative
      to $\theta_{\mathrm{hide}}(U_b, R_b)$, which does not exist until both
      $R_b$ and co-packed partners $S_b$ are known.
\end{itemize}
Consequently, when SP sizes are still undecided, no exact per-sample end-to-end
cost coefficient can be substituted into a single-pass linear or knapsack
formulation. At the same time, placing an iterative branch-and-bound solver with
a wall-clock timeout on every rank is not acceptable in training: slight CPU jitter
across a large number of ranks would cause different ranks to hit the timeout at
different search nodes, producing divergent USP communicator plans and
deadlocking collective execution.

\sys{} breaks this circularity cleanly: Stage~1 uses a fast, order-faithful
quadratic-plus-linear surrogate to crystallize the coarse bucket topology
$\mathcal{B}_0$ (which our CP-SAT audit in \S\ref{sec:freeze} shows already
matches the best-found reference multiset on $96.0\%$ of evaluated steps); once
$\mathcal{B}_0$ fixes every bucket's $(U_b, R_b)$, all tier-dependent physics
constants become exact knowns for Stage~2 and Stage~3 to optimize composition
and EP alignment deterministically.

%% ============================================================================
\section{Multi-Target Physics and In-Training Calibrated Cost Engine}
\label{sec:model}

Fast candidate construction requires lightweight, order-faithful marginals,
whereas trustworthy layout selection requires pricing the full non-additive
physics of complete buckets and EP groups. Our cost engine provides four coupled
sub-models---compute (\S\ref{sec:model-compute}), exposed communication
(\S\ref{sec:model-comm}), piecewise-linear peak memory (\S\ref{sec:model-memory}),
and EP group synchronization (\S\ref{sec:model-ep})---backed by a four-layer
in-training calibration protocol (\S\ref{sec:model-design}--\S\ref{sec:model-boundary}).

\subsection{Architectural Requirements and Design Invariants}
\label{sec:model-why}

Three operational requirements dictate the mathematical structure of the engine:
\begin{enumerate}
\item \textbf{Complete-layout accounting order (``sum within bucket, max across
      groups'').} Step time is determined by the slowest group across the sum of
      its constituent compute, exposed communication, and barrier waits. Taking
      separate maxima of compute, all-to-all, and Ring across ranks would
      fabricate a phantom bottleneck that never occurs on any physical GPU.
\item \textbf{Zero per-tier systematic bias.} Because Stage~2 moves samples
      across SP8, SP16, and SP32 buckets, central step-level bias cancels in
      comparisons, whereas any systematic bias between tiers directly flips
      cross-tier rankings. Per-tier closure therefore stands alongside global
      closure as a mandatory acceptance gate (\S\ref{sec:model-acc}).
\item \textbf{Counterfactual extrapolation via white-box mechanism decomposition.}
      Candidate layouts proposed by the solver are counterfactual sample
      combinations that may never have appeared in historical logs. Black-box
      regressors only interpolate past schedules; decomposing cost into
      \emph{structural execution-graph event counts $\times$ calibrated physical
      rate/latency curves} generalizes across unseen compositions while keeping
      every term independently falsifiable on CPU in microseconds.
\end{enumerate}

Four invariants govern calibration throughout this section: (i)~operator and
collective invocation counts are derived analytically from the autograd/AC
execution graph and audited to zero tolerance before any fitting; (ii)~the only
multiplicative residual $\gamma^{(p)}$ and additive constant $C_{\mathrm{global}}$
must be backed by kernel-level trace attribution; (iii)~every sub-model declares
an explicit validity domain and flags out-of-domain states rather than silently
extrapolating; and (iv)~all numerical constants reside in a versioned JSON
calibration asset, with solver code strictly read-only.

\subsection{Compute Sub-Models: Attention, Chunked MoE, and Residual \texorpdfstring{$\gamma^{(p)}$}{gamma(p)}}
\label{sec:model-compute}
\label{sec:model-form}

In the decoupled-EP regime ($\forall b,\, p_b \ge E$, extended to $p_b < E$ in
\S\ref{sec:model-ep}), the per-micro-batch execution time of bucket $b$ at
parallel degree $p_b = U_b R_b$ and the resulting step time are modeled as
\begin{equation}
  T_b \;=\;
  \gamma^{(p_b)}_{\mathrm{fwd}}\big(T^{\mathrm{fa}}_{\mathrm{fwd},b}
    + T^{\mathrm{moe}}_{\mathrm{fwd},b}\big)
  + \gamma^{(p_b)}_{\mathrm{bwd}}\big(T^{\mathrm{fa}}_{\mathrm{bwd},b}
    + T^{\mathrm{moe}}_{\mathrm{bwd},b}\big)
  + T_{\mathrm{a2a},b}
  + T_{\mathrm{ring},b},
  \label{eq:bucket-time}
\end{equation}
\begin{equation}
  T_{\mathrm{step}} \;=\; \max_{g}\sum_{t=1}^{m} T_{b(g,t)} + C_{\mathrm{global}},
  \label{eq:step-time}
\end{equation}
where $b(g,t)$ is the bucket executed by data-parallel group $g$ in micro-batch
$t \in \{1,\dots,m\}$. In mixed-tier steps, each bucket reads the exact
$(\gamma^{(p_b)}, \eta_{p_b})$ parameters of its own tier $p_b$; no ad-hoc
``mixed-tier fudge factor'' exists.

\textbf{FlashAttention quadratic additivity law.} Variable-length packing
executes each sample $i \in S_b$ as an independent diagonal block of length
$s_i = j_i$, while paying a fixed per-segment descriptor setup and tail-tile
underfill fee $c_{\mathrm{seg}}$:
\begin{equation}
  T_{\mathrm{call}}^{\mathrm{fa}} \;\approx\; \frac{\mathrm{FLOPs}}{P_{\mathrm{fa}}} + c_{\mathrm{seg}}\cdot n_b,
  \qquad
  \mathrm{FLOPs}_{\mathrm{fwd}} \;=\; \frac{4 H_q d}{R_b}\sum_{i\in S_b} s_i^2,
  \label{eq:fa-law}
\end{equation}
where $H_q = H / U_b$ is the Ulysses-sharded query head count per rank, $d$ is
the head dimension, Ring partitioning divides total bucket attention FLOPs across
$R_b$ ranks, and backward FLOPs equal $2.5\times$ forward (two forward GEMMs
$QK^\top, PV$ versus four backward GEMMs plus one attention-score recomputation).
Joint fitting across multiple packed segment compositions yields a backward
rate $P_{\mathrm{fa}}$ of about $0.89\times$ the forward rate and a backward
$c_{\mathrm{seg}}$ of about $4.8\times$ the forward one ($\pm 15\%$
offline envelope; in-training forward runs $5\%$--$6\%$ faster due to L2/kernel
residency, recorded as offline-to-training factor $\mathrm{OF}_{\mathrm{fa}}=0.94$).
Controlled sweeps established three domain boundaries: (i)~crossing fixed-token
and fixed-compute sweeps proved that segment rates are flat from the saturation
knee $s_{\mathrm{sat}}$ up to the longest evaluated segments once the GPU is saturated (resolving an apparent
``long-segment slowdown'' as an under-feeding artifact at fixed $\sum s_i^2$);
(ii)~varlen scheduling enters a $16\%$--$37\%$ superlinear overhead zone only
above $\sim 2{,}000$ segments, far above the evaluated counts ($n_b \approx 1$--$12$);
and (iii)~segment permutation order affects only sub-millisecond micro-calls,
not the long-sequence invocations seen in training. Retaining $c_{\mathrm{seg}}$
prevents silent $2.2\times$ under-prediction on heavily fragmented buckets.

\textbf{SonicMoE and chunk-bounded saturation.} Expert computation applies only to the
routed tokens $V_b = \sum_{i\in S_b} v_i$ (top-$k$ routing over hundreds of experts in our high-resolution
configuration, a fixed forward FLOP count per token per
layer, dropless grouped GEMM). To cap expanded expert buffer memory, forward
execution streams routed tokens in chunks of $C_{\mathrm{chunk}}$ tokens, whereas activation
checkpointing (AC) replay runs unchunked. Consequently, above one chunk per rank
($V_b / p_b \ge C_{\mathrm{chunk}}$), throughput locks onto a flat single-chunk plateau
anchored in training across a large event set (normalized to $1.00$; $\pm 4\%$
across machines). Below $C_{\mathrm{chunk}}$ tokens/rank, SM under-utilization follows
a continuous knee-shaped lookup table ($0.17, 0.34, 0.59, 0.81, 1.00$ of the plateau at
$C_{\mathrm{chunk}}/16$, $C_{\mathrm{chunk}}/8$, $C_{\mathrm{chunk}}/4$, $C_{\mathrm{chunk}}/2$, and $C_{\mathrm{chunk}}$ tokens;
Figure~\ref{fig:nonadditivity}a). Full AC backward executes one forward replay
plus two backward passes ($\approx 3\times$ forward work).

\textbf{Structured compute residual $\gamma^{(p)}$.} Projections, normalization layers,
tensor copies/concats, and other token-wise operations scale
proportionally with primary compute and are captured by per-tier, per-direction
multipliers $\gamma^{(p)}_{\mathrm{fwd}}, \gamma^{(p)}_{\mathrm{bwd}} \in [1.070, 1.191]$.
Kernel-level Nsight traces confirm that unmodeled intra-block kernels account
for $20\%$--$25\%$ of FA+MoE busy time---comprising $31\%$ projection GEMMs,
$20\%$ staging copies/concats, and $49\%$ other token-wise operations---matching
$\gamma - 1$ in both magnitude and sign with $\sim 4\%$ cross-dataset spread.
The calibration schema enforces strict mutual exclusion between
a compute-only mode ($\gamma$ excludes communication; explicit $T_{\mathrm{a2a}}$
and $T_{\mathrm{ring}}$ added) and a communication-inclusive mode ($\gamma$ absorbs
in-block communication; explicit comm terms zeroed) to prevent double-counting.

\subsection{Exposed Communication Sub-Models: Ulysses Skew and Four-Class Ring}
\label{sec:model-comm}

\begin{figure}[t]
  \centering
  \includegraphics[width=\linewidth]{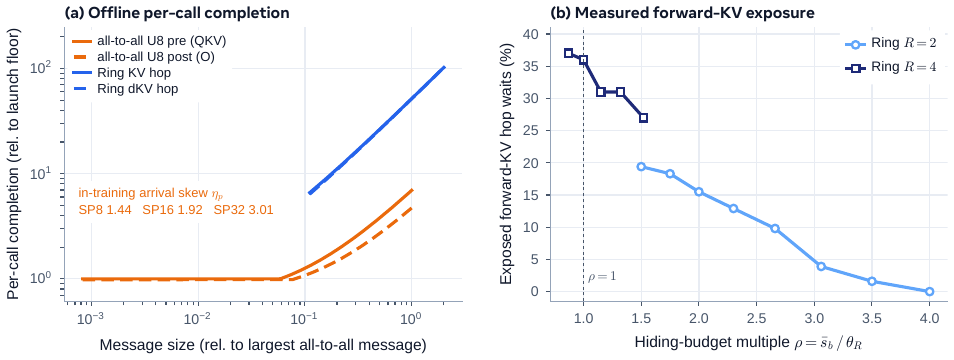}
    \caption{Calibrated communication models. \textbf{(a)}~Offline
  per-call completion curves for Ulysses all-to-all (\texttt{U8 pre/post}) and Ring
  KV/dKV hops, paired with per-tier in-training arrival-skew multipliers
  $\eta_p$. \textbf{(b)}~Measured fraction of exposed forward-KV hops versus
  hiding-budget multiple $\rho = \bar s_b / \theta_R$.}
  \label{fig:comm}
\end{figure}

\textbf{Ulysses all-to-all and downclocking arrival inflation $\eta_p$.}
Ulysses head-to-sequence (\texttt{pre}) and sequence-to-head (\texttt{post}) exchanges sit
synchronously inside the attention path ($\text{QKV proj} \to \text{a2a} \to
\text{FA} \to \text{a2a} \to \text{O proj}$) with zero overlap opportunity:
every call across every active modality (repeated per modality and layer across forward,
AC replay, and backward) lands directly on the critical path. Single-call
completion time for message size $B_m \propto S_m / p_b$ follows the
two-piece linear law $t_{\mathrm{a2a}}(B_m) = \max(\mathrm{floor},\, t_0 + B_m / BW)$,
fitted separately for \texttt{pre} (the lower effective bandwidth, including mandatory host-staged
reshape/contiguous copies) and \texttt{post} (about $1.56\times$ the \texttt{pre} bandwidth). Crucially, while isolated
single-call medians in training match the offline curve, \emph{per-step
all-to-all totals are $1.44\times$ to $3.01\times$ higher}. Trace attribution
pinpoints the cause: uneven GPU clock throttling ($\sim 6\%$ persistent speed
spread under heavy compute) causes slower ranks in an 8-GPU group to accumulate
lag between collectives, forcing faster peers to wait at every all-to-all
barrier. Because wider tiers lengthen inter-sync compute intervals while
shrinking per-call message bytes, this arrival-skew multiplier grows
monotonically across tiers: $\eta_8 = 1.44$, $\eta_{16} = 1.92$, and
$\eta_{32} = 3.01$ (stable within $\pm 2\%$ across multiple datasets;
Figure~\ref{fig:comm}a).

\begin{table}[t]
  \centering
    \caption{The four inter-node Ring message classes in 2D USP ($R_b > 1$) and
  their overlap accounting rules ($\alpha_{\mathrm{hide}} < 1$: backward hiding factor; $K$: backward dKV slice count; $\beta$: small-slice launch amplification factor; detailed below).}
  \label{tab:msg-classes}
  \small
  \begin{tabularx}{\columnwidth}{@{}l X X@{}}
    \toprule
    Message class & Concurrent compute pad & Exposure verdict \\
    \midrule
    Fwd KV ($R_b{-}1$ hops/layer) & Blockwise FA forward ($1/R_b^2$ of bucket FLOPs) &
      Hidden if $\bar s_b \ge \theta_{\mathrm{hide}}(U_b, R_b)$; ramp-exposed otherwise \\
    Bwd KV ($R_b{-}1$ hops/layer) & Blockwise FA backward ($2.5\times$ FLOPs, $\approx 2.8\times$ time pad) &
            Always hidden inside validity domain ($\bar s_b \ge \alpha_{\mathrm{hide}}\,\theta_{\mathrm{hide}}$) \\
    Bwd dKV middle ($K{-}1$ slices) & Subsequent backward slices; payload reduced $K\times$ &
      Always hidden ($>10\times$ compute-to-wire margin) \\
    Bwd dKV tail (final $1/K$ slice) & None (emitted after layer's final backward slice) &
      Structurally exposed; always charged with small-slice factor $\beta$ \\
    \bottomrule
  \end{tabularx}
\end{table}

\begin{figure*}[t]
  \centering
  \includegraphics[width=\textwidth]{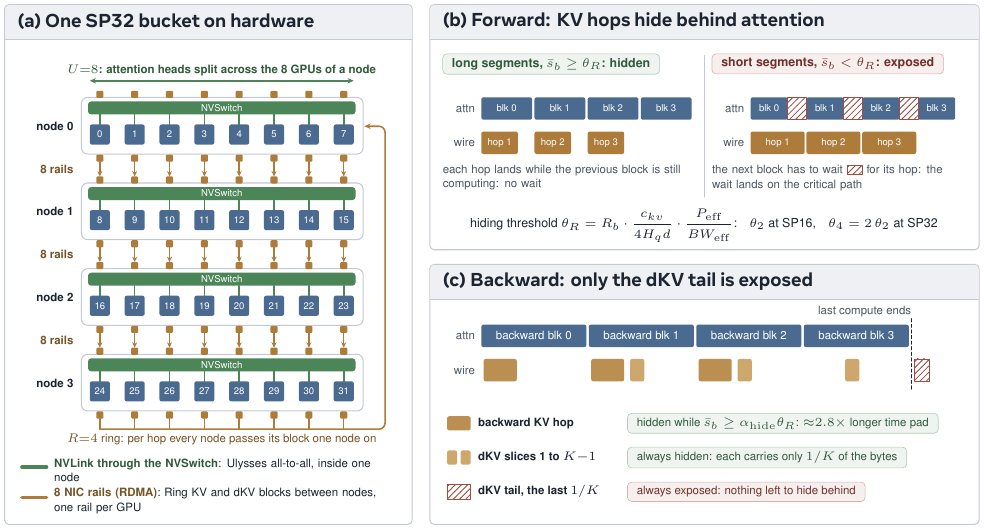}
  \caption{2D USP on hardware and its Ring execution timeline with the four
  message classes. \textbf{(a)}~One SP32 bucket ($U{=}8 \times R{=}4$) on four
  8-GPU nodes: intra-node Ulysses shards heads across the 8 GPUs of a node over
  NVLink through the NVSwitch, while 8 independent NIC-rail rings rotate
  sequence KV/dKV blocks across nodes (one rail per GPU; numbers are ranks).
  \textbf{(b)}~Forward ($R{=}4$): $R{-}1$ double-buffered KV hops overlap
  blockwise FA forward when Eq.~\eqref{eq:threshold} holds; below the threshold
  the next block has to wait for its hop. \textbf{(c)}~Backward ($K{=}4$
  slices): bwd KV and the first $K{-}1$ dKV slices hide behind thick backward
  compute, leaving exactly the final $1/K$ dKV tail structurally exposed.}
  \label{fig:usp-execution}
\end{figure*}

\textbf{Ring four-class execution and compute-to-wire arithmetic.} Across nodes,
the joint sequence $S = J_b$ is partitioned into $R_b$ contiguous blocks. In
forward, KV blocks rotate for $R_b{-}1$ double-buffered hops; in backward, KV
rotates again while partial dK/dV gradients return in $K$ pipelined slices
(evaluated $K{=}4$). Rather than charging gross transfer time, our engine
classifies messages by the compute pad available behind them
(Table~\ref{tab:msg-classes}, Figure~\ref{fig:usp-execution}). For forward KV,
one hop transfers $c_{kv} S / R_b$ bytes against
$4 H_q d Q_b / R_b^2$ concurrent FA FLOPs; the compute-to-wire time ratio is
\begin{equation}
  \rho_{\mathrm{cw}}(b)
  \;=\; \frac{4 H_q d \sum_{i\in S_b} s_i^2 / (R_b^2 P_{\mathrm{eff}})}
             {c_{kv} S / (R_b\, BW_{\mathrm{eff}})}
  \;=\; \frac{\bar s_b}{R_b}\cdot\frac{4 H_q d}{c_{kv}}\cdot\frac{BW_{\mathrm{eff}}}{P_{\mathrm{eff}}},
  \qquad
  \bar s_b \;=\; \frac{\sum_{i\in S_b} s_i^2}{S} \;=\; \frac{Q_b}{J_b}.
  \label{eq:ratio}
\end{equation}
Bucket total length $S$ cancels identically, yielding the parameter-free hiding
threshold
\begin{equation}
  \bar s_b \;\ge\; \theta_R \;\triangleq\;
  R_b \cdot \frac{c_{kv}}{4 H_q d} \cdot \frac{P_{\mathrm{eff}}}{BW_{\mathrm{eff}}}.
  \label{eq:threshold}
\end{equation}
Using conservative in-training rates ($P_{\mathrm{eff}} = P_{\mathrm{fa}}/\mathrm{OF}_{\mathrm{fa}}$
and $BW_{\mathrm{eff}}$ derated to $0.75\times$ the offline Ring bandwidth) gives the thresholds $\theta_2$
at SP16 and $\theta_4 = 2\,\theta_2$ at SP32. Because backward FA
provides $2.5\times$ the FLOPs at $\sim 0.89\times$ the rate ($\approx 2.8\times$
time pad), backward KV hides down to a fraction of $\theta_R$ (conservatively bounded at
$\alpha_{\mathrm{hide}}\,\theta_R$ with $\alpha_{\mathrm{hide}} < 1$), and intermediate dKV slices ($1/K$ bytes) enjoy a $4$--$10\times$
margin. Only two Ring exposures enter $T_{\mathrm{ring},b}$: (i)~the structural
$1/K$ backward dKV tail, scaled by slice-size launch amplification
$\beta \in [1.32, 2.50]$ (verified by an in-training $K\in\{1,2,4\}$ sweep), and
(ii)~forward KV exposure when $R_b{=}4$ or within-bucket segment variance pushes
hops below full hiding (modeled via a step gate or conservative $\rho$-indexed
ramp LUT, where $\rho = \bar s_b / \theta_R$ is the hiding-budget multiple, at a calibrated sub-unity fraction of hop completion; Figure~\ref{fig:comm}b).

\subsection{Piecewise-Linear Peak Memory Sub-Model}
\label{sec:model-memory}

To enforce Eq.~\eqref{eq:mem-constraint} ($M_{\mathrm{peak}} \le M_{\mathrm{budget}}$)
quantitatively rather than relying on heuristic token heuristics, we calibrated a
per-tier active-memory model across a large set of rank-step observations from repeated
training runs at Load~1$\times$ and Load~2$\times$, and validated its high-token
extrapolation on Load~8$\times$ runs (Figure~\ref{fig:memory-tradeoff}a,
Table~\ref{tab:mem-model}).

\begin{table}[t]
  \centering
    \caption{Calibrated piecewise-linear peak active-memory model across a large set of
  rank-step measurements. Memory is in units of the operating budget $M_0$ and
  token length in units of the median joint length $j_{\mathrm{med}}$ (knee at $\kappa_{\mathrm{moe}}$
  joint tokens/rank). The final two columns list maximum
  admissible per-rank joint tokens under $M_{\mathrm{budget}} = 0.925\,M_0$ and
  $M_0$.}
  \label{tab:mem-model}
  \footnotesize
  \setlength{\tabcolsep}{4.8pt}
  \begin{tabular}{@{}c r r r r c r r@{}}
    \toprule
    USP tier $p$ &
        $a_p$ ($M_0$) &
    $b_{1,p}$ ($M_0/j_{\mathrm{med}}$) &
    $b_{2,p}$ ($M_0/j_{\mathrm{med}}$) &
    Fit share &
    Pearson $r$ &
    Cap @ $0.925\,M_0$ &
    Cap @ $M_0$ \\
    \midrule
    SP8 ($U8\times R1$)  & $0.5530$ & $0.4806$ & $0.2701$ & $39.0\%$ & $0.9990$ & $1.023$ & $1.300$ \\
    SP16 ($U8\times R2$) & $0.5539$ & $0.5450$ & $0.3346$ & $40.8\%$ & $0.9994$ & $0.823$ & $1.047$ \\
    SP32 ($U8\times R4$) & $0.5564$ & $0.6137$ & $0.4032$ & $20.2\%$ & $0.9975$ & $0.677$ & $0.863$ \\
    \bottomrule
  \end{tabular}
\end{table}

Let $x_{b} = (J_b / p_b) / j_{\mathrm{med}}$ denote per-rank joint tokens (in units of the median joint length) in
bucket $b$. Peak active memory follows a two-slope piecewise-linear law:
\begin{equation}
  M_{\mathrm{peak}}(S_b, p_b)
  \;=\; a_{p_b}
  + b_{1,p_b}\,\min(x_b,\, \kappa_{\mathrm{moe}})
  + b_{2,p_b}\,\max(x_b - \kappa_{\mathrm{moe}},\, 0),
    \label{eq:mem-model}
\end{equation}
revealing three critical physical properties:
\begin{enumerate}
\item \textbf{Static base state ($a_p \approx 0.553$--$0.556\,M_0$)}: captures
      FSDP sharded parameters, gradients, optimizer buffers, and workspace
      allocations invariant to sequence length (with P99 fit residual $<0.005\,M_0$
      below the knee).
\item \textbf{MoE chunking buffer knee ($\kappa_{\mathrm{moe}}$)}:
      once per-rank tokens exceed the configured MoE token-chunk buffer cap,
      expert intermediate activations stop growing with sequence length, reducing
            the marginal memory slope by $\Delta b = 0.2105\,M_0/j_{\mathrm{med}}$ across tiers.
      Naive single-slope linear extrapolation over-predicts Load~8$\times$ peak active
      memory by $+0.131\,M_0$, whereas Eq.~\eqref{eq:mem-model} predicts held-out
      Load~8$\times$ smoke steps ($0.79$--$1.25\,j_{\mathrm{med}}$ per rank) with a mean
      error of $-0.0014\,M_0$ (P95 absolute error $0.020\,M_0$).
\item \textbf{Cross-node Ring memory surcharge}: wider cross-node tiers carry
      substantially steeper slopes ($b_{1,16}$ is $+13.4\%$ and $b_{1,32}$ is
      $+27.7\%$ steeper than $b_{1,8}$; above the knee, $b_{2,16}$ is $+23.9\%$
      and $b_{2,32}$ is $+49.3\%$ steeper) due to double-buffered Ring KV and
      sliced dKV communication staging tensors. Consequently, at an active-memory
            budget of $M_{\mathrm{budget}} = M_0$ (which leaves $\sim 0.3\,M_0$
      headroom for PyTorch caching-allocator segment reserve, measured P99
      $\mathrm{reserved}-\mathrm{active} = 0.297\,M_0$), \emph{an SP16 rank can
      hold only $1.047\,j_{\mathrm{med}}$ tokens compared to $1.300\,j_{\mathrm{med}}$ on SP8}---a
      $19.5\%$ capacity reduction per GPU that makes naive cross-node bucket
      merging counterproductive under memory pressure (\S\ref{sec:eval-memory}).
\end{enumerate}

\subsection{EP Group-Level Coupled Cost Sub-Model}
\label{sec:model-ep}

When Expert Parallelism is enabled ($E > 1$), the relationship between bucket
width $p_b$ and $E$ determines which cost equation governs step makespan:
\begin{itemize}
\item \textbf{Decoupled phase ($\forall b,\, p_b \ge E$)}: Every $E$-GPU group
      lies strictly inside one bucket $b$ and receives an identical share
      $V_b E / p_b$ of routed tokens. Group completion reduces identically
      to the bucket-level model of Eq.~\eqref{eq:bucket-time} (after re-anchoring
      the in-training MoE rate and $\gamma^{(p)}$ for the sharded expert shapes).
\item \textbf{Coupled phase ($\exists b,\, p_b < E$)}: An $E$-GPU group $g$
      hosts multiple narrow buckets $b \subseteq g$ that synchronize at every
      MoE \texttt{dispatch} and \texttt{combine} barrier (\S\ref{sec:obs-sync}). We model
      group $g$'s forward-plus-backward span $T_g$ via the coupled surrogate
      \begin{equation}
        T_g \;=\; \max_{b\subseteq g} A_b + M(V_g) + \beta_g,
        \qquad
                A_b \;=\; a\,\frac{Q_b}{p_b} + b_{\mathrm{r}}\,\frac{V_b}{p_b}
                  + b_{\mathrm{n}}\,\frac{J_b - V_b}{p_b} + c_{p_b},
        \label{eq:ep-group}
      \end{equation}
      where $A_b$ prices all pre-MoE work between consecutive EP barriers
            (quadratic attention $Q_b/p_b$, linear token-wise work on routed tokens $V_b/p_b$
      and on the remaining tokens $(J_b - V_b)/p_b$, and per-tier SP
      all-to-all/sync intercept $c_{p_b}$), $M(V_g) = m_0 + m_1 V_g$ prices
      pooled group-level MoE execution over $V_g = \sum_{b\subseteq g} V_b$
            routed tokens, and $\beta_g$ captures boundary-group
            mixed-tier cadence offsets. On multi-node $E{=}8$ Nsight Systems traces
      (smaller MoE DiT, $\mathrm{SP}\in\{1,2,4,8\}$), fitting $A_b$ achieves
      $2.2\%$ median leave-one-step-out error ($c_1 : c_2 : c_4 = 1 : 7.9 : 17.8$) and
      the linear law $M(V_g) = m_0 + m_1 V_g$ achieves $R^2 = 0.97$ across all profiled
      group-steps, tracking within-step group rankings with slope $1.02$--$1.05$.
\end{itemize}

\subsection{Calibration Discipline, Backward Wait-Flattening, Closure, and Boundaries}
\label{sec:model-design}
\label{sec:model-dev}
\label{sec:model-acc}
\label{sec:model-boundary}

\textbf{Four-layer calibration and the Backward Wait-Flattening Trap.}
To prevent structural accounting bugs or collective stalls from corrupting
fitted rates, calibration proceeds strictly bottom-up across four layers:
(1)~\emph{Execution-graph count audit}: single-switch toggles of the attention-recompute cache, AC
replay, backward slice count $K$, and final-layer partial-stream pruning verify
per-step collective/kernel call counts to zero tolerance across all ranks
(confirming, e.g., that the active attention-recompute cache skips the entire forward Ring loop during
AC replay);
(2)~\emph{Held-out offline operator sweeps}: 1-in-4 grid points held out with
bidirectional size interleaving;
(3)~\emph{In-training anchors and heavy-bucket backward de-skewing}: because
offline MoE rates drift by up to $\pm 25\%$ across autotune cache states,
absolute plateaus are always anchored to in-training kernel timers, while two-segment
profiler-on/off contrasts isolate a clean per-step $C_{\mathrm{global}}$
(excluding profiler overhead) and confirm tier-switching cost
$C_{\mathrm{switch}} \approx 0$.
Crucially, in-training backward profiling uncovered a pervasive
\emph{Backward Wait-Flattening Trap}: because FSDP gradient reduce-scatter acts
as a cross-rank lockstep barrier on backward blocks, light buckets spend
a substantial part of each step waiting for heavy buckets inside backward timers---compressing
apparent backward \texttt{max/avg} spread from $11.7\%$ (forward) down to $1.9\%$ and
flattening naive ordinary-least-squares slopes toward zero. Fitting backward
multipliers exclusively on the heaviest $20\%$ straggler buckets per tier (which
never wait on lighter peers) eliminates wait contamination and restores true
physical backward scaling.

\begin{table*}[t]
\centering
\caption{Component-level calibration fidelity and validation conventions in \calibv{}.}
\label{tab:component-fits}
\small
\begin{tabularx}{\textwidth}{@{}l l X@{}}
\toprule
Sub-model term & Calibration protocol & Validated fidelity \\
\midrule
Ulysses a2a curve + $\eta_p$ & Offline 1-in-4 held-out + multi-trace totals & Linear regime p50 $0.2\%$ (knee max $\le 8.2\%$); $\eta_{8/16/32}$ cross-dataset spread $<2\%$ \\
Ring per-hop + exposure & 8-rail concurrent sweep + in-train $K\in\{1,2,4\}$ & Per-hop held-out $\le 0.12\%$; $1/K$ tail exact; $\beta$ cross-validated \\
FA quadratic law & Multiple packed compositions + a large in-train event set & In-train pred/meas p50 fwd $0.94$ / bwd $1.01$, p10--p90 $\pm 7\%$ \\
SonicMoE chunk rule & Offline sub-$C_{\mathrm{chunk}}$ knee $\times$ a large in-train event set & Plateau stable within $\pm 4\%$ across nodes; residual p10--p90 $\pm 8\%$ \\
Residual $\gamma^{(p)}$ \& $C_{\mathrm{global}}$ & Trace attribution + profiler-on/off contrast & Cross-dataset $\gamma$ spread $\sim 4\%$; $C_{\mathrm{global}}$ isolated; $C_{\mathrm{switch}}\approx 0$ \\
Active peak memory $M_{\mathrm{peak}}$ & Large rank-step set + Load~8$\times$ smoke knee & Pearson $r \ge 0.9975$; held-out Load~8$\times$ mean error $-0.0014\,M_0$ (P95 $0.020\,M_0$) \\
EP group model $T_g$ & Multi-node Nsight trace LOO cross-validation & Pre-MoE $A_b$ median LOO error $2.2\%$; pooled MoE $R^2=0.97$ \\
\bottomrule
\end{tabularx}
\end{table*}

\begin{table}[t]
\centering
\caption{End-to-end step-time closure across multiple training traces (step-level
rank-max p50 error, replayed from tensor shapes and byte counts only).}
\label{tab:closure}
\small
\begin{tabular}{@{}llr@{}}
\toprule
Validation trace & Regime & Closure p50 \\
\midrule
Dynamic mixed anchor segment & Coefficient source & $+0.0\%$ \\
Static SP8 ($R{=}1$) & Cross-dataset transfer & $-1.9\%$ \\
Static SP16 ($R{=}2$) & Cross-node Ring path & $-0.9\%$ \\
Heterogeneous dynamic (SP8/16/32) & Zero-refit transfer & $+1.9\%$ \\
Heterogeneous static SP16 & Zero-refit transfer & $+2.6\%$ \\
Static SP32 ($R{=}4$) & 4-node Ring + fwd KV & $-2.6\%$ \\
Heterogeneous static SP32 & Zero-refit transfer & $-1.7\%$ \\
\bottomrule
\end{tabular}
\end{table}

\begin{figure}[t]
  \centering
  \includegraphics[width=0.72\linewidth]{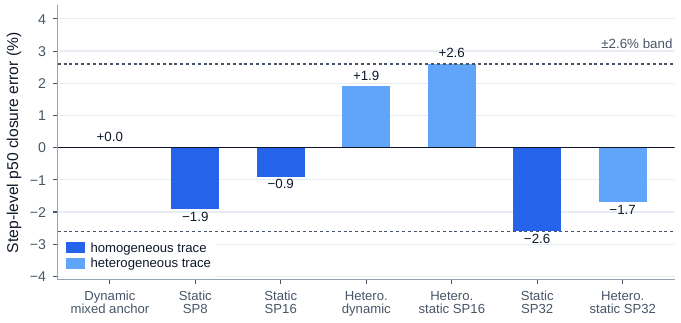}
  \caption{End-to-end step-level rank-max p50 closure error of \calibv{} across
    multiple homogeneous, heterogeneous, static, and dynamic training traces, all
  within $\pm 2.6\%$ without refitting.}
  \label{fig:closure}
\end{figure}

\textbf{End-to-end closure and declared validity boundaries.}
Table~\ref{tab:component-fits} summarizes component fidelity, and
Table~\ref{tab:closure} alongside Figure~\ref{fig:closure} demonstrates that
replaying the pure-Python reference engine across multiple diverse in-training
traces closes every trace within $\pm 2.6\%$ at p50 with zero systematic
per-tier bias. Table~\ref{tab:boundary} explicitly declares out-of-domain
boundaries and recalibration triggers---most notably caching-allocator thrashing
once live memory exceeds the operating budget ($>1.075\,M_0$ active / $>1.275\,M_0$
reserved, analyzed in \S\ref{sec:eval-accuracy}), which is prevented proactively
by enforcing Eq.~\eqref{eq:mem-model}'s memory cap during scheduling.

\begin{table*}[t]
\centering
\caption{Declared validity boundaries and recalibration triggers of the cost engine.}
\label{tab:boundary}
\small
\begin{tabularx}{\textwidth}{@{}l X X@{}}
\toprule
Boundary condition & Model behavior & Required action \\
\midrule
Fwd-KV LUT endpoints (low $\rho$ at $R{=}2$; high $\rho$ at $R{=}4$) & Clamped extrapolation & Guard enforces $\bar s_b \ge \alpha_{\mathrm{hide}}\,\theta_R$; run controlled replay if triggered \\
Heterogeneous $\beta$ variance & $+25\%$ tail-wait spread on high-variance buckets & Stratify $\beta$ by within-bucket segment variance if Ring exceeds $15\%$ of step \\
MoE absolute plateau across machine windows & $\pm 20\%$--$35\%$ drift across hardware/autotune windows & Re-anchor single static short run in new machine window \\
Allocator thrashing above the budget & Caching-allocator retry stalls not in $T_b$ ($-21\%$ under-prediction on Static SP16 @ Load~8$\times$) & Enforce $M_{\mathrm{peak}}(S_b,p_b) \le M_{\mathrm{budget}}$ (\S\ref{sec:model-memory}) to avoid thrashing zone \\
\bottomrule
\end{tabularx}
\end{table*}

%% ============================================================================
\section{Dynamic-USP: Three-Stage Hierarchical Co-Solver}
\label{sec:solver}

Armed with the calibrated multi-target cost engine of \S\ref{sec:model}, \sys{}
solves Eq.~\eqref{eq:joint}--\eqref{eq:ring-domain-constraint} through a
three-stage deterministic pipeline: Stage~1 crystallizes the 2D USP bucket
topology (\S\ref{sec:stage1}), Stage~2 optimizes intra-topology sample
composition and memory feasibility (\S\ref{sec:portfolio}), and Stage~3
co-optimizes inter-group and intra-group EP alignment when narrow buckets exist
(\S\ref{sec:ep}).

\subsection{Execution Contract and Communication-Free Per-Rank Determinism}
\label{sec:contract}
\label{sec:runtime}
\label{sec:flow}

\sys{} executes on CPU inside dataloader prefetch worker processes, fully
overlapped with GPU computation of preceding steps. For each micro-batch, the
sole cross-rank scheduling input---the ordered list of per-sample modality
triples $(v_i, t_i, a_i)$---is gathered once over a lightweight, independent
Gloo sideband group, touching zero NCCL training communicators. Every data-parallel
rank then runs the exact same deterministic three-stage solver on identical
inputs using canonical sample/bucket IDs, fixed route/tie-break orderings, and
exact integer cross-multiplication for ratio guards. Because no wall-clock
timeout or stochastic tie-breaking is ever used, all $D$ ranks derive bit-identical
bucket and group assignments independently---\emph{requiring zero decision
broadcasts and zero runtime communicator rebuilds on the critical path}.

\begin{table}[t]
  \centering
    \caption{End-to-end correctness and fail-closed cascading contract of \sys{} ($\epsilon_{\mathrm{adopt}}$ and $\delta$ denote the minimum predicted step-time improvement thresholds for adopting Stage~2 and Stage~3, respectively).}
  \label{tab:preserve}
  \small
  \begin{tabularx}{\columnwidth}{@{}l X@{}}
    \toprule
    Aspect & Architectural guarantee \\
    \midrule
    Invariants preserved & Exact global sample multiset, numerical loss/gradient semantics, USP \& SonicMoE kernels, NCCL communicators \\
    Stage~1 output & Contiguous rank-aligned 2D USP partition $\mathcal{B}_0 = \{(r_b, p_b)\}$ and verified executable base layout $A_0$ \\
    Stage~2 contract & Preserves $\mathcal{B}_0$; adopts portfolio candidate $A_{\mathrm{S2}}$ iff all Ring/memory guards pass and $T_{\mathrm{step}}(A_{\mathrm{S2}}) < T_{\mathrm{step}}(A_0) - \epsilon_{\mathrm{adopt}}$ \\
    Stage~3 contract & Active iff $\exists b,\, p_b < E$; preserves bucket widths; adopts $A_{\mathrm{S3}}$ iff $\max_g T_g$ drops by $>\delta$ without raising peak per-rank tokens \\
    Cascading fallback & Any infeasibility or runtime exception cleanly falls back ($A_{\mathrm{S3}} \to A_{\mathrm{S2}} \to A_0$) identically across all ranks \\
    \bottomrule
  \end{tabularx}
\end{table}

Table~\ref{tab:preserve} summarizes the cascading fail-closed contract: $A_0$ is
never mutated in place, and every downstream stage can only strictly improve the
modeled objective within hard feasibility envelopes or return the upstream
verified layout.

\subsection{Stage 1: Topology Crystallizer and the 96\% Sufficiency Audit}
\label{sec:stage1}
\label{sec:freeze}
\label{sec:neighborhood}
\label{sec:reopen}

\subsubsection{Coarse-grained topology crystallization and adaptive thresholding}

Stage~1 resolves the circular dependency of tier-dependent physics
(\S\ref{sec:why-hierarchical}) by mapping sample triples to a fast quadratic-plus-linear
compute surrogate $w_i = a_{\mathrm{s1}} j_i^2 + b_{\mathrm{s1}} j_i + c_{\mathrm{s1}}$
fitted on minimum-tier anchor runs. Given total rank count $D$ and the mean
per-rank surrogate budget $\bar w = (\sum_{i=1}^N w_i)/D$, Stage~1 classifies
heavy anchor samples and assigns each the smallest legal power-of-two tier
$p_b \in \mathcal{P}$ that brings $w_i / p_b$ within the per-rank fair share
while respecting attention-head divisibility and contiguous rank alignment
$p_b \mid r_b$. Remaining capacity in wide buckets may prefill light samples
only after reserving sufficient samples to keep all remaining minimum-tier
buckets non-empty; unplaced samples are then assigned via grouped LPT followed
by deterministic single-sample rebalance if any bucket remains empty.

\textbf{Distribution-aware outlier detection.} Early versions inherited a
static LLM heuristic classifying samples with $w_i > \alpha_{\mathrm{heavy}}\,\bar w$ ($\alpha_{\mathrm{heavy}} > 1$) as heavy. On
multi-sample-per-rank workloads (e.g., shorter-sequence data with larger local batch sizes),
summing multiple samples into $\bar w$ diluted the ratio $w_i/\bar w$, causing
heavy-path coverage in the top cost bands to drop silently to $11.8\%$ and
$0.1\%$ (where the true separation boundary sat below $\bar w$). Enforcing a
tier floor on the upper cost tail and formalizing heavy-sample detection via
distribution-adaptive log-space outlier / two-cluster partitioning eliminates
this scale-dilution blind spot.

\subsubsection{Empirical audit of topology sufficiency: CP-SAT reference and in-training injection}
\label{sec:audit-design}

Freezing $\mathcal{B}_0$ after Stage~1 is \sys{}'s most consequential structural
pruning: if Stage~1 opened an inadequate multiset of SP8/SP16/SP32 buckets,
intra-topology repacking would optimize inside a suboptimal subspace. Rather
than assuming Stage~1's topology is adequate, we decompose the gap
between the evaluated layout $T_{\mathrm{eval}}$ and an unconstrained joint
optimum $T^*_{\mathrm{global}}$ over all legal SP-size multisets and assignments:
\begin{equation}
  T_{\mathrm{eval}} - T^*_{\mathrm{global}}
  \;=\; \underbrace{\big(T_{\mathrm{eval}} - T^*_{h}\big)}_{\text{intra-topology packing headroom}}
  \;+\; \underbrace{\big(T^*_{h} - T^*_{\mathrm{global}}\big)}_{\text{marginal value of changing topology}},
  \label{eq:gap-decomp}
\end{equation}
where $T^*_h$ is the optimum keeping Stage~1's SP-size bucket multiset frozen
(fixing each bucket's contiguous rank interval $[r_b, r_b+p_b)$ as well is an
additional deterministic engineering choice that preserves rank alignment
without communicator rebuilds). We audit both terms via a two-part protocol:
\begin{enumerate}
\item \textbf{Offline CP-SAT reference layouts}: On a fixed set of recorded micro-batches at
      the evaluated rank count $D$ with $U{=}8, \mathcal{P}{=}\{8,16,32\}$ across three batch shapes
      (batch density $1\times$, $2\times$, and $4\times$, where density---written $M$ in the
      shape notation $M@\mathrm{dp}D$ across $D$ data-parallel ranks---denotes
      samples per 8-GPU base group relative to the sparsest shape, with density $4\times$ the evaluated shape), we
      enumerate all legal SP-size multisets and solve joint sample assignment
      within each using Google OR-Tools CP-SAT (fixed time budget per multiset) on a
      piecewise linearization of \calibv{} ($\le 0.04\%$ deviation from the exact
      model) under identical Ring-validity and per-rank token high-water
      constraints. Each step's reference layout is the best solution found across
      all multisets: at density $1\times$ and $2\times$ nearly every step carries an
      optimality certificate ($100\%$ and $99.1\%$), whereas at
      density $4\times$ most steps ($98.8\%$) reach the time budget without
      a certificate and return the best incumbent found.
\item \textbf{Within-run block-alternating in-training layout injection}: Because an
      offline audit still grades a cost model with itself, we inject the
      offline CP-SAT reference layouts back into real multi-node training,
      verifying bit-for-bit sample identity on every step (zero fallbacks across
      all runs) and alternating fixed-length ON (CP-SAT reference layout) and OFF
      (online \sys{} layout) blocks within the same training job against a
      synchronized reference run. Within-run block alternation is essential: a
      naive separate-job comparison previously produced a spurious $\sim 7\%$
      gain that traced entirely to a run-level cold-start artifact $5\times$
      larger than the true layout effect.
\end{enumerate}

\begin{table*}[t]
\centering
\caption{Topology-sufficiency audit on the multi-node test cluster. ``Multiset
agreement'' denotes the fraction of steps where the best-found CP-SAT reference
layout retains Stage~1's exact SP-size bucket multiset. Unproven CP-SAT steps
report lower bounds (``$\ge$'') relative to the best incumbent found; measured
wall-clock savings use within-run fixed-length ON/OFF block alternation and are
given as a percentage of the mean step time of the evaluated shape.}
\label{tab:audit}
\footnotesize
\setlength{\tabcolsep}{5.0pt}
\begin{tabular}{@{}l r r r r@{}}
\toprule
Audit shape & \makecell[r]{Proven\\optimal} & \makecell[r]{Multiset\\agreement} & \makecell[r]{Model gap\\(mean)} & \makecell[r]{Measured saving\\of CP-SAT injection} \\
\midrule
Density $1\times$ & $100\%$ & $64.7\%$ & $+1.69\%$ & $-0.15\%$, 95\% CI $[-0.81,+0.50]$ \\
Density $2\times$ & $99.1\%$ & $59.2\%$ & $\ge 2.47\%$ & $+0.17\%$, 95\% CI $[-0.37,+0.77]$ \\
Density $4\times$ (eval.) & $1.2\%$ & $\mathbf{96.0\%}$ & $\ge 1.71\%$ & $\mathbf{+0.39\%}$\textbf{, 95\% CI} $\mathbf{[+0.17,+0.60]}$ \\
\bottomrule
\end{tabular}
\end{table*}

\begin{figure*}[t]
  \centering
  \includegraphics[width=\textwidth]{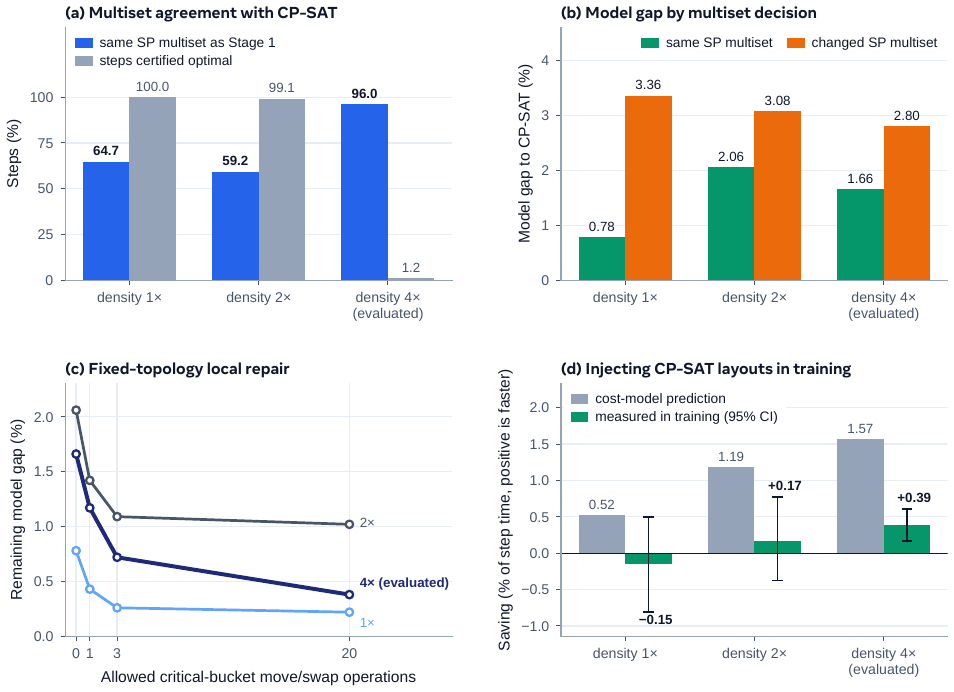}
        \caption{Four-layer topology-sufficiency audit across a fixed set of recorded steps on
  the multi-node test cluster. \textbf{(a)}~Stage~1 SP-multiset agreement with the offline CP-SAT
  reference and solver proof coverage. \textbf{(b)}~Model gap conditioned on
  whether CP-SAT alters the bucket multiset. \textbf{(c)}~Rapid decay of the
  remaining intra-topology gap under 1, 3, and 20 critical-bucket move/swap
  operations with the multiset frozen. \textbf{(d)}~Predicted vs.\ measured
  step-time savings from injecting offline CP-SAT reference layouts into live
  training.}
  \label{fig:topology-sufficiency}
\end{figure*}

Table~\ref{tab:audit} and Figure~\ref{fig:topology-sufficiency} establish two
foundational findings:
\begin{itemize}
\item \textbf{Stage~1 matches the best-found CP-SAT multiset on 96.0\% of
      evaluated steps; headroom resides in intra-topology packing.} At
      the evaluated density-$4\times$ shape, the CP-SAT reference retains Stage~1's
      exact SP-size multiset on $96.0\%$ of steps, yet reassigns a
      median of $62.5\%$ of the samples into different buckets. Furthermore,
      freezing $\mathcal{B}_0$ and applying just $3$ local critical-bucket
      move/swap operations shrinks the intra-topology model gap from $1.66\%$ to
      $0.72\%$ ($0.38\%$ at 20 moves; Figure~\ref{fig:topology-sufficiency}c).
\item \textbf{Joint layout injection yields $<0.4\%$ measured step-time gain on
            this evaluated workload while sacrificing online determinism.} Injecting
      precomputed CP-SAT reference layouts in training saves
      $0.39\%$ of the mean step time at density $4\times$---a joint effect
      of altering both the bucket multiset (on $4.0\%$ of steps) and sample
      assignment, providing workload-specific evidence rather than a formal
      upper bound---and is statistically indistinguishable from zero at
            density $1\times$ and $2\times$ (Figure~\ref{fig:topology-sufficiency}d), even
      without charging CP-SAT's multi-second solve time ($98.8\%$ of steps reach
      the time limit per multiset without optimality certificates).
\end{itemize}

\textbf{On-demand split/merge topology neighborhood and reopening conditions.}
Because multiset agreement drops to $59\%$--$65\%$ at smaller batch shapes
(density $1\times$ and $2\times$), \sys{} also implements a bounded, deterministic
\emph{split/merge topology neighborhood} that explores adjacent tier splits
($\mathrm{SP16}\to 2\times\mathrm{SP8}$) and merges ($2\times\mathrm{SP8}\to\mathrm{SP16}$),
re-running the Stage~2 portfolio inside each candidate topology. In the
evaluated configuration this neighborhood is kept disabled to minimize solve
latency and surface area, with explicit reopening triggers if workload drift,
new node geometries, or changed SP catalogs cause periodic audits to diverge from
$\mathcal{B}_0$.

\subsection{Stage 2: Multi-Route Intra-Topology Portfolio and Memory Repair}
\label{sec:portfolio}
\label{sec:construction}
\label{sec:sufferage}
\label{sec:guards}
\label{sec:adoption}

With $\mathcal{B}_0$ fixed, every bucket's $(U_b, R_b)$ is known. Stage~2
traverses the interior of the EP-Aware Impossibility Triangle by constructing
three deterministic candidate layouts under shared feasibility guards and pricing
all survivors with the complete calibrated-model judge
(Table~\ref{tab:proposal-priorities}).

\begin{table}[t]
  \centering
  \caption{Complementary Stage~2 construction mechanisms and shared admission
  guards across the EP-Aware Impossibility Triangle.}
  \label{tab:proposal-priorities}
  \small
  \begin{tabularx}{\columnwidth}{@{}l X X@{}}
    \toprule
    Triangle pressure & Failure of single greedy order & \sys{} Stage~2 mechanism \\
    \midrule
    $L^2$ + MoE compute tail & Heavy samples receive leftover fragmented capacity & \textbf{Compute-LPT} prioritizes largest calibrated per-tier marginal work \\
    Linear token / memory cap & Short fillers fragment length-feasible wide buckets & \textbf{Memory-LPT} prioritizes longest joint sequences $j_i$ first \\
    Destination scarcity & Placing a flexible sample steals another's sole legal bucket & \textbf{Sufferage} dynamically places largest best-vs-second-best regret \\
    Cross-node Ring cliff & Short fillers dilute $\bar s_b = Q_b/J_b$ below hiding limit & \textbf{Monotone Ring Guard} vetoes domain-violating placements \\
    Active HBM ceiling & High token concentration triggers allocator stalls / OOM & \textbf{Piecewise Memory Cap \& Swap Repair} enforces $M_{\mathrm{peak}} \le M_{\mathrm{budget}}$ \\
    \bottomrule
  \end{tabularx}
\end{table}

\subsubsection{Shared resource-priority LPT and dynamic-regret Sufferage}

For sample $i$ and target tier $p \in \mathcal{P}$, Stage~2 derives positive
per-rank compute marginals directly from the active calibrated profile:
\begin{equation}
  \Delta_{i,p} \;=\; \kappa_p \, W_i / p,
  \label{eq:marginal}
\end{equation}
where $W_i$ is sample $i$'s calibrated FA+MoE compute work at reference tier SP8
and $\kappa_p$ weights the tier-$p$ forward/backward $\gamma^{(p)}$ multipliers.
Compute-LPT and Memory-LPT feed two distinct descending static priority queues
into a shared augmented-index allocator (Algorithm~\ref{alg:lpt}):
\begin{equation}
  k_{\mathrm{compute}}(i) = \big(\max_p \Delta_{i,p},\; \min_p \Delta_{i,p},\; j_i,\; -i\big),
  \qquad
  k_{\mathrm{memory}}(i)  = \big(j_i,\; \max_p \Delta_{i,p},\; -i\big),
  \label{eq:priority-keys}
\end{equation}
where $k_{\mathrm{compute}}(i)$ and $k_{\mathrm{memory}}(i)$ are
lexicographically ordered tuple keys used solely to rank queue priority---not
execution-time estimates---and deduplicate automatically whenever the two
orderings coincide. Prior to queue
iteration, samples whose work exceeds $\alpha_{\mathrm{anchor}} \sum_j W_j / D$ (a small margin above the $8\times$
single-SP8-slot fair budget) are pre-placed as protected anchors into empty
cross-node buckets. For each remaining sample, the allocator maintains mutable
allocation state $\Sigma$ (tracking per-bucket sample membership, token counts, and
accumulated compute load $L_b$), queries the
lightest length- and memory-feasible representative per tier into candidate bucket set
$\mathcal{D}$ (switching to
\texttt{empty\_only} when the unplaced sample set $\mathcal{U}$ equals remaining empty buckets),
filters candidates through the Ring guard, and selects the destination
minimizing projected global makespan:
\begin{equation}
  b^* \;=\; \arg\min_{b \in \mathcal{D}} \max\Big(\max_{c\ne b} L_c,\; L_b + \Delta_{i,p_b}\Big).
  \label{eq:target}
\end{equation}

\begin{algorithm}[t]
\caption{Stage~2 shared LPT constructor parameterized by resource priority}
\label{alg:lpt}
\small
\begin{algorithmic}[1]
\Require Crystallized topology $\mathcal B_0$, modality triples $\&$ calibrated features $F = \{(\Delta_{i,p}, j_i)\}$, priority $q\in\{\mathrm{compute},\mathrm{memory}\}$
\State $\Sigma \gets$ empty bucket state initialized with $\mathcal B_0$ and per-tier memory/length caps
\State $Q \gets$ samples sorted descending by $k_q$ (Eq.~\eqref{eq:priority-keys})
\If{protected heavy-sample pre-placement into cross-node buckets fails} \Return no candidate \EndIf
\State $\mathcal{U} \gets Q \setminus \{\text{pre-placed anchors}\}$
\While{$\mathcal{U} \ne \varnothing$}
  \State $i \gets$ head of $\mathcal{U}$;\quad $\mathcal{D} \gets \varnothing$;\quad $\texttt{empty\_only} \gets (|\mathcal{U}| == \text{empty buckets in } \Sigma)$
  \For{each SP tier $p$ present in $\mathcal B_0$}
    \State Query lightest memory-feasible bucket $b$ of tier $p$ respecting $\texttt{empty\_only}$
    \If{$b$ exists \textbf{and} $b \cup \{i\}$ satisfies Monotone Ring Guard (Eq.~\eqref{eq:ring-guard})} $\mathcal{D} \gets \mathcal{D} \cup \{b\}$ \EndIf
  \EndFor
  \If{$\mathcal{D} = \varnothing$} \Return no candidate \EndIf
  \State $b^* \gets$ minimizer of Eq.~\eqref{eq:target} over $\mathcal{D}$ (canonical tie-break); place $i \to b^*$; $\mathcal{U} \gets \mathcal{U} \setminus \{i\}$
\EndWhile
\State Rebuild assignment $A$ from scratch, verify exact coverage, guards, and price via Eq.~\eqref{eq:bucket-time}
\State \Return $A$ (or no candidate if any post-check fails)
\end{algorithmic}
\end{algorithm}

Because static queues cannot foresee that placing a flexible sample now may
consume the last legal bucket for a constrained sample later, \textbf{Sufferage}
(Algorithm~\ref{alg:sufferage}) dynamically recomputes each unplaced sample's
\emph{regret} $\psi_i$---the completion-time penalty between its best and second-best
currently feasible destinations,
\begin{equation}
  \psi_i \;=\; C_i^{(2)} - C_i^{(1)}
  \qquad (\psi_i = +\infty \text{ if only one feasible destination survives}),
  \label{eq:regret}
\end{equation}
where $C_i^{(1)}$ and $C_i^{(2)}$ denote the projected loads on sample $i$'s
best feasible bucket $b_i^{(1)} \in \mathcal{D}_i$ and best runner-up bucket in $\mathcal{D}'_i$,
placing $i^* = \arg\max_{i\in \mathcal{U}}(\psi_i, \max_p \Delta_{i,p}, j_i, -i)$ at each
step using $O(N^2)$ outer rescans over indexed tier representatives.

\begin{algorithm}[t]
\caption{Stage~2 sequential dynamic-regret Sufferage constructor}
\label{alg:sufferage}
\small
\begin{algorithmic}[1]
\Require Crystallized topology $\mathcal B_0$, modality triples $\&$ calibrated features $F = \{(\Delta_{i,p}, j_i)\}$
\State Initialize empty state $\Sigma$ on $\mathcal B_0$; pre-place protected heavy anchors (else \Return no candidate)
\State $\mathcal{U} \gets$ all remaining unplaced samples
\While{$\mathcal{U} \ne \varnothing$}
  \State $\texttt{empty\_only} \gets (|\mathcal{U}| == \text{empty buckets in } \Sigma)$
  \For{each $i \in \mathcal{U}$}
    \State $\mathcal{D}_i \gets$ per-tier lightest memory-feasible buckets (with $\texttt{empty\_only}$) passing Ring guard
    \If{$\mathcal{D}_i = \varnothing$} \Return no candidate \EndIf
    \State $b_i^{(1)} \gets \arg\min_{b\in \mathcal{D}_i}(L_b + \Delta_{i,p_b})$;\quad $C_i^{(1)} \gets L_{b_i^{(1)}} + \Delta_{i,p_{b_i^{(1)}}}$
    \State $\mathcal{D}'_i \gets (\mathcal{D}_i \setminus \{b_i^{(1)}\}) \cup \{\text{second feasible bucket in tier } p_{b_i^{(1)}} \text{ if valid}\}$
    \State $C_i^{(2)} \gets \min_{b\in \mathcal{D}'_i}(L_b + \Delta_{i,p_b})$ ($+\infty$ if $\mathcal{D}'_i=\varnothing$);\quad $\psi_i \gets C_i^{(2)} - C_i^{(1)}$
  \EndFor
  \State $i^* \gets \arg\max_{i\in \mathcal{U}}(\psi_i, \max_p\Delta_{i,p}, j_i, -i)$; place $i^* \to b_{i^*}^{(1)}$; $\mathcal{U} \gets \mathcal{U} \setminus \{i^*\}$
\EndWhile
\State Rebuild, verify all invariants and guards from scratch, and price $A$ via Eq.~\eqref{eq:bucket-time}; \Return $A$
\end{algorithmic}
\end{algorithm}

\subsubsection{Monotone Ring guard, memory-violation swap repair, and strict adoption}

\textbf{Monotone Ring guard.} On cross-node buckets ($R_b = p_b/U_b > 1$), the
calibrated domain guard defines margin
\begin{equation}
    m_{\mathrm{cal}}(b) \;=\; \bar s_b - \alpha_{\mathrm{hide}}\,\theta_{R_b},
  \label{eq:calib-guard}
\end{equation}
with floor $\tau_{\mathrm{cal}} = 0$ (an alternative first-principles hiding
margin $m_{\mathrm{fp}}(b) = H_{\mathrm{attn}}(b) - C_{\mathrm{wire}}(b)$,
defined as analytical attention hiding time minus Ring wire transfer time, with
a small positive floor $\tau_{\mathrm{fp}}$ is ablated in \S\ref{sec:eval-abl-routes}):
\begin{equation}
  m(b \cup \{i\}) \;\ge\; \min\big(m(b),\; \tau\big).
  \label{eq:ring-guard}
\end{equation}
This asymmetric monotone rule prevents startup deadlocks on initially under-filled
buckets while forbidding margin degradation below $\tau$, followed by a hard
post-construction check $m(b) \ge \tau$ on all cross-node buckets.

\textbf{Active-memory cap and intra-topology swap repair.} Given an active-memory
budget $M_{\mathrm{budget}}$, inverting Eq.~\eqref{eq:mem-model} yields an exact
per-tier per-rank token cap $L_{\max}(p, M_{\mathrm{budget}})$
(Table~\ref{tab:mem-model}). Whenever a layout contains a bucket exceeding
$L_{\max}(p_b, M_{\mathrm{budget}})$, \sys{} invokes an intra-topology
\emph{sample-swap repair} pass: iterating over partner buckets in ascending
compute load, it moves a sample out of the violating bucket or swaps a long-for-short
sample pair (subject to the Ring guard on cross-node partners) until all buckets
satisfy $M_{\mathrm{peak}}(S_b, p_b) \le M_{\mathrm{budget}}$, before passing
repaired survivors to the end-to-end judge (\S\ref{sec:eval-memory}).

\begin{algorithm}[t]
\caption{\sys{} end-to-end online solve for one micro-batch (Stages 1--3)}
\label{alg:online}
\small
\begin{algorithmic}[1]
\Require Ordered modality triples $\{\mathbf{m}_i\}_{i=1}^N$, tier catalog $\mathcal{P}$, EP degree $E$, active calibrated profile
\State $(\mathcal{B}_0, A_0) \gets$ \textbf{Stage~1 Topology Crystallizer} on $\{\mathbf{m}_i\}$ and $\mathcal{P}$
\State $A_{\mathrm{cur}} \gets A_0$
\If{Stage~2 enabled \textbf{and} ($\mathcal{B}_0$ has cross-node buckets \textbf{or} heterogeneous tiers)}
  \State Price $A_0$ via \calibv{}; initialize deduplicated route set $\mathcal{R} \subseteq \{\text{Compute-LPT}, \text{Memory-LPT}, \text{Sufferage}\}$
  \State $\mathcal{C} \gets \varnothing$
  \For{each route $r \in \mathcal{R}$ in canonical order}
    \State Construct $A_r$ via Algorithm~\ref{alg:sufferage} (if Sufferage) or Algorithm~\ref{alg:lpt}; apply memory swap repair if capped
    \If{$A_r$ passes zero-trust rebuild and absolute Ring/memory guards} $\mathcal{C} \gets \mathcal{C} \cup \{A_r\}$ \EndIf
  \EndFor
  \If{$\mathcal{C} \ne \varnothing$}
    \State $A^* \gets \arg\min_{A \in \mathcal{C}} T_{\mathrm{step}}(A)$ (canonical tie-break)
    \If{$T_{\mathrm{step}}(A^*) < T_{\mathrm{step}}(A_0) - \epsilon_{\mathrm{adopt}}$} $A_{\mathrm{cur}} \gets A^*$ \EndIf
  \EndIf
\EndIf
\If{$E > 1$ \textbf{and} $\exists b \in \mathcal{B}_0$ with $p_b < E$}
  \State $A_{\mathrm{cur}} \gets$ \textbf{Stage~3 EP Group Co-Solver} (Algorithm~\ref{alg:ep}) on $A_{\mathrm{cur}}$
\EndIf
\State \Return $A_{\mathrm{cur}}$ \Comment{Outer try/except returns $A_0$ on any unexpected error}
\end{algorithmic}
\end{algorithm}

\textbf{Zero-trust judging and noise-gated adoption.} Algorithm~\ref{alg:online}
shows the complete online orchestration. Every candidate is reconstructed from
raw sample IDs and priced by the identical calibrated-model function as $A_0$. A
Stage~2 proposal replaces $A_0$ only if its predicted step-time improvement
exceeds $\epsilon_{\mathrm{adopt}}$ (a numerical $\epsilon$ in our controlled
ablation snapshot; it can be raised to the Ring-jitter noise floor).
Table~\ref{tab:pruning} summarizes every deliberate
pruning choice in Stages~1--2.

\begin{table*}[t]
  \centering
  \caption{Deliberate online pruning choices in \sys{} and their rationale.}
  \label{tab:pruning}
  \small
  \begin{tabularx}{\textwidth}{@{}l X X@{}}
    \toprule
        Pruning decision & Physical / operational rationale & Bounded capability traded off \\
    \midrule
    Freeze Stage~1 multiset $\mathcal{B}_0$ & 96.0\% multiset agreement with offline CP-SAT reference at the evaluated shape; preserves rank alignment & Cannot alter bucket widths unless optional split/merge neighborhood is enabled \\
    Bypass Stage~2 on pure uniform intra-node steps & Uniform SP8 buckets with at least $n_{\min}$ samples/bucket are already balanced by Stage~1 & Zero-cost bypass; skips negligible intra-node micro-imbalance \\
    Three-route portfolio + LPT deduplication & Exposes compute, memory, and regret directions in $O(N\log|\mathcal{B}_0|)$--$O(N^2)$ time & Bounded candidate set rather than exponential branch-and-bound \\
        Pre-place heavy anchors ($>\alpha_{\mathrm{anchor}}\times$ mean) & Prevents light samples from exhausting wide-bucket slots & Fixes anchor-to-wide-bucket mapping during construction \\
    One lightest representative per tier & Augmented ordered index avoids full bucket scans & May skip a heavier same-tier bucket that happened to have higher $\bar s_b$ \\
    Strict improvement gate ($>\epsilon_{\mathrm{adopt}}$) & Prevents coin-flip switches inside model prediction noise & Retains $A_0$ on ties or sub-noise predicted deltas \\
    Zero wall-clock cutoffs & Guarantees bit-identical decisions across all $D$ ranks without broadcasts & Cannot opportunistically spend extra idle CPU cycles on a subset of ranks \\
    \bottomrule
  \end{tabularx}
\end{table*}

\subsection{Stage 3: EP-Coupled Group Co-Solver}
\label{sec:ep}
\label{sec:ep-exec}
\label{sec:ep-prop}
\label{sec:ep-exchange}
\label{sec:ep-place}
\label{sec:ep-compose}
\label{sec:ep-status}

\begin{figure*}[t]
  \centering
  \includegraphics[width=\textwidth]{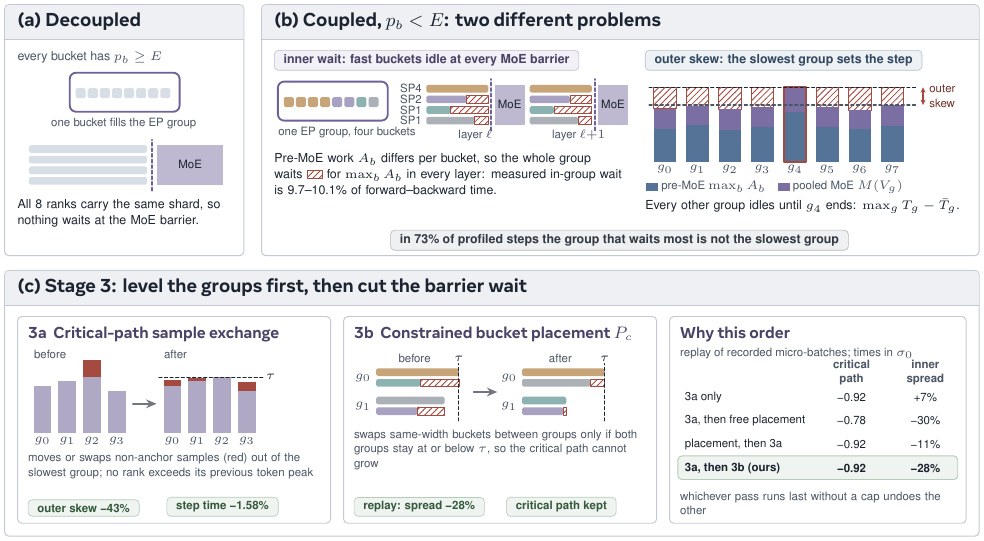}
  \caption{Expert parallelism over 2D USP buckets and Stage~3's two-phase group
  co-solver. \textbf{(a)}~Decoupled phase ($\forall b,\, p_b \ge E$): each EP
  group lies inside a single bucket with zero sample-induced EP wait.
  \textbf{(b)}~Coupled phase ($\exists b,\, p_b < E$) raises two different
  problems: inside a group, multiple narrow buckets share an EP node and faster
  buckets stall at every MoE barrier (inner wait); across groups, the slowest
  group $g^*$ ($g_4$ in the drawing), with the largest
  $\max_{b\subseteq g} A_b + M(V_g)$, sets the step time (outer skew).
  \textbf{(c)}~\textbf{Stage~3a} moves/swaps non-anchor samples off the slowest
  group $g^*$ to lower critical path $\tau = \max_g T_g$;
  \textbf{Stage~3b ($P_c$)} then swaps whole same-width buckets across groups
  subject to $T_g \le \tau$ to compress in-group EP barrier waits without
  surrendering critical-path gains; the replay of Table~\ref{tab:ep-compose}
  shows why the two passes run in this order.}
  \label{fig:ep-exchange}
\end{figure*}

When Expert Parallelism ($E{=}8$) operates over a catalog containing narrow
buckets ($p_b < E$, e.g., $\mathcal{P}=\{1,2,4,8\}$), Stage~2's per-rank
makespan objective is blind to intra-group EP \texttt{dispatch} waits and pooled group
routing $V_g$: even with the cross-node gate lifted, Stage~2 alone adopts
none of the evaluated micro-batches under $E{=}8$. Stage~3 resolves this coupled phase
using the group-level cost model $T_g = \max_{b\subseteq g} A_b + M(V_g) + \beta_g$
(Eq.~\eqref{eq:ep-group}; Figure~\ref{fig:ep-exchange}). Following
\S\ref{sec:obs-sync}, it treats the two imbalances in order of their effect on
step time: the cross-replica imbalance sets the critical path $\max_g T_g$ and
is reduced first; the in-group EP imbalance $\mathcal{S}_{\mathrm{inner}}$ is
reduced only within the slack that remains.

\textbf{Why Stage~3a must precede Stage~3b: contention for inter-group slack.}
Shortening the critical path $\max_g T_g$ and minimizing in-group barrier
spread ($\sum_g (\max_{b\subseteq g} A_b - \min_{b\subseteq g} A_b)$)
compete for the exact same slack---the time margin by which faster EP groups
lead the slowest group $g^*$. Replaying recorded micro-batches of the evaluated workload across all
orderings (Table~\ref{tab:ep-compose} in \S\ref{sec:eval-ep}) shows that
whichever pass runs unconstrained last overwrites the other: running
unconstrained bucket placement after sample exchange (\texttt{C, then P}) groups similar
buckets together to cut inner wait, but concentrates heavy buckets onto one node
and gives back $0.15\,\sigma_0$ of the critical-path gain; running placement before
exchange (\texttt{P, then C}) preserves the $-0.92\,\sigma_0$ critical-path gain, but sample
moves scramble intra-group similarity and destroy two-thirds of the inner-wait
reduction.

\sys{} resolves this slack contention by sequencing two strictly ordered phases
(Algorithm~\ref{alg:ep}):
\begin{enumerate}
\item \textbf{Stage~3a (Critical-Path Sample Exchange)}: Locking the heavy anchor
      sample of each $\mathrm{SP}>1$ bucket and recording the pre-pass per-rank
      token high-water mark $\kappa_{\mathrm{tok}}$ (preventing new modeled token-density peaks),
      Stage~3a executes up to $m_{\mathrm{iter}}$ steepest-descent iterations targeting the
      current slowest group $g^* = \arg\max_g T_g$. At each step, it evaluates
      moving a non-anchor sample out of $g^*$, swapping non-anchor samples
      between $g^*$ and one of the $K_{\mathrm{grp}}$ fastest groups, or exchanging the entire
      sample sets of two same-width buckets, selecting the move that
      lexicographically minimizes the top-$k_{\mathrm{lex}}$ sorted group-time vector. If
      $T^0 - \max_g T_g \le \delta$ (where $T^0$ is the pre-pass critical path $\max_g T_g$ of $A_{\mathrm{S2}}$), Stage~3 exits cleanly.
\item \textbf{Stage~3b (Critical-Path-Constrained Whole-Bucket Placement $P_c$)}:
      Fixing the post-Stage-3a critical path $\tau = \max_g T_g$ as a hard
      ceiling, Stage~3b iteratively swaps same-width buckets between the group
      with the largest internal spread and peer groups \emph{if and only if} the
      swap strictly reduces combined in-group spread
      $(\max_{b\subseteq g} A_b - \min_{b\subseteq g} A_b)$ \emph{while keeping
      both groups at or below $\tau$}. Within each group, buckets are laid out
      contiguously by SP width so rank alignment is preserved identically.
      Stage~3b is evaluated by replay on recorded micro-batches
      (\S\ref{sec:eval-ep}).
\end{enumerate}

\begin{algorithm}[t]
\caption{Stage~3 EP-coupled group co-solver (runs when $\exists b,\, p_b < E$)}
\label{alg:ep}
\small
\begin{algorithmic}[1]
\Require Assignment $A_{\mathrm{S2}}$, group model Eq.~\eqref{eq:ep-group}, iteration budget $m_{\mathrm{iter}}$, target-group width $K_{\mathrm{grp}}$, lexicographic depth $k_{\mathrm{lex}}$, threshold $\delta$
\State Compute group times $T = \{T_g\}_{g\in\mathcal{G}}$ of $A \gets A_{\mathrm{S2}}$;\quad $\kappa_{\mathrm{tok}} \gets \max_r \mathrm{tokens}_r(A)$;\quad $T^0 \gets \max_g T_g$
\Statex \textit{Stage 3a: Critical-path sample exchange (critical path $\max_g T_g$)}
\For{$t = 1$ to $m_{\mathrm{iter}}$}
  \State $g^* \gets \arg\max_g T_g$;\quad $\mathcal{G}_{\mathrm{cand}} \gets \{g^*\} \cup \{\text{the } K_{\mathrm{grp}} \text{ fastest groups with } T_g < T_{g^*}\}$
  \State Enumerate legal non-anchor sample moves, swaps, and same-width bucket exchanges from $b \subseteq g^*$ into $\mathcal{G}_{\mathrm{cand}}$ that preserve non-emptiness, keep all ranks $\le \kappa_{\mathrm{tok}}$, and keep target group $< T_{g^*}$
  \State Re-price affected groups; pick move $c^*$ minimizing top-$k_{\mathrm{lex}}$ lexicographically sorted $T$ (break if no improvement)
  \State Apply $c^*$ to $A$ and update $T$
\EndFor
\If{$T^0 - \max_g T_g \le \delta$} \Return $A_{\mathrm{S2}}$ \EndIf
\Statex \textit{Stage 3b: Critical-path-constrained whole-bucket placement $P_c$ (in-group spread $\max - \min$)}
\State $\tau \gets \max_g T_g$
\Repeat
  \State Pick group $g$ with largest $\mathcal{S}_{\mathrm{inner}}(g)$ having an admissible same-width bucket swap $(b \in g, b' \in g')$ that strictly lowers $\mathcal{S}_{\mathrm{inner}}(g) + \mathcal{S}_{\mathrm{inner}}(g')$ while keeping $T_g \le \tau$ and $T_{g'} \le \tau$
  \State Execute the admissible swap with largest spread reduction; re-align intra-group rank intervals by $p_b$
\Until{no group has an admissible swap}
\State \Return $A$
\end{algorithmic}
\end{algorithm}

\textbf{Cluster-scale complexity decoupling (one to two orders of magnitude more ranks).}
Because Stage~1 orders buckets contiguously by width, at most one ``boundary
group'' per step ever mixes SP1 with wider buckets regardless of cluster size.
While exhaustive search ($K_{\mathrm{grp}}{=}k_{\mathrm{lex}}{=}\infty$) scales as $O(D^2 \log D)$ on $D$
ranks ($3.2$ at the evaluated baseline rank count $D_0$ and $76$ at roughly one order of
magnitude more ranks, in units of the pruned solve time at $D_0$), truncating
target groups
to the $K_{\mathrm{grp}}$ fastest groups and lexicographic comparison to depth $k_{\mathrm{lex}}$
decouples per-iteration work from cluster size: solve latency drops to
$1.0$, $1.9$, and $2.5$ units per micro-batch at $D_0$ ranks and at roughly one
and two orders of magnitude more ranks, matching exhaustive model gains at
$D_0$ ranks and slightly exceeding them at roughly one order of magnitude more
ranks---comfortably hidden inside dataloader prefetching.

%% ============================================================================
\section{Comprehensive Evaluation}
\label{sec:eval}

We evaluate \sys{} across six experimental questions:
(1)~End-to-end throughput and memory resilience of a single untuned \sys{}
configuration against static USP baselines across Load 1$\times$--8$\times$ (\S\ref{sec:eval-main});
(2)~Internal stage-by-stage attribution, route portfolio contributions, Ring
guard necessity, and cost-model A/B causality (\S\ref{sec:eval-where});
(3)~Hard active-memory budgets ($\le M_0$) comparing intra-topology sample
swapping against cross-node bucket merging (\S\ref{sec:eval-memory});
(4)~EP-coupled cross-replica and in-group skew reduction on a smaller MoE DiT
(\S\ref{sec:eval-ep});
(5)~Online cost-model closure across all steady steps of the main evaluation and the
over-budget validity boundary (\S\ref{sec:eval-accuracy}); and
(6)~Numerical correctness and evaluation scope (\S\ref{sec:eval-correct}).

\subsection{Experimental Setup and Paired Methodology}
\label{sec:eval-setup}

All non-EP primary experiments run on a multi-node test cluster of 8-GPU nodes
with the evaluated larger multimodal MoE DiT configuration: $\mathcal{P}=\{8,16,32\}$,
$U{=}8$, Ring backward slice count $K_{16}{=}K_{32}{=}4$, full activation
checkpointing, and the active attention-recompute cache. At $U{=}8$, the $D$ GPUs form $D/8$ node-level
SP8 slots; each optimizer step schedules GBS samples as a single micro-batch
across buckets spanning $1$, $2$, or $4$ slots ($\mathrm{SP8/16/32}$). Global
batch size is reported as a relative load, Load~1$\times$, 2$\times$, 4$\times$, and 8$\times$.
The primary benchmark stream is the anonymized high-resolution video-generation multimodal workload of
Figure~\ref{fig:workload}. Every run trains a fixed number of steps from fresh initialization,
and all configurations consume the identical sample sequence for paired
evaluation. A fixed warm-up window serves as compilation/autotune warmup; all metrics are
computed on the fixed post-warmup steady window across repeated back-to-back rounds per configuration,
reporting per-step paired differences relative to \sys{} of the same round with
10{,}000-resample stratified bootstrap $95\%$ confidence intervals (CIs).

\textbf{Metrics.} \emph{Step time}: rank-0 wall-clock duration per optimizer step,
reported relative to the mean \sys{} step time at Load~1$\times$ ($T_{\mathrm{ref}} \equiv 1.0$).
\emph{Outer skew}: $\max_g T_g - \bar T_g$ (or per-rank real-token $\max/\mathrm{mean}$).
\emph{Inner EP wait}: per-step sum across all MoE barriers of latest minus
earliest rank arrival within an EP group. \emph{Memory}: both peak reserved
caching-allocator memory and peak active (live tensor) memory per GPU, in units of the operating budget $M_0$.

\subsection{End-to-End Performance Across Global Batch Sizes}
\label{sec:eval-main}

\begin{table*}[t]
\centering
\caption{End-to-end comparison of \sys{} against static 2D USP configurations on
the multi-node test cluster across Load 1$\times$--8$\times$ (means over the steady window across repeated rounds).
Step time is normalized to the \sys{} mean at Load~1$\times$ ($T_{\mathrm{ref}} \equiv 1.000$).
$\Delta$ denotes paired per-step step-time overhead relative to \sys{} (positive
means slower than \sys{}), with stratified 95\% bootstrap CIs. Memory reports
peak reserved memory per GPU in units of $M_0$ (active peaks discussed in text).
$^\ddagger$Out-of-memory at step~1 during smoke testing.}
\label{tab:main}
\footnotesize
\setlength{\tabcolsep}{4.6pt}
\begin{tabular}{@{}l rr rr rr rr@{}}
\toprule
  & \multicolumn{2}{c}{Load 1$\times$} & \multicolumn{2}{c}{Load 2$\times$} & \multicolumn{2}{c}{Load 4$\times$} & \multicolumn{2}{c}{Load 8$\times$}\\
\cmidrule(lr){2-3}\cmidrule(lr){4-5}\cmidrule(lr){6-7}\cmidrule(l){8-9}
Configuration & \makecell[rt]{Time\\(norm.)} & \makecell[rt]{$\Delta$ (\%)\\{}[95\% CI]} & \makecell[rt]{Time\\(norm.)} & \makecell[rt]{$\Delta$ (\%)\\{}[95\% CI]} & \makecell[rt]{Time\\(norm.)} & \makecell[rt]{$\Delta$ (\%)\\{}[95\% CI]} & \makecell[rt]{Time\\(norm.)} & \makecell[rt]{$\Delta$ (\%)\\{}[95\% CI]}\\
\midrule
\textbf{\sys{}} & \textbf{1.000} & -- & \textbf{1.636} & -- & \textbf{2.947} & -- & \textbf{5.582} & --\\
Static SP8 ($U8\times R1$) & 1.592 & $+59.19$ & 1.834 & $+12.14$ & 2.994 & $+1.58$ & 5.636 & $+0.97$\\
 & \multicolumn{2}{r}{\scriptsize$[56.06,\,62.51]$} & \multicolumn{2}{r}{\scriptsize$[10.44,\,13.97]$} & \multicolumn{2}{r}{\scriptsize$[0.69,\,2.63]$} & \multicolumn{2}{r}{\scriptsize$[0.88,\,1.07]$}\\
Static SP16 ($U8\times R2$) & 1.026 & $+2.64$ & 1.630 & $-0.37$ & 3.015 & $+2.32$ & 7.670 & $+37.41$\\
 & \multicolumn{2}{r}{\scriptsize$[1.38,\,3.94]$} & \multicolumn{2}{r}{\scriptsize$[-0.72,\,-0.01]$} & \multicolumn{2}{r}{\scriptsize$[2.16,\,2.47]$} & \multicolumn{2}{r}{\scriptsize$[35.42,\,39.41]$}\\
Static SP32 ($U8\times R4$) & 1.045 & $+4.50$ & 1.724 & $+5.40$ & 3.210 & $+8.93$ & \multicolumn{2}{c}{OOM$^\ddagger$}\\
 & \multicolumn{2}{r}{\scriptsize$[3.52,\,5.38]$} & \multicolumn{2}{r}{\scriptsize$[4.97,\,5.82]$} & \multicolumn{2}{r}{\scriptsize$[8.71,\,9.14]$} & \multicolumn{2}{r}{}\\
\midrule
  & \multicolumn{2}{r}{Memory ($M_0$)} & \multicolumn{2}{r}{Memory ($M_0$)} & \multicolumn{2}{r}{Memory ($M_0$)} & \multicolumn{2}{r}{Memory ($M_0$)}\\
\cmidrule(lr){2-3}\cmidrule(lr){4-5}\cmidrule(lr){6-7}\cmidrule(l){8-9}
\textbf{\sys{}} & \multicolumn{2}{r}{0.855} & \multicolumn{2}{r}{0.962} & \multicolumn{2}{r}{1.052} & \multicolumn{2}{r}{1.294}\\
Static SP8 ($U8\times R1$) & \multicolumn{2}{r}{0.944} & \multicolumn{2}{r}{0.942} & \multicolumn{2}{r}{1.070} & \multicolumn{2}{r}{1.283}\\
Static SP16 ($U8\times R2$) & \multicolumn{2}{r}{0.841} & \multicolumn{2}{r}{0.982} & \multicolumn{2}{r}{1.167} & \multicolumn{2}{r}{1.275}\\
Static SP32 ($U8\times R4$) & \multicolumn{2}{r}{0.907} & \multicolumn{2}{r}{1.046} & \multicolumn{2}{r}{1.239} & \multicolumn{2}{c}{OOM$^\ddagger$}\\
\bottomrule
\end{tabular}
\end{table*}

Table~\ref{tab:main} reports end-to-end performance across Load 1$\times$, 2$\times$, 4$\times$, and 8$\times$.

\textbf{One untuned configuration outperforms or matches the tested static degrees within the evaluated regimes.}
Without tuning any hyperparameter across batch sizes, \sys{} outperforms the best
static configuration by $+2.64\%$ at Load~1$\times$ (over SP16), $+1.58\%$ at Load~4$\times$
(over SP8), and $+0.97\%$ at Load~8$\times$ (over SP8), while tying static SP16 within
run-to-run noise ($-0.37\%$, vs.\ $0.3\%$ identical-layout variance) at Load~2$\times$.
No single static degree survives across regimes: picking the wrong static width
incurs penalties up to $+59.2\%$ (Load~1$\times$), $+12.1\%$ (Load~2$\times$), $+8.9\%$ (Load~4$\times$),
and $+37.4\%$ or immediate OOM (Load~8$\times$).

\textbf{Static USP degrees fail on the three vertices of the EP-Aware Impossibility Triangle.}
Table~\ref{tab:main} provides a textbook empirical demonstration of \S\ref{sec:triangle}:
\begin{itemize}
\item \emph{Failure on Vertex~1 ($\Phi_{\mathrm{time}}^{\mathrm{EP}}$, Execution stragglers)}: Static SP8 suffers
      $+59.2\%$ and $+12.1\%$ slowdowns at Load~1$\times$ and Load~2$\times$ because each 8-GPU
            group receives only very few samples; whichever node draws a clip longer than $2.4\,j_{\mathrm{med}}$
      bottlenecks the entire cluster. Even at Load~4$\times$, the entire $+1.58\%$
      average penalty of Static SP8 stems from the $4\%$ of steady steps
      containing ultra-long samples ($2.5$--$3.56\,j_{\mathrm{med}}$), on which Static
      SP8 is $37\%$ slower (95\% CI $[25\%, 50\%]$) while \sys{} dynamically
      opens cross-node buckets.
\item \emph{Failure on Vertex~3 ($\Phi_{\mathrm{comm}}$, Excess cross-node Ring \& skew tax)}: Static SP32
      equalizes compute across groups nearly perfectly, yet trails \sys{} by
            $+4.5\%$, $+5.4\%$, and $+8.9\%$ at Load 1$\times$, 2$\times$, and 4$\times$ because every step
      pays 4-node Ring dKV tail and forward-KV exposure plus $3.01\times$ a2a
      arrival skew on samples that did not need cross-node sharding.
\item \emph{Failure on Vertex~2 ($\Phi_{\mathrm{mem}}$, Ring buffer memory wall)}: At
      Load~8$\times$, Static SP32 immediately runs out of HBM, while Static SP16 suffers
            a catastrophic $+37.4\%$ slowdown
      caused by Ring staging buffers pushing active memory to $1.095\,M_0$ vs.\
      $1.01\,M_0$ under \sys{} (\S\ref{sec:eval-accuracy}).
\end{itemize}

\textbf{Why Load~2$\times$ marks the exact crossover tie on narrow-tail data.} At Load~2$\times$
on this dataset, the heaviest sample per step routinely exceeds one SP8 slot's
fair share ($8/D$ of step work) but rarely exceeds one SP16 group's share ($16/D$
of step work). Uniform SP16 therefore packs a few samples per group smoothly while
paying a modest 2-node Ring tax; \sys{} saves Ring traffic on node-local SP8
buckets at the cost of slightly coarser SP8 granularity with very few samples per bucket, resulting in
an exact tie. Whenever steps frequently contain samples exceeding an SP16 fair
share (as at Load~1$\times$, or under heavier-tailed distributions) or rarely require
cross-node buckets (Load~4$\times$ and 8$\times$), \sys{} pulls decisively ahead.

\textbf{Workload scope.} Because the high-resolution stream
in Figure~\ref{fig:workload} has a concentrated tail ($\mathrm{P99}/\mathrm{P50} = 2.0$)
and homogeneous modality ratios, cross-node GPU-steps drop from $94\%$ at Load~1$\times$
to $33\%$, $1\%$, and $0\%$ at Load 2$\times$, 4$\times$, and 8$\times$. The comparison in
Table~\ref{tab:main} is therefore specific to a narrow-tail mixture. We do not
repeat it on heavier-tailed or modality-skewed mixtures (ultra-long
samples of $2.6$--$6.1\,j_{\mathrm{med}}$, samples with skewed modality ratios).
Wide pure-CP is compared analytically (\S\ref{sec:obs-cp-vs-usp}) rather
than measured.

\subsection{Stage-by-Stage Attribution, Portfolio Routes, and Cost-Model Ablations}
\label{sec:eval-where}
\label{sec:eval-ablation}
\label{sec:eval-abl-routes}
\label{sec:eval-abl-cost}
\label{sec:eval-benefit}
\label{sec:eval-mechanism}
\label{sec:eval-gbs}

\begin{table}[t]
\centering
\caption{Internal stage-wise decomposition of \sys{}: full \sys{} (Stage~1 +
Stage~2) vs.\ Stage~1 Topology Crystallizer alone across Load 1$\times$--8$\times$ (steady
window, repeated rounds pooled; step time normalized as in Table~\ref{tab:main}). ``Adopted $\Delta$'' isolates steps where Stage~2
selects a portfolio layout over $A_0$.}
\label{tab:stage-ablation}
\footnotesize
\setlength{\tabcolsep}{4.2pt}
\begin{tabular}{@{}l r r r r@{}}
\toprule
Metric & Load 1$\times$ & Load 2$\times$ & Load 4$\times$ & Load 8$\times$ \\
\midrule
Cross-node topology steps (share) & $100\%$ & $84.1\%$ & $4.1\%$ & $0\%$ \\
Stage~2 adopted steps (share) & $31.4\%$ & $53.2\%$ & $2.3\%$ & $0\%$ \\
Stage-1-only step time (norm.) & $1.040$ & $1.659$ & $2.947$ & $5.582$ \\
\textbf{\sys{} (Stage 1+2) time (norm.)} & $\mathbf{1.000}$ & $\mathbf{1.636}$ & $\mathbf{2.947}$ & $\mathbf{5.582}$ \\
All-step Stage-1 overhead vs.\ full & $+3.98\%$ $[2.91, 5.12]$ & $+1.41\%$ $[1.08, 1.77]$ & $+0.00\%$ $[-0.12, 0.09]$ & $0.00\%$ (bypassed) \\
\textbf{Adopted-step gain of Stage 2} & $\mathbf{+13.2\%}$ $\mathbf{[10.6, 16.0]}$ & $\mathbf{+2.84\%}$ $\mathbf{[2.24, 3.46]}$ & $+0.1\%$ $[-1.5, 1.7]$ & -- \\
\bottomrule
\end{tabular}
\end{table}

\begin{figure*}[t]
  \centering
  \includegraphics[width=\textwidth]{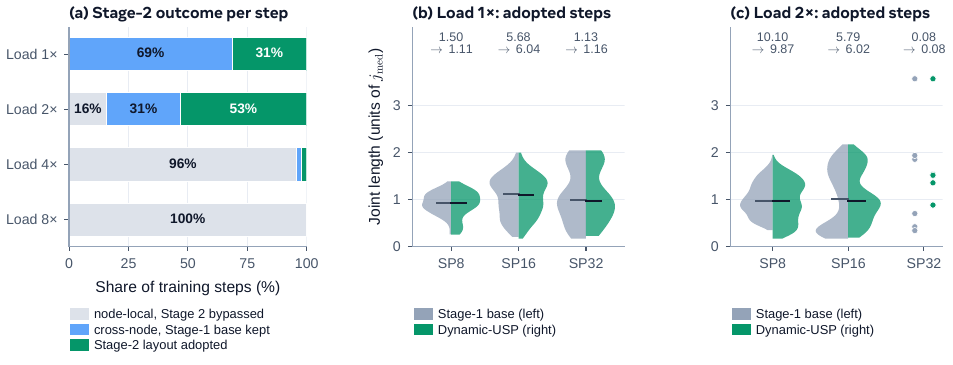}
  \caption{Stage~2 activation and sample redistribution across Load 1$\times$--8$\times$.
    \textbf{(a)}~Per-step outcome over the full run: automatic zero-cost bypass on
  pure node-local topologies, retention of Stage~1 base $A_0$, or adoption of a
  Stage~2 portfolio layout. \textbf{(b, c)}~Per-tier joint-length distributions
  on adopted steps under Stage~1 base (left half-violins) vs.\ \sys{} (right
    half-violins); top annotations show mean joint tokens per step in each tier,
  in units of $j_{\mathrm{med}}$.}
  \label{fig:gains}
\end{figure*}

\textbf{Complementary division of labor between Stage~1 and Stage~2.}
Table~\ref{tab:stage-ablation} and Figure~\ref{fig:gains} isolate how Stage~1
and Stage~2 contribute across batch regimes. Stage~1 alone prevents the
catastrophic static-tier failures at Load~4$\times$ and Load~8$\times$, automatically bypassing
Stage~2 at zero cost when all buckets remain node-local. However, at Load~1$\times$ and
Load~2$\times$ where cross-node buckets dominate, Stage~1 alone trails Static SP16 at
Load~2$\times$ by $1.79\%$ and merely ties it at Load~1$\times$. Stage~2 eliminates this deficit:
on the steps where Stage~2 adopts an alternative layout, Stage~1's base layout is
\textbf{$13.2\%$ slower at Load~1$\times$} and \textbf{$2.84\%$ slower at Load~2$\times$}
($+3.98\%$ and $+1.41\%$ across all steady steps). As Figure~\ref{fig:gains}b--c
shows, Stage~2 achieves this without altering $\mathcal{B}_0$: at Load~1$\times$ it shifts
token mass from overloaded SP8 buckets ($1.50\to 1.11\,j_{\mathrm{med}}$) into
under-utilized SP16 buckets ($5.68\to 6.04\,j_{\mathrm{med}}$); at Load~2$\times$ it swaps
short filler clips out of cross-node SP16 buckets (raising SP16 P10 length from
$0.26$ to $0.37\,j_{\mathrm{med}}$ to protect Ring overlap) into node-local SP8
buckets, lowering critical-to-mean bucket compute skew from $1.126\to 1.083$
(Load~1$\times$) and $1.082\to 1.061$ (Load~2$\times$).

\begin{figure}[t]
  \centering
  \includegraphics[width=0.62\linewidth]{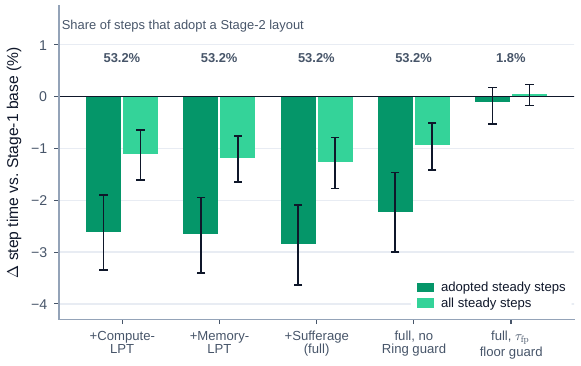}
    \caption{Stage~2 route portfolio and Ring-guard ablation at Load~2$\times$ on a fixed
  machine set (paired $\Delta$ step time relative to Stage~1 base on
  the adopted steady steps and on all steady steps).}
  \label{fig:ablation}
\end{figure}

\textbf{Route portfolio and Ring-guard ablation (Load~2$\times$).}
Figure~\ref{fig:ablation} ablates the three construction routes and two Ring
guard formulations across repeated back-to-back Load~2$\times$ runs on identical machines:
\begin{itemize}
\item \emph{Routes}: Compute-LPT alone captures $-2.61\%$ on adopted steps
      ($-1.12\%$ overall), while adding Memory-LPT and Sufferage reaches
            $-2.85\%$ on adopted steps ($-1.27\%$ overall), modifying a few additional
      steady steps. On this homogeneous-modality dataset, compute scales nearly
      monotonically with $j_i$, causing Memory-LPT's queue to coincide with
            Compute-LPT on $93\%$ of cross-node steps (automatically deduplicated at
      zero cost). Crucially, because non-winning routes are gated by the exact
      same end-to-end judge, retaining Memory-LPT and Sufferage incurs zero
      downside on homogeneous streams; they are kept as coverage for workloads
      in which modality skew or tight memory caps separate length from FLOPs, a
      regime this ablation does not exercise.
\item \emph{Ring guard alignment}: Replacing the calibrated validity
      guard with an uncalibrated first-principles hiding-margin guard (floor $\tau_{\mathrm{fp}}$)
      rejects nearly all cross-node placements, collapsing adoptions from $53.2\%$
      to $1.8\%$ of steps and erasing the entire speedup ($+0.06\%$ overall). Admission
      guards must be co-calibrated with the pricing engine.
\end{itemize}

\begin{figure}[t]
  \centering
  \includegraphics[width=\linewidth]{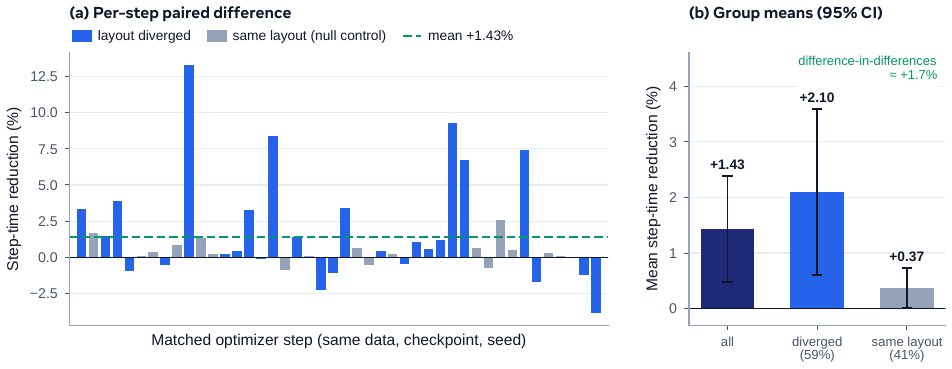}
    \caption{Paired online cost-model A/B at Load~2$\times$ (\calibv{} vs.\ \fp{} driving
  the identical Stage~2 solver from the same evaluated checkpoint), shown as relative step-time
  reduction (positive: the calibrated model is faster). Identical-layout
  steps (grey) act as an internal null control for difference-in-differences
  attribution.}
  \label{fig:benefit}
\end{figure}

\begin{figure}[t]
  \centering
  \includegraphics[width=\linewidth]{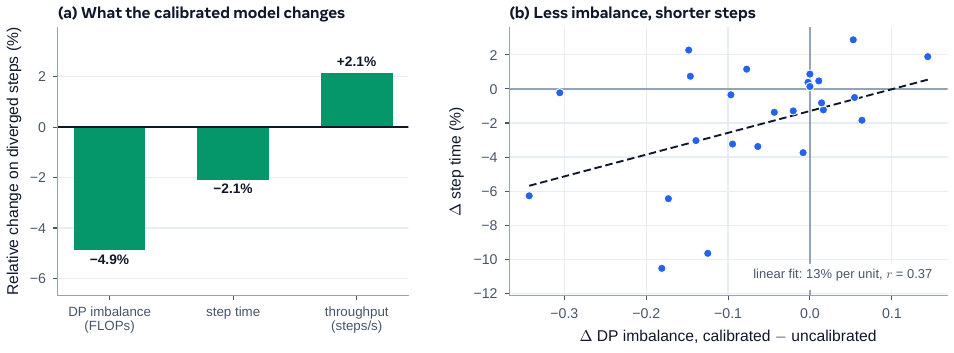}
    \caption{Mechanism of the calibrated-model gains on diverged steps (Load~2$\times$):
    \calibv{} reduces real per-rank token skew
  by $-4.9\%$ ($1.28\to 1.21$) and wall-clock step time by $-2.10\%$.}
  \label{fig:mechanism}
\end{figure}

\begin{figure}[t]
  \centering
  \includegraphics[width=\linewidth]{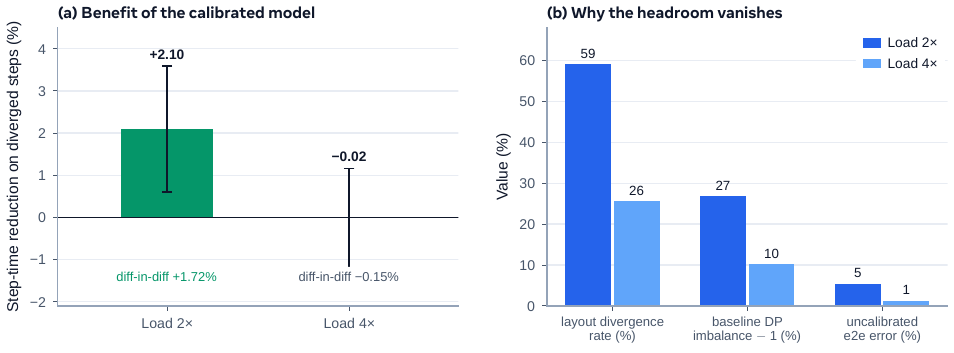}
  \caption{Regime boundary of cost-model fidelity (Load~2$\times$ vs.\ Load~4$\times$): as
  larger batches dilute baseline imbalance ($1.27\to 1.10$) and layout divergence
  ($59\%\to 26\%$), recoverable scheduling headroom shrinks below run-to-run noise.}
  \label{fig:gbs}
\end{figure}

\textbf{Causal cost-model attribution (calibrated vs.\ uncalibrated analytical model).}
To test whether gains stem from physical cost fidelity rather than heuristic luck,
Figures~\ref{fig:benefit}--\ref{fig:gbs} compare \calibv{} against
\fp{} ($\mathrm{a2a}{=}0$, fixed Ring constants) driving the exact same
Stage~2 solver from the same evaluated checkpoint. At Load~2$\times$ (a fixed window of
paired steps), the models diverge on $59\%$ of steps: \calibv{} improves
step time by $-2.10\%$ on diverged steps,
consistent with attributing a difference-in-differences net gain of
$\approx -1.7\%$ step time after subtracting the $-0.37\%$
run-order shift measured on the identical-layout control steps. On these steps,
\calibv{} cuts real
token imbalance by $-4.9\%$ (Figure~\ref{fig:mechanism}). At
Load~4$\times$, baseline imbalance drops to $1.10$ and the paired protocol
shows no statistically detectable difference-in-differences benefit
($+0.15\%$ step time; Figure~\ref{fig:gbs}), illustrating a general systems principle:
\emph{cost-model accuracy is necessary but not sufficient for speedup; gains
require both baseline imbalance and distinct reachable layouts}.

\subsection{Hard Memory Budgets (\texorpdfstring{$\le M_0$}{<= M0}): Intra-Topology Swap vs.\ Bucket Merge}
\label{sec:eval-memory}

\begin{figure*}[t]
  \centering
  \includegraphics[width=\textwidth]{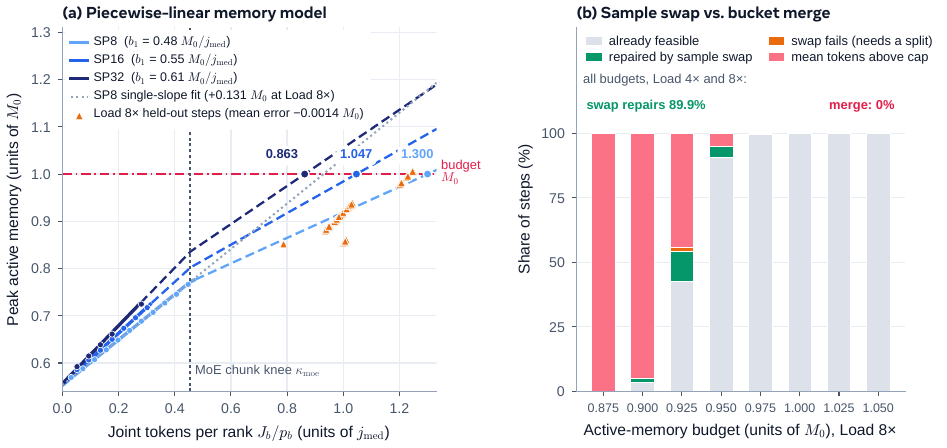}
    \caption{Peak active-memory modeling and hard-budget scheduling ($0.80$--$1.125\,M_0$)
  across the full runs of Load~4$\times$ and Load~8$\times$. \textbf{(a)}~Piecewise-linear memory
  curves fitted on a large rank-step set with the MoE
  chunking knee $\kappa_{\mathrm{moe}}$ and held-out Load~8$\times$ validation; cross-node Ring buffers reduce
  per-GPU token capacity at $M_0$ from $1.300\,j_{\mathrm{med}}$ (SP8) to $1.047\,j_{\mathrm{med}}$
  (SP16). \textbf{(b)}~Step feasibility outcomes across active-memory budgets at
  Load~8$\times$: intra-topology sample swapping repairs $89.9\%$ of violating steps across
  the sweep, whereas cross-node bucket merging succeeds on none of the attempts.}
  \label{fig:memory-tradeoff}
\end{figure*}

\begin{table*}[t]
\centering
\caption{Memory--compute--communication trade-off across tight active-memory
budgets $M_{\mathrm{budget}} \in [0.80, 1.00]\,M_0$ (full run per load level, judged by
\calibv{}; step outcomes as shares of all steps, rounded to whole percent). ``Avg.\ infeasible'' denotes steps where mean tokens/GPU already
exceed the SP8 cap (requiring micro-batch splitting). Under real Ring buffer
costs, cross-node merging fails every cap check ($0\%$ success).}
\label{tab:mem-sim}
\footnotesize
\setlength{\tabcolsep}{3.6pt}
\begin{tabular}{@{}c c r r r r r r r@{}}
\toprule
Load & \makecell[c]{$M_{\mathrm{budget}}$\\($M_0$)} & \makecell[r]{SP8 / SP16\\cap ($j_{\mathrm{med}}$)} & \makecell[r]{Already\\OK} & \makecell[r]{Avg.\\infeas.} & \makecell[r]{Need\\repair} & \makecell[r]{Swap\\repaired} & \makecell[r]{Merge\\repaired} & \makecell[r]{Mean $\Delta T_{\mathrm{step}}$\\(repaired)} \\
\midrule
4$\times$ & $1.000$ & $1.300$ / $1.047$ & $100\%$ & $0\%$   & $0\%$  & --          & --        & $0.00\%$ \\
4$\times$ & $0.825$ & $0.653$ / $0.524$ & $99\%$ & $0\%$   & $<1\%$  & $50\%$  & $0\%$ & $-1.72\%$ \\
4$\times$ & $0.800$ & $0.560$ / $0.451$ & $67\%$ & $9\%$  & $25\%$ & $91\%$ & $0\%$ & $+3.40\%$ \\
\midrule
8$\times$ & $1.000$ & $1.300$ / $1.047$ & $100\%$ & $0\%$   & $0\%$  & --          & --        & $0.00\%$ \\
8$\times$ & $0.975$ & $1.208$ / $0.973$ & $>99\%$ & $0\%$   & $<1\%$  & $100\%$ & $0\%$ & $+11.64\%$ \\
8$\times$ & $0.950$ & $1.115$ / $0.898$ & $90\%$ & $5\%$  & $5\%$ & $100\%$ & $0\%$ & $+2.96\%$ \\
8$\times$ & $0.925$ & $1.023$ / $0.823$ & $43\%$  & $44\%$  & $13\%$ & $86\%$ & $0\%$ & $+2.98\%$ \\
8$\times$ & $0.900$ & $0.930$ / $0.748$ & $4\%$   & $95\%$ & $1\%$  & $100\%$ & $0\%$ & $+0.50\%$ \\
\midrule
\multicolumn{3}{@{}l}{\textbf{Pooled across all constrained points (real caps)}} & -- & $55\%$ & $\mathbf{4.5\%}$ & $\mathbf{89.9\%}$ & $\mathbf{0\%}$ & $\mathbf{+3.17\%}$ ($29\%$ of repairs $\le 0\%$) \\
\bottomrule
\end{tabular}
\end{table*}

To evaluate how \sys{} enforces strict memory ceilings ($\text{s.t. } M_{\mathrm{peak}}
\le M_{\mathrm{budget}}$), we sweep $M_{\mathrm{budget}}$ from $0.80$ to $1.125\,M_0$
across all evaluated steps of Load~4$\times$ and Load~8$\times$, comparing Stage~2's
intra-topology sample-swap repair against topology-altering bucket merging
($\mathrm{SP8}+\mathrm{SP8}\to\mathrm{SP16}$, $\mathrm{SP16}+\mathrm{SP16}\to\mathrm{SP32}$).
Figure~\ref{fig:memory-tradeoff}b and Table~\ref{tab:mem-sim} reveal three
striking results:
\begin{enumerate}
\item \textbf{Evaluated operating point ($M_{\mathrm{budget}}=M_0$) is
      100\% model-admissible without topology inflation.} Under \sys{}, both
      Load~4$\times$ and Load~8$\times$ satisfy modeled $M_{\mathrm{peak}} \le M_0$ on all
      steps without repair or bucket widening: the heaviest Load~8$\times$
      bucket reaches $1.25\,j_{\mathrm{med}}$ tokens/rank, corresponding to $0.985\,M_0$
      predicted and $1.006\,M_0$ measured active memory (within
      Eq.~\eqref{eq:mem-model}'s $0.020\,M_0$ P95 band and well clear of the
      $\sim 1.095\,M_0$ caching-allocator thrashing zone).
\item \textbf{Intra-topology sample swapping rescues 89.9\% of memory violations
            at minimal step-time cost.} Across tight budgets ($0.80$--$0.825\,M_0$ at
      Load~4$\times$; $0.90$--$0.975\,M_0$ at Load~8$\times$), a subset of steps contains buckets exceeding
      their tier memory cap while global average tokens remain feasible. Keeping
      the topology fixed and swapping long/short samples with lighter partner
            buckets repairs \textbf{$89.9\%$ of these steps} in negligible
      median CPU time, trading an average of only $+3.17\%$ predicted step time
      for memory legality---with $29\%$ of the repaired steps incurring
      \emph{zero or negative} step-time penalty.
\item \textbf{Cross-node bucket merging fails on every attempt due to Ring buffer
      memory overhead.} Intuitively, one might merge an overflowing SP8 bucket
      with a lighter SP8 partner into an SP16 bucket to average their tokens.
            Under real hardware memory physics, \emph{every single one of the
      attempted merges is rejected}: crossing the node boundary activates Ring
      staging buffers that lower the per-rank token cap by $\sim 20\%$ (e.g., at
      $0.925\,M_0$, SP8 allows $1.023\,j_{\mathrm{med}}$ tokens/rank whereas SP16 allows only
      $0.823\,j_{\mathrm{med}}$). Even in an idealized counterfactual where cross-node Ring
      buffers consume zero extra memory (equal-cap ablation), merging
      incurs $5.3\%$--$6.8\%$ step-time penalties from exposed Ring communication
      and loses to sample swapping on $94\%$ of the steps where both succeed.
\end{enumerate}

\subsection{EP-Coupled Evaluation on a Smaller MoE DiT}
\label{sec:eval-ep}

We evaluate \sys{}'s Stage~3 (the EP Group Co-Solver, \S\ref{sec:ep}) on the
multi-node test cluster with intra-node NVLink SHARP (NVLS)
expert parallelism ($E{=}8$), $\mathcal{P}=\{1,2,4,8\}$, Mega-USP, and
offloaded recompute on shorter-sequence
multimodal video data (a denser-sample regime). Arms run in interleaved A-B-B-A
fixed-length blocks on identical machines, training the exact same sample sequence
with full all-rank Nsight Systems profiling on a fixed window of steps. Times
in this subsection are reported in units of $\sigma_0$, the Stage-1 baseline
outer skew $\max_g T_g - \bar T_g$. The evaluated
high-resolution configuration ($\mathcal{P}=\{8,16,32\}$) is decoupled by
construction (\S\ref{sec:obs-sync}), so Stage~3 is evaluated in this coupled
setting only.

\begin{table}[t]
  \centering
  \small
  \caption{Stage~3a critical-path sample exchange vs.\ Stage~1 baseline on the
    smaller MoE DiT (multi-node test cluster, $E{=}8$, shorter-sequence workload; interleaved A-B-B-A jobs;
  times in units of the Stage-1 outer skew $\sigma_0$).}
  \label{tab:ep-exchange}
  \footnotesize
  \setlength{\tabcolsep}{4.4pt}
  \begin{tabular}{@{}l r r@{}}
    \toprule
    Metric & Stage 3a $-$ Stage 1 & 95\% CI / consistency \\
    \midrule
        End-to-end step time (job 1 / pooled jobs) & $-1.84\%$ / $-1.58\%$ & $[-3.07,-0.61]\%$ / $[-2.26,-0.90]\%$ \\
    Outer skew: $\max_g T_g - \bar T_g$ & $-0.43\,\sigma_0$ ($1.00\to 0.57$, $-43\%$) & $\pm 0.18\,\sigma_0$ (all profiled steps) \\
    Measured group critical path $\max_g T_g$ & $-0.46\,\sigma_0$ & $\pm 0.27\,\sigma_0$ ($91\%$ of profiled steps) \\
    DiT forward+backward span & $-0.40\,\sigma_0$ & $\pm 0.25\,\sigma_0$ \\
    Inner in-group EP barrier wait & $+0.04\,\sigma_0$ & $\pm 0.10\,\sigma_0$ (targeted by Stage 3b) \\
    \bottomrule
  \end{tabular}
\end{table}

\begin{table}[t]
  \centering
  \small
    \caption{Replay of recorded micro-batches of the evaluated workload (multi-node test cluster) across
  all Stage~2 and Stage~3 composition orders under Eq.~\eqref{eq:ep-group}.
  $P$: unconstrained bucket placement; $C$: Stage~3a sample exchange; $P_c$:
  Stage~3b critical-path-constrained placement. Times are in units of $\sigma_0$. All entries are model
  predictions; on hardware, $P$ alone left the critical path unchanged
  ($-0.02\,\sigma_0$, 95\% CI $\pm 0.34\,\sigma_0$) and $C$ cut it by $0.46\,\sigma_0$
  (Table~\ref{tab:ep-exchange}).}
  \label{tab:ep-compose}
  \setlength{\tabcolsep}{4.0pt}
  \begin{tabular}{@{}l r r r r@{}}
    \toprule
    Solver pipeline & $\Delta\max_g T_g$ & Noise-eq.\ E2E & Inner spread $\mathcal{S}_{\mathrm{inner}}$ & Outer $\max_g T_g - \bar T_g$ \\
    \midrule
        Stage~1 only & $0$ & $0$ & $5.21$ & $1.00$ \\
    Stage~1 + Stage~2 (gate lifted) & $0$ & $0$ & $5.21$ & $1.00$ \\
    Unconstrained placement ($P$) & $-0.38$ & $-0.33$ & $-35\%$ & $0.74$ \\
    Stage~3a exchange only ($C$) & $-0.92$ & $-0.62$ & $+7\%$ & $0.10$ \\
    $P$, then $C$ & $-0.92$ & $-0.64$ & $-11\%$ & $0.13$ \\
    $C$, then unconstrained $P$ & $-0.78$ & $-0.61$ & $-30\%$ & $0.34$ \\
    \textbf{\sys{} Stage 3 ($C$, then $P_c$)} & $\mathbf{-0.92}$ & $\mathbf{-0.66}$ & $\mathbf{-28\%}$ & $\mathbf{0.20}$ \\
    \bottomrule
  \end{tabular}
\end{table}

\textbf{Narrow tiers are required.} Forcing uniform $\mathrm{SP}{=}8$ to remove
sub-EP coupling slows measured step time by $115\%$ ($49\%$ after
removing dataloader stalls), and restricting the catalog to $\{1,8\}$ raises
per-rank max/mean load to $2.02\times$. The coupled phase therefore has to be
scheduled rather than avoided.

\textbf{Shortening the slowest group shortens the step.} Across repeated
interleaved jobs, Stage~3a reduces end-to-end step time by $1.84\%$,
$1.70\%$, and $1.22\%$ ($1.58\%$ pooled, 95\% CI $[0.90\%, 2.26\%]$). It cuts
the slowest-minus-mean group time by $43\%$ ($1.00\to 0.57\,\sigma_0$, all
profiled steps) and the measured critical path by $0.46\,\sigma_0$, while in-group EP
wait stays within noise ($+0.04 \pm 0.10\,\sigma_0$). The median relative loss difference
is $9\times 10^{-4}$, with no drift (Table~\ref{tab:ep-exchange}).

\textbf{Balancing in-group wait alone does not.} Unconstrained whole-bucket
placement ($P$) is the mirror case. On hardware it cuts cluster-wide in-group
EP wait by $5\%$--$8\%$ and boundary-group wait by $14\%$--$29\%$, matching the
pre-committed model prediction within $0.5\%$ ($-0.207\,\sigma_0$ measured vs.\
$-0.208\,\sigma_0$ predicted), yet the measured critical path does not move ($-0.02\,\sigma_0$,
95\% CI $\pm 0.34\,\sigma_0$): the group it relieves is usually not the slowest one
(\S\ref{sec:obs-sync}). Together with Stage~3a, this confirms that the
scheduling target under EP is the group-level step time, not either imbalance
on its own.

\textbf{Composition (replay).} Replaying the recorded micro-batches
(Table~\ref{tab:ep-compose}), Stage~3b placed after Stage~3a ($C$, then $P_c$)
keeps the full $-0.92\,\sigma_0$ critical-path reduction of $C$ and cuts in-group
barrier spread by $28\%$, whereas unconstrained placement after the exchange
gives back $0.15\,\sigma_0$ of critical path. Stage~2 alone adopts no micro-batch in
this setting.

\subsection{Online Cost-Model Accuracy and the Over-Budget Validity Boundary}
\label{sec:eval-accuracy}
\label{sec:eval-closure}

\begin{table}[t]
\centering
\caption{Bucket-aligned component predicted/measured ratios on paired training
segments (calibrated vs.\ uncalibrated analytical model).}
\label{tab:component}
\small
\begin{tabular}{@{}l c c c c@{}}
\toprule
Model & Compute & Ulysses a2a & Ring exp. & End-to-end \\
\midrule
\multicolumn{5}{@{}l}{\emph{Load 2$\times$}} \\
Uncalibrated analytical & $0.877$ & $0.000$ & $2.345$ & $1.054$ \\
Calibrated & $\mathbf{0.939}$ & $\mathbf{0.922}$ & $\mathbf{0.992}$ & $\mathbf{0.995}$ \\
\midrule
\multicolumn{5}{@{}l}{\emph{Load 4$\times$}} \\
Uncalibrated analytical & $0.927$ & $0.000$ & $1.313$ & $1.013$ \\
Calibrated & $\mathbf{0.964}$ & $0.739$ & $0.750$ & $\mathbf{0.990}$ \\
\bottomrule
\end{tabular}
\end{table}

\begin{figure}[t]
  \centering
  \includegraphics[width=\linewidth]{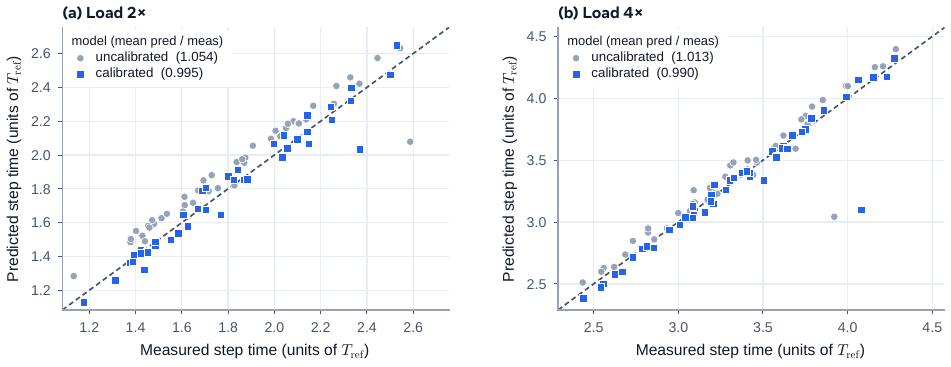}
    \caption{Predicted vs.\ measured step time (normalized to $T_{\mathrm{ref}}$) on paired Load~2$\times$ and Load~4$\times$
  segments (uncalibrated analytical vs.\ calibrated model).}
  \label{fig:scatter}
\end{figure}

\begin{figure}[t]
  \centering
  \includegraphics[width=0.72\linewidth]{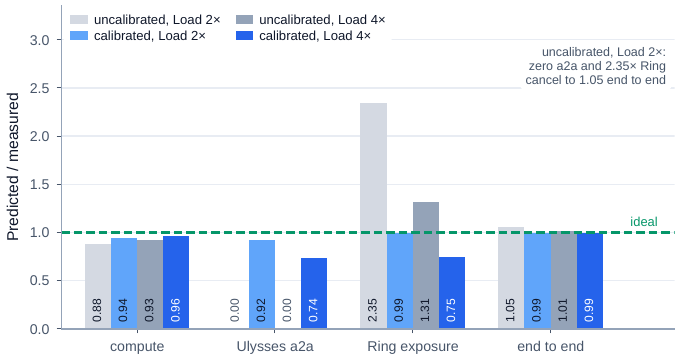}
  \caption{Bucket-aligned component pred/meas ratios (Table~\ref{tab:component}):
  \fp{} cancels zeroed a2a against $2.35\times$ over-predicted Ring, whereas
  \calibv{} closes every physical component individually at Load~2$\times$.}
  \label{fig:component}
\end{figure}

\begin{figure*}[t]
  \centering
  \includegraphics[width=\textwidth]{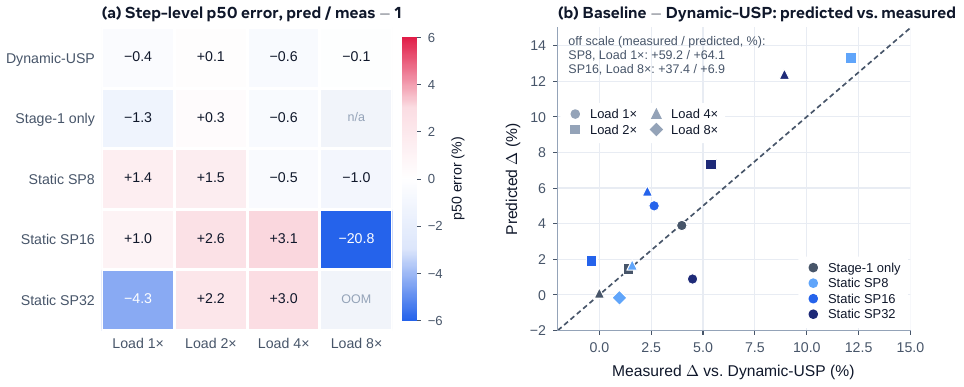}
    \caption{Online closure of \calibv{} across all runs (all steady
  steps) of the main evaluation. \textbf{(a)}~Step-level p50 relative prediction
  error per configuration and load level. \textbf{(b)}~Predicted vs.\ measured relative
  step-time delta against \sys{} (intra-topology Stage-1 comparisons match
  within $0.15$\,pt at every load level).}
  \label{fig:v3closure}
\end{figure*}

Table~\ref{tab:component} and Figures~\ref{fig:scatter}--\ref{fig:v3closure}
audit cost-model fidelity online at step and component granularity.
On bucket-aligned paired segments at Load~2$\times$, \fp{} achieves a seemingly
plausible $1.054$ end-to-end ratio only because zeroed Ulysses a2a ($0.000$)
accidentally cancels a $2.345\times$ Ring overestimate---a classic example of
why fitting global means cannot rank counterfactual candidate layouts---whereas
\calibv{} closes compute, a2a, and Ring individually to
$0.939 / 0.922 / 0.992$ ($0.995$ end-to-end). At Load~4$\times$, larger per-call
payloads push communication beyond the Load~2$\times$ anchor window and \calibv{}
under-predicts Ulysses a2a ($0.739$) and Ring exposure ($0.750$), so its $0.990$
end-to-end ratio partially reflects residual offset against compute and
$C_{\mathrm{global}}$---reinforcing why component-level closure and explicit
message-size validity bounds (Table~\ref{tab:boundary}) are audited alongside
step totals. Across all steady steps of the main-experiment runs,
\calibv{} achieves a median pred/meas ratio of $1.002$, $3.4\%$ MAPE, and
within-run step Pearson $r = 0.92$--$1.00$ (Figure~\ref{fig:v3closure}a); for
intra-topology Stage~2 decisions (\sys{} vs.\ Stage-1-only), predicted deltas
match measured deltas within $\mathbf{0.15\,\text{pt}}$ at every load level
(Figure~\ref{fig:v3closure}b).

\textbf{The over-budget validity boundary (Static SP16 at Load~8$\times$).}
The sole configuration where pure compute-plus-comm prediction diverges sharply
from measurement is Static SP16 at Load~8$\times$ ($6.9\%$ predicted slowdown vs.\
$37.4\%$ measured). Because SP16
allocates Ring staging buffers (\S\ref{sec:model-memory}), peak active memory
rises from $1.01\,M_0$ (\sys{} and Static SP8) to $1.095\,M_0$, entering the
caching-allocator thrashing zone declared out of domain in
Table~\ref{tab:boundary}. \sys{} avoids this regime entirely
both by keeping Load~8$\times$ node-local in Stage~1 and by enforcing
Eq.~\eqref{eq:mem-model}'s active-memory cap in Stage~2.

\subsection{Numerical Correctness and Evaluation Scope}
\label{sec:eval-correct}
\label{sec:eval-scope}
\label{sec:eval-pending}

\textbf{Zero sample loss and numerical equivalence.} Step-by-step verification
across all runs confirms exact sample-index and per-modality token identity on
every step with zero sample reloads, zero solver exceptions, and matching
training-loss trajectories within random-init variance ($\sim 0.02$ at step~1).
All results in this report come from offline evaluation runs on the workloads
and configurations described above.

%% ============================================================================
\section{Broader Framework, Limitations, and Related Work}
\label{sec:discussion}
\label{sec:related}

\subsection{When the Zero-Communication Step-Level Frontier Reaches Its Ceiling}
\label{sec:discussion-frontier}

Returning to the unified five-imbalance design space of Table~\ref{tab:taxonomy},
\sys{} establishes what can---and cannot---be achieved at the dataloader
boundary without adding runtime redistribution collectives. Our theoretical and
empirical results delineate three fundamental boundaries where the step-level
zero-communication Pareto frontier itself saturates, motivating seamless
composition with lower-level mechanisms in our stack:

\begin{enumerate}
\item \textbf{Action-space exhaustion at ultra-small local batch sizes.}
            When ultra-long sequences (e.g., $3.2$--$6.1\,j_{\mathrm{med}}$) force
      local batch sizes of only one or two samples, even an exact global solver reaches the boundary
      of its combinatorial space: Stage~1's multiset agreement drops from $96\%$
      at density $4\times$ to $59\%$--$65\%$ at density $1\times$ and $2\times$, and
      discrete whole-sample swapping lacks fine-grained slack. Here, activating
      \sys{}'s split/merge topology neighborhood or transitioning to sub-sample
      helper-rank offloading / wide 2D USP ($\mathrm{SP}{=}32, 64$ with multi-rail
      QKV staging) becomes necessary.
\item \textbf{Inter-layer cost inversions in hybrid full/sparse-attention DiTs.}
      Step-level scheduling commits a single bucket layout across all $L$ layers
      under the implicit premise of approximate layer homogeneity. In hybrid
      architectures alternating quadratic full-attention blocks with near-linear
      sparse-attention blocks, a wide cross-node bucket that is optimal on heavy
      full-attention layers becomes communication-bound and slow on fast sparse
      layers---inverting which bucket is the straggler mid-step. Similarly,
      gradual drift in MoE router activation distributions from shallow to deep
      layers breaks layer-invariant $M(V_g)$ proportionality. Resolving layerwise
      cost inversions requires moving down Table~\ref{tab:taxonomy} to
      \emph{Layerwise Repacking}~\citep{layerwise-repacking}, which keeps wide
      parent USP groups on full-attention layers and transitions to node-local
      child groups on sparse layers by piggybacking on mandatory Ulysses
      all-to-all collectives at zero extra redistribution passes.
\item \textbf{Persistent hardware stragglers and online drift.}
            Layout optimization assumes symmetric node performance, yet our multi-node EP
      traces reveal persistent per-node speed offsets of $-0.57$ to $+0.30\,\sigma_0$
      ($r{=}0.96$ across layouts) that
      consume roughly half of Stage~3's modeled slack, alongside $20\%$--$35\%$
      MoE plateau shifts across machine windows. Integrating observed per-node
      speed multipliers into Stage~1's capacity budgets and Stage~3's group
      model $T_g$ provides a direct path to straggler-aware scheduling.
\end{enumerate}

\textbf{Operational guardrails and remaining intra-solver limitations.}
Two internal limitations of the current implementation merit explicit note:
(i)~\emph{Construction--evaluation gap}: Stage~2's queue constructors rank
partial placements using compute marginals $\Delta_{i,p}$ (plus hard Ring and
memory guards), whereas the full non-additive communication cost enters only at
complete-layout judging; in communication-dominated regimes, adding a
communication-marginal constructor route can close this gap.
(ii)~\emph{Observable online gating}: because Stage~2 shows no detectable gain
when baseline token skew $\lesssim 1.10$ and layout divergence $\lesssim 26\%$
(Load~4$\times$ on narrow-tail data), a training system can auto-gate Stage~2 via
cheap periodic-audit divergence monitoring, raising the adoption margin
$\epsilon_{\mathrm{adopt}}$ to the prediction noise floor and
rolling back automatically to $A_0$ if online closure error exceeds a preset tolerance.

\subsection{Comparison with Related Systems}
\label{sec:related-detail}

\begin{table*}[t]
\centering
\caption{Architectural comparison between \sys{} and representative dynamic
sequence/context parallelism and DiT load-balancing systems. Entries reflect
capabilities modeled in each system's reported formulation (``No'' indicates
not explicitly modeled in the cited work).}
\label{tab:relwork}
\scriptsize
\setlength{\tabcolsep}{3.4pt}
\begin{tabularx}{\textwidth}{@{}l l l >{\raggedright\arraybackslash}X l l l@{}}
\toprule
System & Substrate & Granularity & Cost model & Non-additive & Memory model & MoE + EP \\
\midrule
HotSPa~\citep{hotspa} & 3D + SP switch & Length groups & Analytical LLM profile & No & Heuristic & No \\
Megatron-Core DCP~\citep{nvidia-dcp-blog} & 1D Ring CP & Micro-batch & Analytical comp + comm & Partial & Token cap & No \\
FlexSP~\citep{flexsp} & 1D Ulysses SP & Variable groups & Linearized MILP proxy & No & Linear cap & No \\
DCP (SOSP'25)~\citep{dcp} & P2P hypergraph & Sub-seq.\ block & Block FLOP/comm graph & Partial & Block cap & No \\
KnapFormer~\citep{knapformer} & Ulysses bags & Token knapsack & Semi-empirical FLOP sum & No & Token proxy & No \\
AdaptiveLoad~\citep{adaptiveload} & Static DP & Bucket batch & Empirical power-law fit & No & Fitted cap & No \\
Arachne~\citep{arachne} & Cascade + 1D CP & Module + batch & Regression latency fit & No & Stage cap & No \\
VideoSys-DCP~\citep{videosysdcp} & 1D CP + GA/AC & Batch / recomp. & Two-level profile & No & Recomp.\ rule & No \\
Zellige~\citep{zellige} & AG/Ulysses/Ring & Anchor + filler & Per-config lookup table & Black-box LUT & Profiled cap & No \\
\midrule
\textbf{\sys{} (ours)} & \textbf{2D USP ($U{\times}R$)} & \textbf{Topo+Pack+EP} & \textbf{White-box + in-train} & \textbf{Yes ($n_b$, knee, cliff)} & \textbf{Piecewise-linear} & \textbf{2-phase $T_g$} \\
\bottomrule
\end{tabularx}
\end{table*}

Table~\ref{tab:relwork} contrasts \sys{} with prior LLM and DiT training
systems across six technical dimensions:
\begin{itemize}
\item \textbf{Dynamic context and sequence parallelism for LLMs.}
      HotSPa~\citep{hotspa} switches parallel strategies across length groups at
            the cost of online parameter migration; Megatron-Core DCP~\citep{nvidia-dcp-blog},
      FlexSP~\citep{flexsp}, Hydraulis~\citep{hydraulis}, ByteScale~\citep{bytescale},
      and WLB-LLM~\citep{wlbllm} optimize text-LLM packing and group selection
      using 1D Ring-CP, 1D Ulysses, or MILP surrogates. Fine-grained attention
      runtimes---SOSP'25 DCP~\citep{dcp}, FCP~\citep{fcp-flexctx,fcp}, and
      MagiAttention~\citep{magiattention}---redesign internal attention P2P
      schedules for causal/sparse masks. Unlike text LLMs, multimodal MoE DiTs
      are compute-heavy with discrete 2D Ulysses$\times$Ring phase transitions
            and per-layer MoE EP barriers; \sys{} preserves unmodified USP
      and SonicMoE kernels while capturing non-additive cross-node and EP physics.
\item \textbf{Multimodal and video DiT load balancers.}
            Large-scale video foundation models~\citep{moviegen,opensora,wan} establish
      2D Ulysses$\times$Ring USP as the standard execution substrate. Among
      recent dynamic DiT schedulers, in their reported formulations,
      KnapFormer~\citep{knapformer} packs tokens into fixed Ulysses bags via a
      semi-empirical FLOP proxy without modeling cross-node Ring exposure,
      piecewise memory curves, or MoE terms; AdaptiveLoad~\citep{adaptiveload}
      scales batch size without sequence sharding; Arachne~\citep{arachne}
      schedules encoder--VAE--DiT cascades via MILP+GA;
      VideoSys-DCP~\citep{videosysdcp} tunes parallel degree and activation
      recomputation heuristically; and DSV~\citep{dsv} targets attention
      sparsity rather than sequence-length heterogeneity.
      Zellige~\citep{zellige} is closest in spirit, combining hardware profiling
      with CP-SAT anchor/filler planning ($3.4\%$ makespan MAPE). Under its
      reported formulation, Zellige indexes cost via per-(bucket$\times$config)
      profiled lookup tables---which may require re-profiling when
      sequence-length buckets or parallel configurations change---and targets
      non-MoE DiTs without EP modeling. \sys{} instead decomposes execution into
      structural event counts times in-training calibrated operator/collective
      curves designed to extrapolate across unseen $(v_i,t_i,a_i)$ compositions
            within the calibrated hardware/software stack, shows via in-training CP-SAT
      layout injection that Stage~1 already matches $96.0\%$ of best-found
      reference multisets on the evaluated shape, enforces a
      piecewise-linear active-memory model, and co-solves $E{=}8$
      expert-parallel synchronization. This reflects a difference in calibration
      scope and target architecture rather than a claim that either formulation
            dominates across all operating regimes. To the best of our knowledge,
      none of the prior systems in Table~\ref{tab:relwork} evaluates the joint
      combination of variable-length multimodal MoE DiT training, 2D
      Ulysses$\times$Ring USP, piecewise memory admission, and per-layer EP
      group synchronization.
\item \textbf{Distributed cost models and simulators.}
      Offline parallel planners such as Alpa~\citep{alpa},
      Galvatron-BMW~\citep{galvatronbmw}, and Proteus~\citep{proteus} model
      compute--communication overlap for static graph partitioning. \sys{} brings
      execution-graph-audited, in-training anchored physics---including GPU
      downclocking collective inflation $\eta_p$, backward wait-flattening
      de-skewing, and four-class Ring exposure---directly into the per-step
      online dataloader loop.
\end{itemize}

%% ============================================================================
\section{Conclusion}
\label{sec:conclusion}

Within the workloads and configurations evaluated in this report,
variable-length multimodal MoE DiT training cannot be balanced by one-dimensional
Ring Context Parallelism or additive per-sample FLOP proxies: equalizing rank
execution time across quadratic attention and per-layer Expert Parallelism
barriers, bounding piecewise-linear peak memory under cross-node Ring buffer
surcharges, and eliminating redundant or exposed communication form a strict
\emph{EP-Aware Compute--Memory--Communication Impossibility Triangle} governed
by non-additive operator and collective physics.

\sys{} addresses this challenge from first principles at the dataloader boundary
with zero added runtime redistribution collectives and zero kernel modifications.
Its four-target white-box cost engine, calibrated in training, closes multiple
diverse validation traces within $\pm 2.6\%$ without refitting and tracks peak
active memory across a large set of rank-step observations ($r \ge 0.9975$).
Guided by this engine, a communication-free deterministic three-stage co-solver
decomposes scheduling across the triangle: Stage~1 crystallizes 2D USP bucket
widths ($96.0\%$ multiset agreement with offline CP-SAT references on the
evaluated shape); Stage~2 searches intra-topology compositions under
monotone Ring-overlap and active-memory swap-repair guards ($89.9\%$ violation
recovery vs.\ $0\%$ for cross-node bucket merging); and Stage~3 co-optimizes
EP group completion times ($-1.58\%$ pooled step time, up to $-1.84\%$, and $-43\%$ slowest-minus-mean
group time measured on a smaller MoE DiT, $-28\%$ in-group spread in replay,
and a pruned Stage~3a solve that grows only $2.5\times$ over a rank count nearly two orders of magnitude larger). Across Load 1$\times$--8$\times$, a
single untuned \sys{} configuration matches or outperforms the tested static USP
baselines within the evaluated regimes while preventing straggler slowdowns, allocator thrashing stalls, and
out-of-memory failures; this report provides an empirical reference for
load-balanced multimodal foundation model training.

\clearpage
\bibliographystyle{kling/plainnat}
\bibliography{references}

\begin{thebibliography}{26}
\providecommand{\natexlab}[1]{#1}
\providecommand{\url}[1]{\texttt{#1}}
\expandafter\ifx\csname urlstyle\endcsname\relax
  \providecommand{\doi}[1]{doi: #1}\else
  \providecommand{\doi}{doi: \begingroup \urlstyle{rm}\Url}\fi

\bibitem[Ding et~al.(2024)]{bestfit}
Hantian Ding et~al.
\newblock Fewer truncations improve language modeling.
\newblock In \emph{Proceedings of the 41st International Conference on Machine
  Learning (ICML)}, 2024.
\newblock \url{https://arxiv.org/abs/2404.10830}.

\bibitem[Duan et~al.(2023)]{proteus}
Jiangfei Duan et~al.
\newblock {Proteus}: Simulating the performance of distributed {DNN} training.
\newblock \emph{arXiv preprint arXiv:2306.02267}, 2023.
\newblock \url{https://arxiv.org/abs/2306.02267}.

\bibitem[Fang and Zhao(2024)]{usp}
Jiarui Fang and Shangchun Zhao.
\newblock {USP}: A unified sequence parallelism approach for long context
  generative {AI}.
\newblock \emph{arXiv preprint arXiv:2405.07719}, 2024.
\newblock \url{https://arxiv.org/abs/2405.07719}.

\bibitem[Ge et~al.(2024)]{hotspa}
Hao Ge et~al.
\newblock Enabling parallelism hot switching for efficient training of large
  language models.
\newblock In \emph{Proceedings of the 30th ACM Symposium on Operating Systems
  Principles (SOSP)}, 2024.
\newblock \doi{10.1145/3694715.3695969}.

\bibitem[Ge et~al.(2025)]{bytescale}
Hao Ge et~al.
\newblock {ByteScale}: Efficient scaling of {LLM} training with a {2048K}
  context length on more than 12,000 {GPUs}.
\newblock In \emph{Proceedings of ACM SIGCOMM}, 2025.
\newblock \url{https://arxiv.org/abs/2502.21231}.

\bibitem[Guo et~al.(2026)Guo, Guo, Guan, Sun, Huang, Xu, Long, Di, and
  Xiong]{adaptiveload}
Yucheng Guo, Yongjian Guo, Zhong Guan, Haoran Sun, Wen Huang, Wanting Xu, Jing
  Long, Shuai Di, and Junwu Xiong.
\newblock {AdaptiveLoad}: Towards efficient video diffusion transformer
  training.
\newblock \emph{arXiv preprint arXiv:2605.17923}, 2026.
\newblock \url{https://arxiv.org/abs/2605.17923}.

\bibitem[Huang et~al.(2026)Huang, Liang, Wang, Yang, Zhou, Zhang, Feng, Song,
  and Liao]{megaup}
Dongliang Huang, Chenyu Liang, Zhuoyao Wang, Jingyi Yang, Xiaoling Zhou, Jiahao
  Zhang, Junwei Feng, Chengru Song, and Yiqiao Liao.
\newblock {MegaUP}: Permute-free {GEMM}--communication fusion for {Ulysses}
  sequence parallelism.
\newblock Manuscript, 2026.

\bibitem[Jiang et~al.(2025)Jiang, Cai, Tian, Jia, Wang, and Wu]{dcp}
Chenyu Jiang, Zhenkun Cai, Ye~Tian, Zhen Jia, Yida Wang, and Chuan Wu.
\newblock {DCP}: Addressing input dynamism in long-context training via dynamic
  context parallelism.
\newblock In \emph{Proceedings of the 31st ACM Symposium on Operating Systems
  Principles (SOSP)}, 2025.
\newblock \url{https://arxiv.org/abs/2510.10620}.

\bibitem[{Kling Infra Team} et~al.(2026){Kling Infra Team}, Zhang, Feng, Huang,
  Zhou, Liao, and Song]{layerwise-repacking}
{Kling Infra Team}, Jiahao Zhang, Junwei Feng, Dongliang Huang, Xiaoling Zhou,
  Yiqiao Liao, and Chengru Song.
\newblock {Layerwise Repacking}: Variable-length hybrid-attention training
  without an extra redistribution pass.
\newblock \emph{arXiv preprint arXiv:2610.35989}, 2026.
\newblock \url{https://arxiv.org/abs/2610.35989}.

\bibitem[Li et~al.(2025)]{hydraulis}
Haoyang Li et~al.
\newblock {Hydraulis}: Balancing large transformer model training via
  co-designing parallel strategies and data assignment.
\newblock \emph{Proceedings of the ACM on Management of Data (PACMMOD)}, 2025.
\newblock \doi{10.1145/3769802}.
\newblock \url{https://arxiv.org/abs/2412.07894}.

\bibitem[{Movie Gen team, Meta}(2024)]{moviegen}
{Movie Gen team, Meta}.
\newblock {Movie Gen}: A cast of media foundation models.
\newblock \emph{arXiv preprint arXiv:2410.13720}, 2024.
\newblock \url{https://arxiv.org/abs/2410.13720}.

\bibitem[Niu et~al.(2026)Niu, Xiao, Liu, Zhou, and Li]{fcp-flexctx}
Yifan Niu, Han Xiao, Dongyi Liu, Wei Zhou, and Jia Li.
\newblock Efficient scaling of {LLM} training with flexible context
  parallelism.
\newblock \emph{arXiv preprint arXiv:2602.21788}, 2026.
\newblock \url{https://arxiv.org/abs/2602.21788}.

\bibitem[{NVIDIA}(2026)]{nvidia-dcp-blog}
{NVIDIA}.
\newblock Speeding up variable-length training with dynamic context parallelism
  and {Megatron Core}.
\newblock NVIDIA Developer Blog, 2026.
\newblock Accessed 2026-08.

\bibitem[{SandAI}(2025)]{magiattention}
{SandAI}.
\newblock {MagiAttention}: A distributed attention towards linear scalability
  for ultra-long context, heterogeneous mask training.
\newblock \url{https://github.com/SandAI-org/MagiAttention/}, 2025.

\bibitem[Tan et~al.(2026)]{dsv}
Xin Tan et~al.
\newblock {DSV}: Exploiting dynamic sparsity to accelerate large-scale video
  {DiT} training.
\newblock In \emph{Proceedings of the 31st ACM International Conference on
  Architectural Support for Programming Languages and Operating Systems
  (ASPLOS)}, 2026.
\newblock \url{https://arxiv.org/abs/2502.07590}.

\bibitem[{Wan team, Alibaba}(2025)]{wan}
{Wan team, Alibaba}.
\newblock {Wan}: Open and advanced large-scale video generative models.
\newblock \emph{arXiv preprint arXiv:2503.20314}, 2025.
\newblock \url{https://arxiv.org/abs/2503.20314}.

\bibitem[Wang et~al.(2024)]{galvatronbmw}
Yujie Wang et~al.
\newblock Improving automatic parallel training via balanced memory workload
  optimization.
\newblock \emph{IEEE Transactions on Knowledge and Data Engineering (TKDE)},
  2024.
\newblock \doi{10.1109/TKDE.2024.3370614}.
\newblock \url{https://arxiv.org/abs/2307.02031}.

\bibitem[Wang et~al.(2025{\natexlab{a}})]{flexsp}
Yujie Wang et~al.
\newblock {FlexSP}: Accelerating large language model training via flexible
  sequence parallelism.
\newblock In \emph{Proceedings of the 30th ACM International Conference on
  Architectural Support for Programming Languages and Operating Systems
  (ASPLOS)}, 2025{\natexlab{a}}.
\newblock \url{https://arxiv.org/abs/2412.01523}.

\bibitem[Wang et~al.(2025{\natexlab{b}})]{wlbllm}
Zheng Wang et~al.
\newblock {WLB-LLM}: Workload-balanced {4D} parallelism for large language
  model training.
\newblock In \emph{Proceedings of the 19th USENIX Symposium on Operating
  Systems Design and Implementation (OSDI)}, 2025{\natexlab{b}}.
\newblock \url{https://arxiv.org/abs/2503.17924}.

\bibitem[Xiang et~al.(2026)Xiang, Kang, Zhao, Wang, Shi, Zhang, and
  Chu]{zellige}
Guangyu Xiang, Xueze Kang, Minwei Zhao, Yuxin Wang, Shaohuai Shi, Lin Zhang,
  and Xiaowen Chu.
\newblock {Zellige}: Moldable sequence placement for mixed image-video {DiT}
  training.
\newblock \emph{arXiv preprint arXiv:2608.01150}, 2026.
\newblock \url{https://arxiv.org/abs/2608.01150}.

\bibitem[Yu et~al.(2026)Yu, Fan, Qiu, Li, Chen, Chen, and Weng]{arachne}
Peng Yu, Yuankai Fan, Yang Qiu, Tian Li, Bihuan Chen, Yin Chen, and Qizhen
  Weng.
\newblock {Arachne}: Orchestrating cascades for efficient text-to-video model
  training.
\newblock \emph{arXiv preprint arXiv:2607.01701}, 2026.
\newblock \url{https://arxiv.org/abs/2607.01701}.

\bibitem[Zhang et~al.(2026)Zhang, Zhao, Wang, and You]{videosysdcp}
Geng Zhang, Xuanlei Zhao, Kai Wang, and Yang You.
\newblock Training variable long sequences with data-centric parallel.
\newblock \emph{arXiv preprint arXiv:2608.07524}, 2026.
\newblock \url{https://arxiv.org/abs/2608.07524}.

\bibitem[Zhang et~al.(2025)Zhang, Wang, Bi, Zhang, and Xiong]{knapformer}
Kai Zhang, Peng Wang, Sai Bi, Jianming Zhang, and Yuanjun Xiong.
\newblock {KnapFormer}: An online load balancer for efficient diffusion
  transformers training.
\newblock \emph{arXiv preprint arXiv:2508.06001}, 2025.
\newblock \url{https://arxiv.org/abs/2508.06001}.

\bibitem[Zhao et~al.(2026)Zhao, Nie, Zhu, Ma, Lai, Hao, Zhou, Kasikci, and
  Stoica]{fcp}
Yilong Zhao, Xiaonan Nie, Kan Zhu, Shuang Ma, Zhichao Lai, Hongxiang Hao, Yang
  Zhou, Baris Kasikci, and Ion Stoica.
\newblock Unleashing scalable context parallelism for foundation models
  pre-training via {FCP}.
\newblock In \emph{Proceedings of Machine Learning and Systems (MLSys)}, 2026.
\newblock \url{https://arxiv.org/abs/2605.08524}.

\bibitem[Zheng et~al.(2022)]{alpa}
Lianmin Zheng et~al.
\newblock {Alpa}: Automating inter- and intra-operator parallelism for
  distributed deep learning.
\newblock In \emph{Proceedings of the 16th USENIX Symposium on Operating
  Systems Design and Implementation (OSDI)}, 2022.
\newblock \url{https://arxiv.org/abs/2201.12023}.

\bibitem[Zheng et~al.(2024)]{opensora}
Zangwei Zheng et~al.
\newblock {Open-Sora}: Democratizing efficient video production for all.
\newblock \emph{arXiv preprint arXiv:2412.20404}, 2024.
\newblock \url{https://arxiv.org/abs/2412.20404}.

\end{thebibliography}

\end{document}